\documentclass[aps,prd,reprint,notitlepage,showpacs,nofootinbib,superscriptaddress,twocolumn,
,preprintnumbers]{revtex4-1}
\usepackage{lineno}
\usepackage{graphicx}
\usepackage[utf8]{inputenc} 
\usepackage{amsmath}
\usepackage{amssymb}
\usepackage{float}
\usepackage{comment}
\usepackage{slashed}
\usepackage{subfigure}
\usepackage[normalem]{ulem}

\usepackage[T1]{fontenc} 
\usepackage{parskip}
\usepackage{bm}     
\usepackage{array}
\usepackage{multirow}   
\usepackage{booktabs}   

\usepackage{textcomp}
\usepackage{amssymb}
\usepackage{amsmath}
\usepackage{soul}

\usepackage{enumerate}
\usepackage{caption}
\usepackage{subcaption}
\usepackage{ragged2e}
 \DeclareCaptionJustification{justified}{\justifying}
\usepackage{amsmath}
\usepackage{amssymb}
\usepackage{indentfirst}
\usepackage[usenames,dvipsnames]{xcolor}
\usepackage[colorlinks=true,citecolor=blue,urlcolor=blue, pdfborder={0 0 0}]{hyperref}
\hypersetup{
    citecolor=blue,
    linkcolor=blue,
    urlcolor=blue
}

\definecolor{darkred}{rgb}{0.6,0,0}
\definecolor{blue}{rgb}{0,0,1.0}

\newcommand {\ignore}[1]{}

\definecolor{bostonuniversityred}{rgb}{0.8, 0.0, 0.0}

\def\gsim{\raise0.3ex\hbox{$\;>$\kern-0.75em\raise-1.1ex\hbox{$\sim\;$}}}
\def\lsim{\raise0.3ex\hbox{$\;<$\kern-0.75em\raise-1.1ex\hbox{$\sim\;$}}}

\usepackage{soul}
\definecolor{mightnightblue}{RGB}{25,25,112}

\definecolor{brown}{rgb}{0.59, 0.29, 0.0}

\def\21{$\mathrm{SU(2)_L \otimes U(1)_Y}$}

\newcommand{\AddrICN}{ {\it Instituto de Ciencias Nucleares, Universidad Nacional Autónoma de México, 04510 CDMX, México.}}

\begin{document}

\title{\boldmath A Covariance Matrix Approach to the CONUS+ Run 2 CE$\nu$NS Data: Standard Model Tests and New Physics Constraints}
\author{M.~Alpízar-Venegas}\email{mario.alpizar@correo.nucleares.unam.mx }
\affiliation{\AddrICN}

\author{Alexis Aguilar-Arevalo}\email{alexis@nucleares.unam.mx }
\affiliation{\AddrICN}

\vspace{0.7cm}

\begin{abstract}
\vspace{0.3cm}

Phenomenological analyses of the CONUS+ run~2 measurement of coherent elastic neutrino-nucleus scattering (CE$\nu$NS) are presented, using a Gaussian likelihood with a covariance matrix that includes statistical, normalization, quenching, energy calibration, and correlated background-shape uncertainties. With a reactor-on exposure four times larger than that of run~1 and reduced systematic uncertainties, the run~2 data yield more precise determinations and more stringent constraints for all the scenarios considered. The weak mixing angle is determined as $\sin^{2}\theta_{W} = 0.224^{+0.023}_{-0.022}$, in agreement with the CONUS+ collaboration and with the low-energy SM prediction. For the electron neutrino magnetic moment, 90\% C.L. limits of $\mu_{\nu} < 2.28\times10^{-10}\,\mu_{B}$ are obtained from CE$\nu$NS alone and $\mu_{\nu} < 7.8\times10^{-11}\,\mu_{B}$ when elastic neutrino-electron scattering (E$\nu$ES) is included. With CE$\nu$NS and E$\nu$ES, the millicharge is bounded to $-1.57\times10^{-12} < Q_{ee}/e < 1.71\times10^{-12}$, and the charge radius is constrained to $\langle r^{2}_{\nu_{e}}\rangle \in [-54.06,\ -47.88] \cup [-4.99,\ 1.08]\times10^{-32}$~cm$^{2}$. The allowed regions for vector non-standard interactions (NSI) and neutrino generalized interactions (NGI) are also noticeably reduced. For light mediators, the CE$\nu$NS limits improve over the full mass range, and including E$\nu$ES strengthens the vector mediator limits by more than an order of magnitude at low masses. The constraints on active-to-sterile oscillations also improve with respect to run 1, but remain not competitive with those of dedicated oscillation experiments. The results obtained here are derived under the assumption of the Lindhard model as a working phenomenological description of the quenching effect
in germanium.

\end{abstract}

\maketitle

\section{Introduction}\label{sec:introduction}

Neutrino interactions offer a window to probe Standard Model (SM) parameters and new physics. Coherent elastic neutrino-nucleus scattering (CE$\nu$NS) provides such an opportunity, as does elastic neutrino-electron scattering (E$\nu$ES). CE$\nu$NS was first observed in 2017 by the COHERENT collaboration with a CsI[Na] crystal at the Spallation Neutron Source (SNS) of the Oak Ridge National Laboratory, using neutrinos from pion decay at rest~\cite{COHERENT:2017ipa}. COHERENT subsequently measured CE$\nu$NS at the SNS on argon~\cite{COHERENT:2020iec} and on germanium~\cite{COHERENT:2024axu, 999m-b763}. CE$\nu$NS from natural neutrino sources was first indicated by the liquid xenon experiments PandaX-4T~\cite{PandaX:2024muv} and XENONnT~\cite{XENON:2024ijk}, which reported nuclear recoils from solar $^{8}$B neutrinos at $2.64\sigma$ and $2.73\sigma$, respectively, and the LZ experiment has since reported evidence for this signal at $4.5\sigma$~\cite{Akerib_2026}. Reactors provide a complementary source: their antineutrinos have energies below about 10~MeV, so the nuclear form factor is close to unity and the predicted signal is nearly insensitive to nuclear structure, and the flux consists exclusively of electron antineutrinos, which makes reactor measurements directly sensitive to the electron flavor and to $\bar{\nu}_{e}$ disappearance into sterile neutrinos~\cite{Alfonso-Pita:2022eli, Kosmas_2017}. With reactor antineutrinos, CE$\nu$NS was first observed by CONUS+ in 2025, with a statistical significance of $3.7\sigma$~\cite{conus_plus_run_1}. After an increase in detector mass and reactor-on live time, together with a reduction of the systematic uncertainties and lower energy threshold, the CONUS+ run~2 measurement reached a significance of $10.2\sigma$~\cite{conus_plus_run_2_analysis, conus_plus_run_2_letter}, the most precise CE$\nu$NS measurement with reactor antineutrinos to date.

The first CONUS+ measurement was followed by several phenomenological analyses, constraining the weak mixing angle, neutrino electromagnetic properties, non-standard and generalized interactions, light mediators and sterile neutrinos~\cite{PhysRevD.111.075025, Chattaraj:2025fvx, AtzoriCorona:2025ygn, alpizar_conus_plus_run_1}. The run~2 data have been analyzed in Ref.~\cite{demirci2026probingphysicsstandardmodel} using the CE$\nu$NS channel only. In this work, the run~2 data are analyzed with a Gaussian likelihood and a covariance matrix that includes statistical, normalization, quenching, energy calibration and correlated background-shape uncertainties, fitting the three detectors simultaneously. The background-shape term accounts for the imperfect description of the measured spectra by the background model, which allows E$\nu$ES to be included in the analysis across the full region of interest, and the SM and several of its extensions are tested with both channels.

This manuscript is organized as follows. The CONUS+ experiment in its run~2 configuration is described in Section~\ref{sec:experiment_description}. Section~\ref{sec:signal_prediction} details the calculation of the predicted SM signal, including the CE$\nu$NS conventions, the reactor antineutrino flux model and the detector response, and presents the predicted SM CE$\nu$NS events for each detector and for the three detectors combined. Section~\ref{sec:theory} provides the theoretical framework for the scenarios considered: CE$\nu$NS, E$\nu$ES, neutrino electromagnetic properties (magnetic moment, millicharge and charge radius), non-standard interactions, generalized interactions, light vector and scalar mediators, and active-to-sterile neutrino oscillations. The negative log-likelihood framework is presented in Section~\ref{sec:statistical_framework}, together with the construction of the covariance matrix and the contributions of its statistical, normalization, quenching, energy calibration and background terms. The results are presented and discussed in Section~\ref{sec:results}, and conclusions are drawn in Section~\ref{sec:conclusions}.
 
\section{Experiment Description}\label{sec:experiment_description}

\begin{table*}[t]
    \centering
    \begin{tabular}{lccccccc}
        \toprule
        Detector & Mass [kg] & Exposure [kg$\cdot$days]& $E_{th}$ [eV$_{ee}$] & $\sigma_{noise}$ [eV] & $F$ & $\beta$ [$\times10^{-3}$] & $(t_{1}, t_{2})$ [eV] \\
        \midrule
        C3 & $0.94 \pm 0.01$ & 213         & 170 & $53.5 \pm 1.1$ & $0.126 \pm 0.011$ & $1.6 \pm 1.1$ & (110.4, 47.8) \\
        
        C6 & $2.33^{+0.02}_{-0.03}$ & 544  & 160 & $52.1 \pm 1.0$ & $0.134 \pm 0.010$ & $1.6 \pm 1.0$ & (107.8, 54.5) \\
        
        C7 & $2.33^{+0.02}_{-0.03}$ & 539  & 140 & $51.7 \pm 1.1$ & $0.130 \pm 0.010$ & $1.9 \pm 0.9$ & (99.1, 46.3) \\
        \bottomrule
    \end{tabular}
    \caption{Detector parameters used in this analysis~\cite{conus_plus_run_2_analysis}: mass, reactor-on exposure, energy threshold ($E_{th}$), energy resolution at FWMH ($\sigma_{noise}$), electronic Fano factor ($F$), energy resolution correction parameter ($\beta$), and the trigger efficiency curve fit parameters ($t_{1}$ and $t_{2}$).}
    \label{tab:detector_parameters}
\end{table*}

The CONUS+ experiment is located at the Leibstadt nuclear power plant, in Switzerland. The run 2 experimental setup ~\cite{conus_plus_run_2_analysis, conus_plus_run_2_letter} consists of three high-purity germanium (HPGe) diodes, of active masses 0.94 $\pm$ 0.01 kg (C3),   and 2.33$^{+0.02}_{-0.03}$ kg (C6 and C7 each). The three diodes are located at 20.7 m of the reactor core, and have different energy thresholds: 170 eVee for C3, 160 eVee for for C6 and 140 eVee for C7. 

Data for run 2 was taken between February 2025 and July 2026, resulting in exposures of 1296 kg$\cdot$days (reactor-on) and 86 kg$\cdot$days (reactor-off). The reactor building provides a 7.4 m.w.e. overburden, which is increased by 0.25 m.w.e. when the drywell head is placed during reactor-off periods. The thermal power of the reactor is 3.6 GW and produces a flux of $\approx10^{13}\bar{\nu_{e}}\text{cm}^{-2}\text{s}^{-1}$ at the detector location~\cite{conus_plus_run_2_analysis}. 

Run 2 represents a significant improvement in various aspects with respect to run 1, which used a total fiducial mass of 2.83 $\pm$ 0.02 kg, reactor-on and reactor-off exposures of 327 and 60 kg$\cdot$days respectively, and a minimum energy threshold of 160 eVee ~\cite{conus_plus_run_1}. The total active mass for run 2 is $5.60^{+0.03}_{-0.04}$ kg and the reactor-on and reactor-off exposures are 1296 and 86 kg$\cdot$days respectively (see Table~\ref{tab:detector_parameters}). Detector C3, originally used in run 1, was also used for run 2, as a way of detecting changes in background at the reactor site, such as $^{60}$Co contamination. No new contamination of this type was found for run 2.

\begin{figure}
    \centering
    \includegraphics[width=1.0\linewidth]{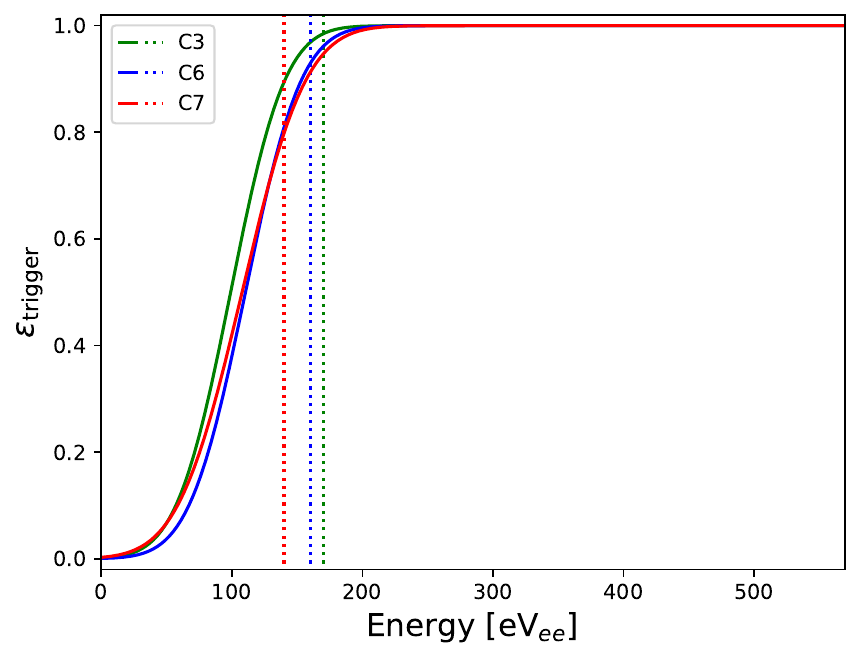}
    \caption{Trigger efficiencies (solid curves) and energy thresholds (dotted lines) for C3, C6 and C7 \cite{conus_plus_run_2_analysis}.}
    \label{fig:efficiencies_run_2}
\end{figure}

\section{Signal Prediction}
\label{sec:signal_prediction}

\subsection{Reactor antineutrino flux}
The reactor antineutrino spectrum is described with the unfolded Daya Bay spectrum~\cite{DayaBay_unfolding_2021, DayaBay_high_energy_2022}, adjusted to the fission fractions of the Leibstadt reactor given by CONUS+~\cite{conus_plus_run_2_analysis}: 0.54 for $^{235}$U, 0.08 for $^{238}$U, 0.31 for $^{239}$Pu and 0.07 for $^{241}$Pu. Above 9~MeV, where the unfolded spectrum shows bin-to-bin oscillations from the unfolding, it is replaced by an exponential that preserves the measured number of antineutrinos above this energy, with an effect on the predicted signal below 0.1\%. The exponential also extends the spectrum up to 15~MeV, so that the predicted signal is non-zero in every bin of the CE$\nu$NS ROI (140--800~eV$_{ee}$), and the fractional covariance matrices of Sec.~\ref{sec:statistical_framework}, which are normalized to the predicted events per bin, are defined over the full ROI.
The flux at the detector position is calculated using the isotropic point source approximation from the thermal power of the reactor:
\begin{equation}
    \Phi(E) = \frac{1}{4\pi L^{2}}\,\frac{P_{\text{th}}}{\langle E_{f}\rangle}\,S(E),
    \label{eq:flux}
\end{equation}
\noindent where $L = 20.7$~m is the distance between the reactor core and the detectors, $P_{\text{th}} = 3.6$~GW is the thermal power, $\langle E_{f}\rangle = 205.3$~MeV is the mean energy released per fission~\cite{Kopeikin2012}, and $S(E)$ is the antineutrino spectrum per fission, in antineutrinos per MeV per fission.

\subsection{Nuclear recoil spectrum}
For each germanium isotope, the differential rate with respect to  the nuclear recoil energy $T$ is
\begin{equation}
    \frac{dR}{dT} = N_{t} \int_{E_{\min}(T)}^{E_{\max}} \frac{d\sigma}{dT}(T, E)\,\Phi(E)\,dE,
    \label{eq:recoil_rate}
\end{equation}
\noindent where $N_{t}$ is the number of target nuclei of that isotope, $E$ is the neutrino energy, $\Phi(E)$ is the reactor antineutrino flux, $d\sigma/dT$ is any of the CE$\nu$NS cross sections given in Sec.~\ref{sec:theory} corresponding to the model being considered, $E_{\max}$ is the maximum energy of the reactor spectrum, and $E_{\min}(T)$ is the minimum neutrino energy needed to produce a recoil energy $T$,
\begin{equation}
    E_{\min}(T) = \frac{T + \sqrt{T^{2} + 2MT}}{2},
    \label{eq:emin}
\end{equation}
\noindent with $M$ the nuclear mass of the isotope. The contributions of the isotopes are calculated according to their natural abundances, as shown in Table~\ref{tab:ge_abundances}.

\begin{table}[h]
\centering
\begin{tabular}{lc}
\toprule
Isotope & Relative Abundance [\%] \\
\midrule
$^{70}$Ge & 20.57 \\
$^{72}$Ge & 27.45 \\
$^{73}$Ge & 7.75 \\
$^{74}$Ge & 36.50 \\
$^{76}$Ge & 7.73 \\
\bottomrule
\end{tabular}
\caption{Natural isotopic abundances of germanium used in the prediction~\cite{Berglund:2011}.}
\label{tab:ge_abundances}
\end{table}

\subsection{Quenching}
The fraction of nuclear recoil energy that is converted into ionization and is thus detectable by CONUS+ is described by the quenching factor ($\mathcal{Q_{F}}(T)$). In this work, it will be assumed that the ionization energy ($E_{I}$) is described with the Lindhard quenching model~\cite{Lindhard:1963},
\begin{equation}
    E_{I} = \mathcal{Q_{F}}(T)\,T, \text{ with } \mathcal{Q_{F}}(T) = \frac{k\,g(\epsilon)}{1 + k\,g(\epsilon)},
    \label{eq:ionization_energy}
\end{equation}
\noindent and $\epsilon = 11.5\,Z^{-7/3}\,T$ ($T$ in keV), $g(\epsilon) = 3\epsilon^{0.15} + 0.7\epsilon^{0.6} + \epsilon$, $Z = 32$ for germanium, and $k = 0.162 \pm 0.004$~\cite{conus_plus_run_2_analysis}. The rate with respect to the ionization energy follows from the Jacobian of this change of variables,
\begin{equation}
    \frac{dR}{dE_{I}} = \frac{dR}{dT}\,\frac{1}{\mathcal{Q_{F}}(T) + T\,\mathcal{Q_{F}}'(T)},
    \label{eq:quenched_rate}
\end{equation}

\noindent where $\mathcal{Q_{F}}'(T)=d\mathcal{Q_{F}}(T)/dT$.

Theoretically, it remains unclear why the Lindhard formula should describe the quenching effects at these nuclear recoil energies in germanium, since for this target the core assumptions of the Lindhard model are expected to break down below about 2.8~keV$_{nr}$ ($\epsilon < 0.01$)~\cite{Lindhard:1963range}. In this work, Eq.~\ref{eq:ionization_energy} is used as a working phenomenological model, to study the implications of the CONUS+ run~2 results under assumptions consistent with the official analysis of the collaboration. The effect of other quenching factor models will be explored in a future work.

\subsection{Detector response}
The trigger efficiency of each detector is described by~\cite{conus_plus_run_2_analysis}:
\begin{equation}
    \epsilon_{\text{trig}}(E_{I}) = \frac{1}{2}\left[1 + \text{erf}\left(\frac{E_{I} - t_{1}}{t_{2}}\right)\right],
    \label{eq:trigger_efficiency}
\end{equation}
\noindent the parameters $t_{1}$ and $t_{2}$ are shown in Table~\ref{tab:detector_parameters}, and the efficiency curves for all detectors, along with their respective energy thresholds, are shown in Fig.~\ref{fig:efficiencies_run_2}.

The energy resolution is
\begin{equation}
    \sigma^{2}(E_{I}) = \sigma_{0}^{2} + F\eta E_{I} + \beta^{2}E_{I}^{2},
    \label{eq:resolution}
\end{equation}
\noindent where $\sigma_{0} = \sigma_{\text{noise}}/\sqrt{8\ln 2}$ is the electronic noise term obtained from the full width at half maximum (FWHM) $\sigma_{\text{noise}}$ values in Table~\ref{tab:detector_parameters}, $\eta = 2.96$~eV is the mean energy needed to create an electron--hole pair in germanium, $F$ is the electronic Fano factor, and $\beta$ accounts for the pulse-shape and rise-time variability.

The reconstructed energy spectrum, $dR/dE_{\mathrm{rec}}$, is obtained by weighting the ionization energy spectrum with the trigger efficiency and convolving the result with a Gaussian kernel of width $\sigma(E_{I})$, which accounts for for detector resolution smearing effects:
\begin{equation}
    \frac{dR}{dE_{\text{rec}}} = \int \epsilon_{\text{trig}}(E_{I})\,\frac{dR}{dE_{I}}\,
    \frac{\exp\!\left[-\frac{(E_{\text{rec}} - E_{I})^{2}}{2\sigma^{2}(E_{I})}\right]}{\sqrt{2\pi}\,\sigma(E_{I})}
     dE_{I}.
    \label{eq:resolution_convolution}
\end{equation}

\subsection{Predicted events per bin}
The predicted number of events in reconstructed-energy bin $i$, with edges $E_{i}$ and $E_{i+1}$, is
\begin{equation}
    p_{i} = t \int_{E_{i}}^{E_{i+1}} \frac{dR}{dE_{\text{rec}}}\,dE_{\text{rec}},
    \label{eq:number_events_integral}
\end{equation}
\noindent where $t$ is the reactor-on live time of each detector, corresponding to exposures of 213, 544 and 539~kg$\cdot$days for C3, C6 and C7 (1296~kg$\cdot$days in total)~\cite{conus_plus_run_2_analysis}, as shown in Table~\ref{tab:detector_parameters}.
The reconstructed energy bins are 10~eV$_{ee}$ wide and cover an energy range starting from each detector's threshold up to 800~eV$_{ee}$, the upper limit of the CE$\nu$NS region of interest (ROI). The first bin of C7 (140--150~eV$_{ee}$) is not shown in the combined-fit spectrum of Ref.~\cite{conus_plus_run_2_letter}. For this bin, the reactor-on counts and the background are taken from the individual fit of C7 in Ref.~\cite{conus_plus_run_2_analysis}, with the background scaled by the mean ratio between the combined fit and individual fit backgrounds in the 5 adjacent bins (150--200~eV$_{ee}$), 0.991. Averaging the ratio over 3 to 10 adjacent bins, or over the full ROI, where it increases slowly with energy up to about 0.998, changes the background of this bin by less than 3 events, about 0.1 times its statistical uncertainty.

\begin{figure*}
    \centering
    \includegraphics[width=1.0\linewidth]{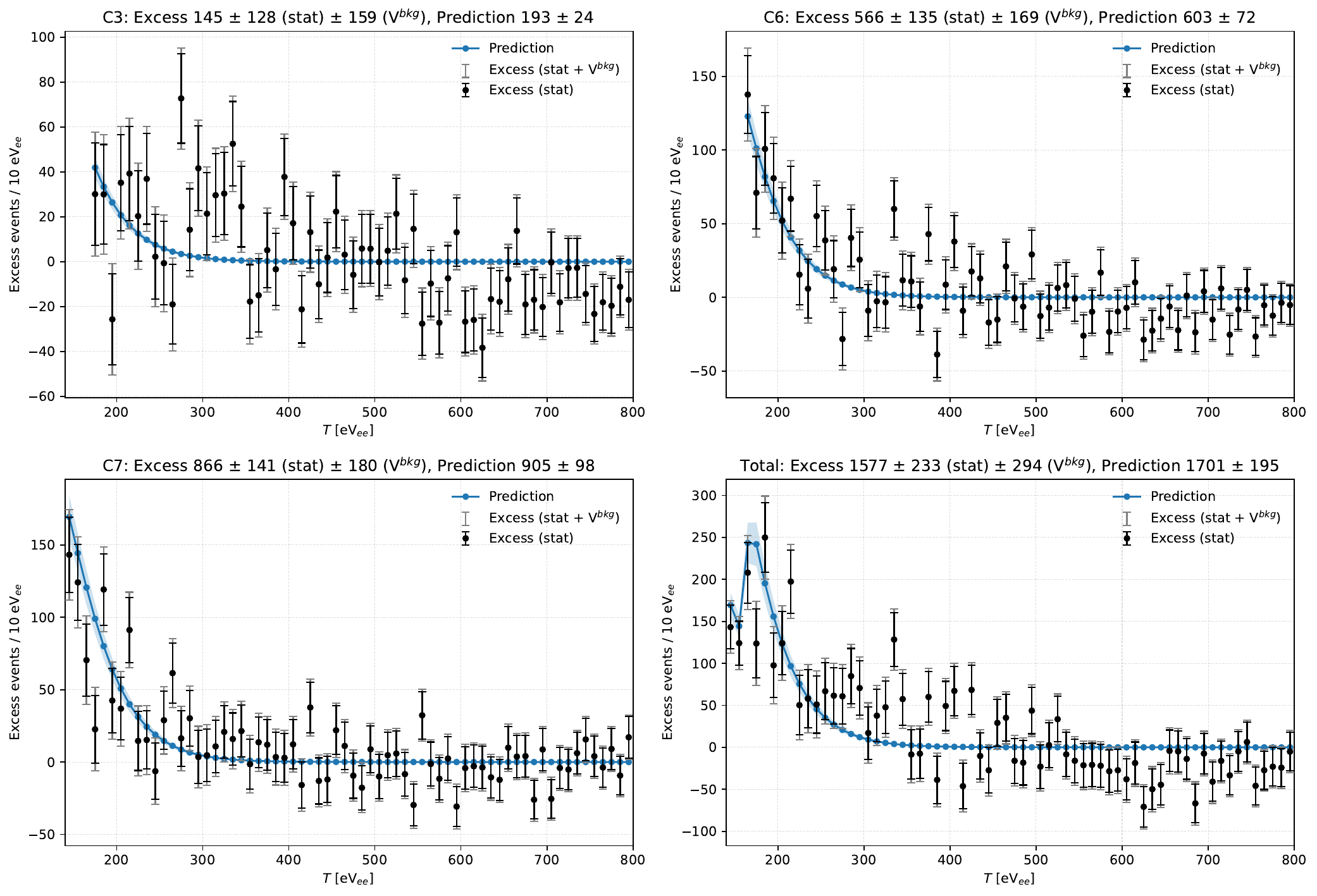}
\caption{Measured excess (reactor-on data minus the background of the CONUS+ combined fit) and CE$\nu$NS prediction, for C3 (top left), C6 (top right), C7 (bottom left) and the sum of the three detectors (bottom right).
Black error bars show the statistical uncertainty of the excess, gray error bars add in quadrature the background term $V^{\text{bkg}}$ of the covariance matrix (detailed in Section~\ref{sec:statistical_framework}).
The shaded light blue band is the uncertainty of the prediction from the quenching, energy calibration and normalization covariance matrix terms.
The panel titles give the totals summed over bins, with the uncertainties including all correlations between energy bins. Since $V^{\text{bkg}}$ is correlated, its contribution to the excess uncertainty is larger than the gray bars suggest.}
    \label{fig:excess_events_per_bin_lindhard_all_detectors_joint_run_2}
\end{figure*}

Following the procedure described in this Section, a SM prediction of 1691 CE$\nu$NS events is obtained. For consistency with the CONUS+ prediction of 1701 events~\cite{conus_plus_run_2_analysis}, the flux is multiplied by a single factor of $1701/1691 \simeq 1.006$. This rescaling affects only the normalization, not the spectral shape. The resulting predictions obtained in this work, including their respective uncertainties, are shown in Table.~\ref{tab:predicted_events}, compared to the CONUS+ predictions. The predicted CE$\nu$NS spectra of each detector and of their sum are shown in Fig.~\ref{fig:excess_events_per_bin_lindhard_all_detectors_joint_run_2}, together with the measured excess, defined as the reactor-on data minus the background of the CONUS+ combined fit.

\begin{table}[h]
\centering
\begin{tabular}{lcc}
\toprule
Detector & CONUS+~\cite{conus_plus_run_2_analysis} & This work \\
\midrule
C3 & $195 \pm 23$ & $193 \pm 24$ \\
C6 & $604 \pm 73$ & $603 \pm 72$ \\
C7 & $903 \pm 111$ & $905 \pm 98$ \\
\midrule
Combined & $1701 \pm 198$ & $1701 \pm 195$ \\
\bottomrule
\end{tabular}
\caption{Predicted number of CE$\nu$NS events per detector and combined, as reported by CONUS+ and obtained in this work. In this work the combined value is the sum over the three detectors. The predicted CE$\nu$NS spectra per detector and total are shown in Fig.~\ref{fig:excess_events_per_bin_lindhard_all_detectors_joint_run_2}. The uncertainties for the results presented in this work correspond to contributions by the quenching, energy-calibration and normalization covariance matrix terms, as explained in Section~\ref{sec:statistical_framework}.}
\label{tab:predicted_events}
\end{table}

\section{Theoretical Framework}
\label{sec:theory}

\subsection{Coherent Elastic Neutrino-Nucleus Scattering (CE$\nu$NS)}

The coherent elastic neutrino-nucleus scattering (CE$\nu$NS) is a neutral current interaction of the form $\nu + A \rightarrow \nu + A$, that is mediated by a $Z^{0}$ boson. It was proposed in 1974 as a consequence of the weak neutral current~\cite{PhysRevD.9.1389, Kopeliovich:1974mv}, and was first measured in 2017 by the COHERENT collaboration \cite{Akimov_2017}. 

The coherence in CE$\nu$NS occurs because the de Broglie wavelength of the incoming neutrino is comparable to or larger than the size of the nucleus. In terms of the momentum transfer $q$ and the nuclear radius $R$, this condition is expressed as $q \lesssim 1/R$. As a result, all nucleons contribute constructively to the scattering process and the nucleus interacts as a whole, leading to an enhanced cross section compared to incoherent scattering on individual nucleons.

The CE$\nu$NS Standard Model (SM) cross section is:
\begin{equation}
\frac{d\sigma}{dT}^{\text{CE$\nu$NS}}_{\text{SM}} = \frac{G_F^2}{\pi}M_N Q_{w}^{2} \left(1 -\frac{T}{E}- \frac{M_N T}{2E^{2}}\right)F^{2}(q^{2})
\label{eq:cevns_sm_cross_section}
\end{equation}
\noindent where $G_F$ is the Fermi constant, $M_N$ is the nuclear mass, the incident neutrino energy is denoted as $E$, while $T$ is the nuclear recoil energy and $F(q^{2})$ is form factor as function of the transferred momentum $q=\sqrt{2M_{N}T}$. The Helm formulation ~\cite{Helm_FormFactor} of the form factor is used in this work.

The SM weak charge is given by:
\begin{equation}
Q_{w} =  Z g_{p}^{V} + N g_{n}^{V},
\label{eq:cevns_weak_charge}
\end{equation}
\noindent where $Z$ and $N$ are the number of protons and neutrons respectively. Since $g_{p}^{V}$ is strongly suppressed relative to $g_{n}^{V}$, $Q_{w} \approx -N/2$, and the CE$\nu$NS cross section therefore scales approximately as $N^{2}$. At tree level, $g_{p}^{V}=1/2-2\sin^{2}\theta_{W}$ and $g_{n}^{V}=-1/2$, where $\theta_{W}$ is the weak mixing angle (Weinberg angle). In this work, radiative corrections in the $\overline{\text{MS}}$ scheme are included~\cite{ErlerSu2013, AtzoriCorona_RC_2024}, which for $\bar{\nu}_{e}$ give $g_{p}^{V}=0.0379$ and $g_{n}^{V}=-0.5117$, with $g_{p}^{V}$ including the SM neutrino charge radius. These values correspond to the low-energy weak mixing angle $\sin^{2}\theta_{W}=0.23873$~\cite{ParticleDataGroup:2024cfk}.When $\sin^{2}\theta_{W}$ is a free parameter of the fit, the proton coupling is
\begin{equation}
g_{p}^{V} = 0.0379 - 2\rho\left(\sin^{2}\theta_{W}-0.23873\right),
\label{eq:cevns_weak_angle}
\end{equation}
\noindent with $\rho = 1.00063$~\cite{AtzoriCorona_RC_2024}, while $g_{n}^{V}$ does not depend on $\sin^{2}\theta_{W}$.

\subsection{Elastic Neutrino-Electron Scattering (E$\nu$ES)}

Neutrinos can also scatter elastically off atomic electrons, in elastic neutrino--electron scattering (E$\nu$ES). This interaction takes the form $\bar\nu_e + e^- \rightarrow \bar\nu_e + e^-$. Contrary to CE$\nu$NS, in E$\nu$ES the rate scales with the number of electrons available for scattering, not with $N^{2}$. Additionally, since the recoiling electron deposits its energy directly as ionization, there is no need for calculation of the ionization energy using quenching models.

The SM E$\nu$ES differential cross section is given by:

\begin{equation}
\begin{split}
   \frac{d\sigma}{dT_{e}}^{\text{E$\nu$ES}}_{\text{\text{SM}}} = {}& Z_{\text{eff}}(T_{e})\,\frac{G_F^{2} m_e}{2\pi} \\
   &\times \biggl[ (g_V + g_A)^{2} + (g_V - g_A)^{2}\left(1 - \frac{T_{e}}{E_{\nu}}\right)^{2}
          \\& - (g_V^{2} - g_A^{2}) \frac{m_e T_{e}}{E_{\nu}^{2}} \biggr],
          \label{eq:eves_sm_cross_section}
\end{split}
\end{equation}

\noindent where $T_{e}$ is the electron recoil energy and $m_{e}$ the electron mass. For $\bar\nu_e$, the vector and axial couplings, including the charged current contribution, are at tree level $g_V = \tfrac{1}{2} + 2\sin^{2}\theta_W$ and $g_A = -\tfrac{1}{2}$. In this work, radiative corrections are included~\cite{Link2019}, giving
\begin{equation}
    g_V = 0.4828 + 2.00128\,\sin^{2}\theta_W, \qquad g_A = -0.4936.
    \label{eq:eves_couplings_rc}
\end{equation}
The factor $Z_{\text{eff}}(T_{e})$ is the effective number of electrons that can be ionized at a recoil energy $T_{e}$, which accounts for atomic binding effects. The values for germanium are taken from Ref.~\cite{Atzori_Corona_2022}.

\subsection{Neutrino Magnetic Moment}

The magnetic moment is the most well studied of the electromagnetic properties of the neutrino~\cite{Giunti:2014ixa,Giunti:2024gec}. In extensions of the SM that account for neutrino masses, these acquire a magnetic moment as well~\cite{Fujikawa:1980yx,Pal:1981rm,Shrock:1982sc,Dvornikov:2003js,Dvornikov:2004sj}, which can be enhanced to experimentally accessible values in several models~\cite{Barr:1990um,Babu:1990wv,Pal:1991qr,Boyarkin:2014oza}.

The magnetic moment of the neutrino can be probed using CE$\nu$NS measurements through its cross section contribution, given by~\cite{Vogel:1989iv,Cadeddu:2019eta}:

\begin{equation}
    \frac{d\sigma}{dT}_{\mu_{\nu}}^{\text{CE$\nu$NS}} = \frac{\pi\alpha_{\mathrm{EM}}^2Z^2 \mu_\nu^2}{m_e^2} \left(\frac{1}{T} - \frac{1}{E} + \frac{T}{4E^2}  \right) F^2(q^2),
    \label{eq:mu_nu_cevns_cross_sec}
\end{equation}

\noindent where $\mu_{\nu}$ is the neutrino magnetic moment normalized by the Bohr magneton, and $\alpha_{\mathrm{EM}}$ is the fine structure constant. As noted in Ref.~\cite{Giunti:2014ixa}, a diagonal magnetic moment is only possible for Dirac neutrinos, while for Majorana neutrinos only transition magnetic moments are allowed. Since reactor experiments probe an effective magnetic moment that includes both contributions, the limits derived here apply to both Dirac and Majorana neutrinos. The magnetic moment contribution adds incoherently to the CE$\nu$NS cross section as follows:

\begin{equation}
    \frac{d\sigma}{dT}_{\mu_{\nu}\text{, Total}}^{\text{CE$\nu$NS}}=\frac{d\sigma}{dT}^{\text{CE$\nu$NS}}_{\text{SM}}+\frac{d\sigma}{dT}_{\mu_{\nu}}^{\text{CE$\nu$NS}}
    \label{eq:total_mu_nu_cevns_cross_sec}
\end{equation}

\noindent with $\frac{d\sigma}{dT}^{\text{CE$\nu$NS}}_{\text{SM}}$, the SM cross section, given by Equation~\ref{eq:cevns_sm_cross_section}.

The magnetic moment can also be studied via E$\nu$ES, the channel traditionally used by reactor experiments~\cite{MUNU:2005xnz,TEXONO:2006xds,Beda:2012zz,CONUS:2022qbb}, and the corresponding cross section is as follows~\cite{Vogel:1989iv,Giunti:2014ixa}:

\begin{equation}
    \frac{d\sigma}{dT}_{\mu_{\nu}}^{\text{E$\nu$ES}} = \frac{Z_{eff}(T_{e})\pi\alpha_{\mathrm{EM}}^2 \mu_\nu^2}{m_e^2} \left(\frac{1}{T_{e}} - \frac{1}{E} \right),
    \label{eq:mu_nu_eves_cross_sec}
\end{equation}

\noindent which, analogous to the CE$\nu$NS case, adds incoherently to the SM E$\nu$ES cross section (Eq.~\ref{eq:eves_sm_cross_section}), leaving:

\begin{equation}
    \frac{d\sigma}{dT_{e}}_{\mu_{\nu}\text{, Total}}^{\text{E$\nu$ES}}=\frac{d\sigma}{dT_{e}}^{\text{E$\nu$ES}}_{\text{SM}}+\frac{d\sigma}{dT_{e}}_{\mu_{\nu}}^{\text{E$\nu$ES}}.
    \label{eq:total_mu_nu_eves_cross_sec}
\end{equation}

\subsection{Neutrino Millicharge}
\label{sec:millicharge_theory}

In some SM extensions neutrinos can carry a small electric charge, called a millicharge. It is denoted as $Q_{\ell\ell}$, and is studied in units of the elementary charge $e$~\cite{Giunti:2014ixa,Dvornikov:2003js,Giunti:2024gec}, where $\ell$ denotes the neutrino flavor and the repeated index indicates a diagonal (flavor-conserving) charge. As noted in Ref.~\cite{Giunti:2014ixa}, a diagonal millicharge $Q_{\ell\ell}$ is only possible for Dirac neutrinos, while for Majorana neutrinos only transition charges are allowed; therefore, the limits derived here pertain only to Dirac neutrinos.

The millicharge contributes to CE$\nu$NS through its electromagnetic interaction with the protons, which can be expressed as a shift in the weak mixing angle in $g_{p}^{V}$~\cite{Cadeddu:2019eta,Cadeddu:2020lky,DeRomeri:2022twg}:
\begin{equation}
    \sin^{2}\theta_{W}\rightarrow\sin^{2}\theta_{W}\left(1-\frac{\pi\alpha_{\mathrm{EM}}}{\sqrt{2}\,G_{F}\sin^{2}\theta_{W}\,M_{N}T}\,Q_{\ell\ell} \right).
    \label{eq:millicharge_cevns}
\end{equation}

The millicharge contribution grows at low recoil energies through the factor $1/(M_{N}T)$, which corresponds to $1/q^{2}$ with $q^{2} = 2M_{N}T$. This makes low threshold detectors such as CONUS+ particularly sensitive to it. For the reactor $\bar\nu_e$ flux, the relevant quantity is $Q_{ee}$.

The millicharge also contributes to E$\nu$ES~\cite{Chen:2014dsa,BRUDANIN20162605,CONUS:2022qbb}. The same replacement applies to the weak mixing angle in the electron vector coupling $g_{V}$ of Eq.~\ref{eq:eves_sm_cross_section}, with the nuclear mass and recoil energy replaced by those of the electron~\cite{AtzoriCorona:2022qrf}:
\begin{equation}
    \sin^{2}\theta_{W}\rightarrow\sin^{2}\theta_{W}\left(1-\frac{\pi\alpha_{\mathrm{EM}}}{\sqrt{2}\,G_{F}\sin^{2}\theta_{W}\,m_{e}T_{e}}\,Q_{\ell\ell} \right).
    \label{eq:millicharge_eves}
\end{equation}
Since $m_{e}\ll M_{N}$, the millicharge $1/q^{2}$ term is strongly enhanced in E$\nu$ES, so including E$\nu$ES significantly improves the sensitivity to $Q_{ee}$~\cite{AtzoriCorona:2025ygn}.

\subsection{Neutrino Charge Radius}

Although neutrinos are electrically neutral, they can have a nonzero charge radius, which arises from radiative corrections already within the SM and can be modified by new physics~\cite{Giunti:2014ixa,Giunti:2024gec}. Similarly to the millicharge, in CE$\nu$NS the charge radius contributes through an electromagnetic interaction between the neutrino and the protons of the target nucleus. At the low momentum transfers relevant here, this is equivalent to a shift in the weak mixing angle appearing in the proton coupling $g_{p}^{V}$ (Eq.~\ref{eq:cevns_weak_angle})~\cite{Cadeddu:2018dux,Cadeddu:2020lky,AtzoriCorona:2022qrf}:
\begin{equation}
\begin{split}
    &\sin^{2}\theta_{W} \rightarrow \\
    & \sin^{2}\theta_{W}\left(1+\frac{\pi\alpha_{\mathrm{EM}}}{3\sqrt{2}\,G_{F}\sin^{2}\theta_{W}}\left(\langle r^{2}_{\nu_{e}}\rangle-\langle r^{2}_{\nu_{e}}\rangle_{\text{SM}}\right)\right),
\end{split}
\label{eq:charge_radius}
\end{equation}
\noindent \noindent where $\langle r^{2}_{\nu_{e}}\rangle$ is the charge radius of the electron neutrino and $\langle r^{2}_{\nu_{e}}\rangle_{\text{SM}} = -0.83\times10^{-32}\,\text{cm}^{2}$ is its SM value~\cite{AtzoriCorona:2022qrf}, which is subtracted because it is already included in the coupling with radiative corrections $g_{p}^{V} = 0.0379$~\cite{ErlerSu2013, AtzoriCorona_RC_2024}. Since the reactor flux consists of $\bar\nu_e$, CONUS+ is sensitive to $\langle r^{2}_{\nu_{e}}\rangle$. The neutron coupling $g_{n}^{V}$ is unaffected. The CE$\nu$NS cross section keeps the form of Eq.~\ref{eq:cevns_sm_cross_section}, with the modified $g_{p}^{V}$ entering $Q_{w}$. Unlike the magnetic moment, the charge radius therefore interferes with the SM amplitude. As discussed in Ref.~\cite{Giunti:2024gec}, Majorana neutrinos do not have a diagonal charge radius, but their anapole moment allows for a diagonal effective charge radius; therefore, the limits derived here apply to both Dirac and Majorana neutrinos.

The charge radius also contributes to E$\nu$ES through the electromagnetic interaction of the neutrino with the target electrons. Since this interaction depends on the electric charge of the target, the same replacement, Eq.~\ref{eq:charge_radius}, applies to the $\sin^{2}\theta_{W}$ term in the electron vector coupling $g_{V}$ of Eq.~\ref{eq:eves_sm_cross_section}, while the axial coupling $g_{A}$ is unaffected~\cite{Giunti:2014ixa,AtzoriCorona:2022qrf}. Contrary to the case of millicharge, this contribution has no $1/(M_{N}T)$ enhancement at low recoil energies, and amounts to a constant shift in $\sin^{2}\theta_W$.

Because the cross section depends on $Q_{w}^{2}$, the SM rate is also reproduced by a second, large negative value of $\langle r^{2}_{\nu_{e}}\rangle$, for which the shifted proton contribution reverses the sign of $Q_{w}$ while leaving its magnitude almost unchanged. This degeneracy appears as a second allowed interval in the results.

\subsection{Non-Standard Interactions (NSI)}

The non-standard interactions (NSI) are a model independent parametrization of interactions in the heavy mediator regime~\cite{PhysRevD.17.2369,Miranda_2015}, where the mediator mass is much larger than the transferred momentum. NSI typically arise from SM extensions that introduce new mediators, such as additional U(1) gauge symmetries with a $Z'$ gauge boson~\cite{Miranda_2015,Flores_2020,Heeck_2019,10.3389/fphy.2018.00010}.

The effective neutral current NSI Lagrangian for neutrinos interacting with quarks (considering only vector interactions) takes the form~\cite{Davidson_2003,Coloma_2017}:

\begin{equation}
    \mathcal{L}_\mathrm{NC}^\mathrm{NSI} = -2\sqrt{2}G_F \sum_{q,\ell,\ell'} \epsilon_{\ell\ell'}^{qV}\left( \bar{\nu}_\ell \gamma^\mu P_L \nu_{\ell'}\right) \left( \bar{q}\gamma_\mu P_L q + \bar{q}\gamma_\mu P_R q\right),
    \label{NSIint}
\end{equation}

\noindent where $\ell$ and $\ell'$ represent the incoming and outgoing neutrino flavors respectively, $P_L$ and $P_R$ are the left and right chirality projectors, $q$ describes $u$ and $d$ quarks, and $\epsilon_{\ell\ell'}^{qV}$ are the vector NSI parameters for their respective quark and neutrino flavors.

Under this BSM framework, the weak charge for the CE$\nu$NS cross section becomes flavor dependent and includes flavor-changing contributions. It is given by~\cite{Barranco:2005yy}:

\begin{equation}
\begin{split}
    &\left(Q_{w,\ell}^{\text{NSI}}\right)^{2} = \\
    &\quad \left[Z \left( g_{p}^{V} + 2\epsilon_{\ell\ell}^{uV} + \epsilon_{\ell\ell}^{dV} \right) + N \left( g_{n}^{V} + \epsilon_{\ell\ell}^{uV} + 2\epsilon_{\ell\ell}^{dV} \right)\right]^{2} \\
    &\quad + \sum_{\ell'\neq \ell}\Big\lvert Z \left(2\epsilon_{\ell\ell'}^{uV} + \epsilon_{\ell\ell'}^{dV} \right) + N \left(\epsilon_{\ell\ell'}^{uV} + 2\epsilon_{\ell\ell'}^{dV} \right) \Big\rvert^{2}.
\end{split}
\label{eq:NSI_weak_charge}
\end{equation}

\noindent The first term of Equation~\ref{eq:NSI_weak_charge} includes the flavor conserving interactions, as indicated by the $\ell\ell$ indices of the NSI parameters. Since the outgoing neutrino has the same flavor as in the SM, these interfere with the SM contribution. The second term describes interactions in which the neutrino changes flavor in the interaction; since the outgoing neutrino flavor differs from the SM one, these do not interfere and add incoherently. For the reactor $\bar\nu_e$ flux, $\ell = e$. The NSI cross section is obtained by substituting the weak charge in the CE$\nu$NS SM cross section in Equation~\ref{eq:cevns_sm_cross_section} by the flavor dependent weak charge shown in Equation~\ref{eq:NSI_weak_charge}.

\subsection{Neutrino Generalized Interactions (NGI)}

Neutrino generalized interactions (NGI) also consider interactions in the heavy mediator regime; however, this framework generalizes from NSI and enables the inclusion of all Lorentz invariants~\cite{Lindner_2017}. In this regime, the light vector and scalar mediator models of Sections~\ref{sec:light_vector_mediator} and~\ref{sec:light_scalar_mediator} reduce to effective NGI couplings. The formalism of Ref.~\cite{PhysRevD.111.075025} is followed, with the effective Lagrangian:

\begin{equation}
    \mathcal{L}_\mathrm{NC}^\mathrm{\text{NGI}} \supset \frac{G_F}{\sqrt{2}} \sum_{a=S,V} Q_{a}\left( \bar{\nu}_e \Gamma^{a} P_L \nu_e\right) \left( \bar{\mathcal{N}}\Gamma_{a} \mathcal{N}\right),
    \label{NGIint}
\end{equation}

\noindent where $\Gamma^{a} = \{\mathbb{I}, \gamma^{\mu}\}$ for the scalar ($a = S$) and vector ($a = V$) interactions respectively, $P_L$ is the left chirality projector, $\mathcal{N}$ denotes the nucleus, and $Q_{a}$ are the corresponding neutrino--nucleus charges, built from the quark-level couplings as shown below. Following the arguments in Ref.~\cite{PhysRevD.111.075025}, pseudoscalar, axial and tensor interactions are not considered, since they couple to the nuclear spin and would only receive contributions from $^{73}$Ge, which has a natural abundance of only 7.75\% (see Table~\ref{tab:ge_abundances}), with pseudoscalar interactions being further suppressed by a factor of order $T/M_{N}$.

The NGI CE$\nu$NS cross section for the scalar and vector interactions is written as follows:

\begin{equation}
\begin{split}
    \frac{d\sigma}{dT}^{\text{CE$\nu$NS}}_{\text{NGI}} =\frac{G_{F}^{2} M_{N}}{\pi}\,F^{2}(q^{2})
        \Bigg[ \left(Q_{w} + \frac{Q_{V}}{2}\right)^{2}\times \\
      \left(1 - \frac{T}{E} - \frac{M_{N}T}{2E^{2}}\right)
    + Q_{S}^{2}\,\frac{M_{N}T}{8 E^{2}} \Bigg],
\end{split}
\label{eq:ngi_cross_section}
\end{equation}

\noindent where~$Q_{w}$ is the SM weak charge from Equation~\ref{eq:cevns_weak_charge}. The vector charge, which interferes with the SM rate, is given by:

\begin{equation}
    Q_{V} = Z\left(2C_{u}^{V} + C_{d}^{V}\right) + N\left(C_{u}^{V} + 2C_{d}^{V}\right),
\label{eq:ngi_vector_charge}
\end{equation}

\noindent where $C_{q}^{V}$ ($q=u,d$) are the quark dependent couplings. Following the convention of Ref.~\cite{PhysRevD.111.075025}, no distinction is made between the neutrino and quark couplings, and the results are expressed in terms of the effective coupling $C_{q}^{a} = \sqrt{C_{\nu a}\, C_{qa}}$. Since $Q_{V}$ enters the cross section as $Q_{V}/2$ (Eq.~\ref{eq:ngi_cross_section}), Equation~\ref{eq:ngi_vector_charge} has the same structure as the flavor conserving term of the NSI weak charge (Eq.~\ref{eq:NSI_weak_charge}), with $C_{q}^{V}/2$ playing the role of $\epsilon_{\ell\ell}^{qV}$. Lastly, the scalar charge is:

\begin{equation}
\begin{split}
    Q_{S} &= Z\left(C_{u}^{S}\;\tfrac{m_{p}}{m_{u}}\, f_{T_u}^{\,p}
                  + C_{d}^{S}\;\tfrac{m_{p}}{m_{d}}\, f_{T_d}^{\,p}\right) \\
          &\quad + N\left(C_{u}^{S}\;\tfrac{m_{n}}{m_{u}}\, f_{T_u}^{\,n}
                        + C_{d}^{S}\;\tfrac{m_{n}}{m_{d}}\, f_{T_d}^{\,n}\right).
\end{split}
\label{eq:ngi_scalar_charge}
\end{equation}

\noindent The scalar interaction flips the neutrino chirality and therefore requires a right-handed neutrino in the final state. Since this final state differs from that of the SM interaction, the two do not interfere, and the scalar contribution adds incoherently to the cross section. Since it enters the cross section only through $Q_S^2$, the rate is insensitive to the sign of the scalar couplings, and the resulting constraints are symmetric under $C^{S}_{q} \rightarrow -C^{S}_{q}$. Its contribution also grows with the recoil energy, unlike the vector term, which keeps the SM spectral shape. The quark masses are denoted by $m_{q}$ for $q=u,d$, and the proton and neutron masses are $m_{\mathfrak{n}}$ for $\mathfrak{n}=p,n$, respectively. The terms $f_{T_q}^{\mathfrak{n}}$ are the quark-mass contributions to the nucleon mass, with values $f_{T_u}^{\,p}=0.026$, $f_{T_d}^{\,p}=0.038$, $f_{T_u}^{\,n}=0.018$ and $f_{T_d}^{\,n}=0.056$, taken from Ref.~\cite{Del_Nobile_2022}, as used in Ref.~\cite{PhysRevD.111.075025}.

\subsection{Light Vector Mediator}
\label{sec:light_vector_mediator}

Contrary to NSI and NGI, light mediator models consider the regime in which the mediator mass is comparable to the transferred momentum, so the mediator propagator can no longer be reduced to a contact interaction~\cite{Lindner_2017,Cadeddu_2021}. For a new vector boson $Z'$ with mass $m_{Z'}$ and coupling $g_{Z'}$, arising from an additional U(1)$'$ gauge symmetry, the CE$\nu$NS cross section keeps the form of Eq.~\ref{eq:cevns_sm_cross_section}, with the weak charge replaced by
\begin{equation}
Q_{w} \rightarrow Q_{w} + Q_{Z'}
\label{eq:weak_charge_light_vector_mediator}
\end{equation}
\noindent where~\cite{Cadeddu_2021}:

\begin{equation}
    Q_{Z'} = \frac{3\,\kappa\,A\,g_{Z'}^{2}}{\sqrt{2}\,G_{F}\left(2M_{N}T + m_{Z'}^{2}\right)},
    \label{eq:light_vector_weak_charge}
\end{equation}
\noindent and $\kappa = Q'_{\nu_\ell}Q'_{q}$, with $Q'_{\nu_\ell}$ and $Q'_{q}$ the charges of the neutrino of flavor $\ell$ and of the quarks under the new symmetry. Two models are considered: universal and B$-$L. In both, the $Z'$ couples equally to the three neutrino flavors, and the $u$ and $d$ quarks carry the same charge, so the nucleon contributions $2Q'_{u}+Q'_{d}$ and $Q'_{u}+2Q'_{d}$ reduce to $3Q'_{q}$, resulting in the factor $3A$ in Eq.~\ref{eq:light_vector_weak_charge}. In the heavy mediator limit, $m_{Z'}^{2} \gg 2M_{N}T$, the $Z'$ propagator reduces to a contact interaction, and the light vector mediator becomes equivalent to vector NSI and NGI with $\epsilon_{\ell\ell}^{qV} = C_{q}^{V}/2 = \kappa\,g_{Z'}^{2}/(\sqrt{2}\,G_{F}\,m_{Z'}^{2})$. Since in both models the $Z'$ couples with the same charge to the three neutrino flavors and does not change the neutrino flavor at the interaction vertex, the resulting NSI are flavor conserving and equal for all $\ell$.

In the universal model, the $Z'$ couples with the same strength to all SM fermions, so $Q'_{f} = 1$ for every fermion $f$ and $\kappa = 1$. In the B$-$L model, the charge of each fermion under the new symmetry is given by its baryon number $B$ minus its lepton number $L$~\cite{Marshak:1979fm,Mohapatra:1980qe}, so $Q'_{q} = 1/3$, since each quark carries one third of a unit of baryon number, and $Q'_{\nu_\ell} = -1$, giving $\kappa = -1/3$. The B$-$L model is anomaly free, making it a theoretically well-motivated BSM extension, whereas the universal model, although not anomaly free, is widely used in the literature as a reference scenario for comparing experimental constraints~\cite{Cadeddu_2021}.

The $Z'$ also contributes to E$\nu$ES, where it shifts the electron vector coupling of Eq.~\ref{eq:eves_couplings_rc} as~\cite{Cerdeno:2016sfi,Cadeddu_2021}
\begin{equation}
    g_{V} \rightarrow g_{V} + \frac{Q'_{\nu_\ell}Q'_{e}\,g_{Z'}^{2}}{\sqrt{2}\,G_{F}\left(2m_{e}T_{e} + m_{Z'}^{2}\right)},
    \label{eq:light_vector_eves}
\end{equation}
\noindent with $Q'_{\nu_\ell}Q'_{e} = 1$ in both models, since $Q'_{e} = Q'_{\nu_\ell}$ for both; E$\nu$ES therefore cannot distinguish the universal and B$-$L models, and in both cases interferes constructively with the SM. Since $2m_{e}T_{e} \ll 2M_{N}T$, the E$\nu$ES contribution is strongly enhanced for light mediators, which improves the sensitivity at low $m_{Z'}$~\cite{DeRomeri:2022twg,ackermann2026newconstraintsphysicsstandard}.

\subsection{Light Scalar Mediator}
\label{sec:light_scalar_mediator}

A light scalar mediator with mass $m_{s}$ and universal coupling $g_{s}$ to neutrinos and quarks flips the neutrino chirality, so, similarly to the scalar NGI, it adds incoherently to the SM CE$\nu$NS cross section from Eq.~\ref{eq:cevns_sm_cross_section}~\cite{Lindner_2017,Cerdeno:2016sfi}:
\begin{equation}
    \frac{d\sigma}{dT}^{\text{CE$\nu$NS}}_{s} = \frac{d\sigma}{dT}^{\text{CE$\nu$NS}}_{\text{SM}}
    + \frac{M_{N}^{2}T\,Q_{S}^{2}}{4\pi E^{2}\left(2M_{N}T+m_{s}^{2}\right)^{2}}\,F^{2}(q^{2}),
    \label{eq:light_scalar_cevns}
\end{equation}

\noindent where $Q_{S}$ is the scalar charge of Eq.~\ref{eq:ngi_scalar_charge} with $C_{q}^{S} = g_{s}^{2}$. In the heavy mediator limit, $m_{s}^{2} \gg 2M_{N}T$, Eq.~\ref{eq:light_scalar_cevns} reduces to the scalar NGI term of Eq.~\ref{eq:ngi_cross_section} with effective couplings $C_{u}^{S} = C_{d}^{S} = \sqrt{2}\,g_{s}^{2}/(G_{F}\,m_{s}^{2})$.

The scalar mediator also contributes incoherently to E$\nu$ES~\cite{Cerdeno:2016sfi}:
\begin{equation}
    \frac{d\sigma}{dT_{e}}^{\text{E$\nu$ES}}_{s} = Z_{\text{eff}}(T_{e})\,\frac{g_{s}^{4}}{4\pi\left(2m_{e}T_{e} + m_{s}^{2}\right)^{2}}\,\frac{m_{e}^{2}T_{e}}{E^{2}}.
    \label{eq:light_scalar_eves}
\end{equation}
\noindent Unlike the vector case, this contribution neither interferes with the SM E$\nu$ES amplitude nor benefits from a coherent enhancement: it scales with $Z_{\text{eff}}$, whereas the CE$\nu$NS term scales with $Q_{S}^{2}$, which includes the comparatively large nucleon and quark mass ratio factors ($m_{\mathfrak{n}}/m_{q}$). As a result, including E$\nu$ES only slightly improves the scalar mediator constraints.

\subsection{Sterile Neutrino Oscillations}
\label{sec:sterile}

The last model analyzed in this work is the oscillation of active neutrinos into sterile states. Light sterile neutrinos with $\Delta m^{2}_{41} \sim 1$~eV$^{2}$ were proposed to explain several short-baseline anomalies~\cite{LSND:1996ubh,MiniBooNE:2013uba,Mention:2011rk,Barinov:2022wfh}, but their status remains unclear: the gallium anomaly is in strong tension with reactor, solar and KATRIN data~\cite{Giunti:2022btk}, a recent evaluation with the latest summation flux model suggests that the reactor anomaly may be ``revived'' at the $2.2\sigma$ level~\cite{Giunti:2026uaf}, and MicroBooNE has excluded the sterile neutrino interpretation of the LSND and MiniBooNE anomalies at 95\% C.L.~\cite{MicroBooNE:2025nll}. CE$\nu$NS provides a complementary probe of these oscillations, as explored with the first CONUS+ data~\cite{PhysRevD.111.075025}.

Since CE$\nu$NS is a neutral current process, it is equally sensitive to all active flavors, so oscillations among active neutrinos leave the rate unchanged. Oscillations into sterile states, which do not interact, would instead reduce it~\cite{Miranda:2020syh}. In the $3+1$ scenario, the three active neutrino flavors are extended by a single sterile one, together with a fourth mass state. Since the reactor flux consists only of $\bar\nu_e$, only $\bar\nu_e \rightarrow \bar\nu_s$ oscillations are relevant for CONUS+. Assuming that $\theta_{14}$ is the only non-zero active to sterile mixing angle, this amounts to weighting the weak charge in the cross section of Eq.~\ref{eq:cevns_sm_cross_section} by the $\bar\nu_e$ survival probability:
\begin{equation}
    Q_{w}^{2} \rightarrow Q_{w}^{2}\,P_{ee}(E),
\end{equation}
\noindent where the survival probability is one minus the oscillation probability into the sterile state,
\begin{equation}
    P_{ee}(E) = 1 - \sin^{2}2\theta_{14}\,\sin^{2}\!\left(\frac{\Delta m^{2}_{41}L}{4E}\right),
    \label{eq:sterile_pee}
\end{equation}
\noindent with $\Delta m^{2}_{41}$ the mass-squared splitting between the fourth and first mass states, $\theta_{14}$ the mixing angle between the electron flavor and the fourth mass state, and $L = 20.7$~m the baseline. Since $P_{ee}$ depends on the neutrino energy $E$, it must be integrated together with the reactor spectrum, modifying the shape of the predicted recoil spectrum rather than only rescaling it.

\section{Statistical Framework} \label{sec:statistical_framework}

A Gaussian negative log-likelihood test statistic ($nll$) is used to constrain the physical parameters $\boldsymbol{\theta}$ with the three detectors simultaneously.

\begin{figure*}
    \centering
    \includegraphics[width=1.0\linewidth]{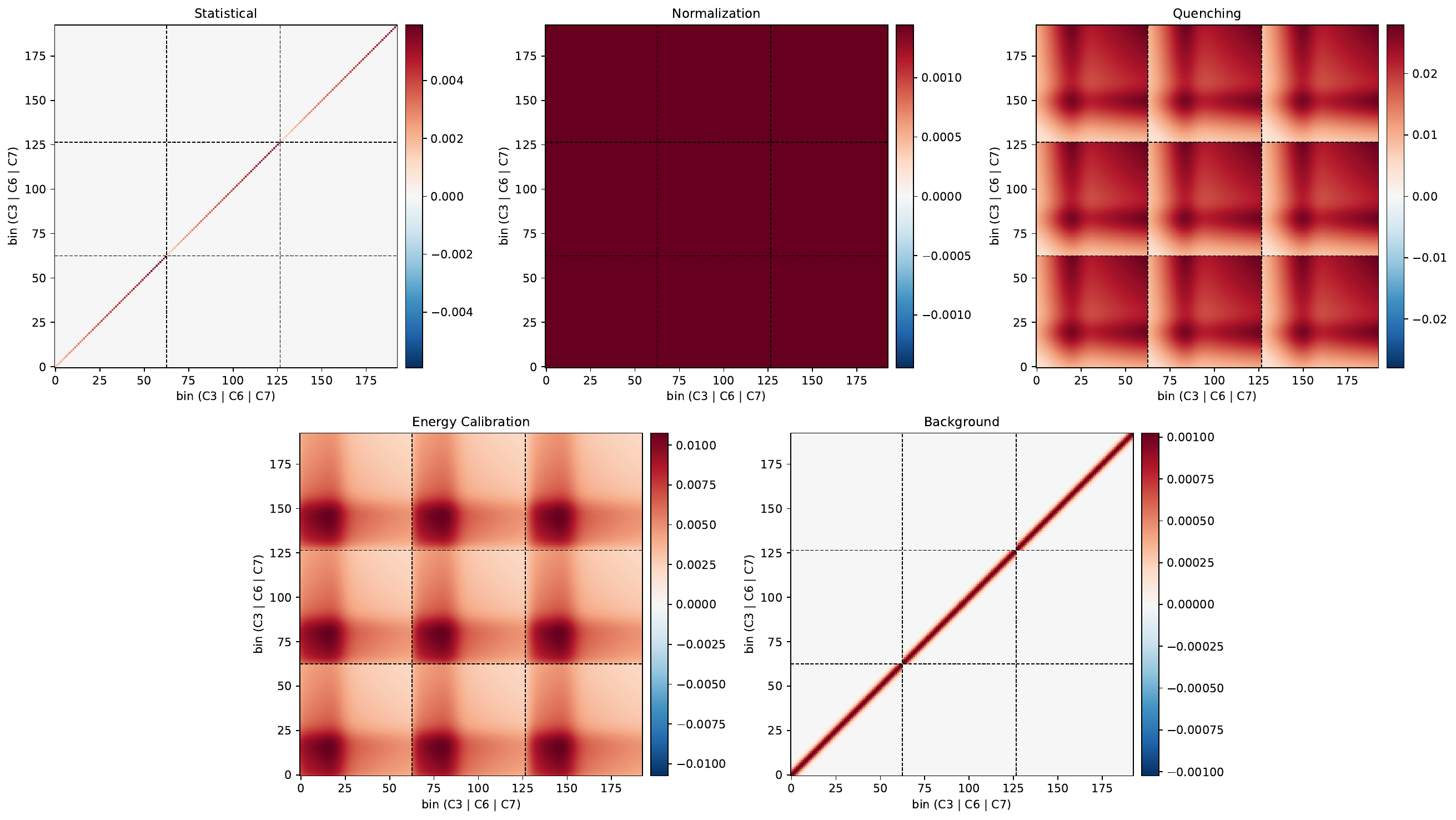}
    \caption{Fractional covariance matrices $V_{ij}/(x_i x_j)$ of the statistical, normalization, quenching, energy calibration and background components, for the 193 joint bins of C3, C6 and C7. The reference $x$ is $p+b$ for the statistical term, $b$ for the background term, and the SM prediction $p$ otherwise.
Each panel has its own color scale. The largest fractional values of the quenching and energy calibration terms appear at high energies, where the predicted signal is small; the corresponding covariances in events$^2$, which are concentrated in the signal region, are shown in Appendix~\ref{app:covariance_events}.}
    \label{fig:fractional_covariance_matrices}
\end{figure*}

Each detector contributes with a different number of 10 eVee wide bins contained between its threshold, specified in Table ~\ref{tab:detector_parameters}, and the 800 eVee high end of the region of interest: 63 bins for C3, 64 for C6 and 66 for C7. The measured excess $\mathbf{m}$ and the prediction $\mathbf{p}(\boldsymbol{\theta})$ are therefore vectors of 193 bins, which concatenate the three detectors:
\begin{equation}
   \mathbf{m} = \begin{pmatrix}\mathbf{m}^{\text{C3}}\\ \mathbf{m}^{\text{C6}}\\ \mathbf{m}^{\text{C7}}\end{pmatrix},\qquad
   \mathbf{p}(\boldsymbol{\theta}) = \begin{pmatrix}\mathbf{p}^{\text{C3}}(\boldsymbol{\theta})\\ \mathbf{p}^{\text{C6}}(\boldsymbol{\theta})\\ \mathbf{p}^{\text{C7}}(\boldsymbol{\theta})\end{pmatrix}.
\end{equation}
The excess in bin $i$ is defined as the number of reactor-on events minus the background of the CONUS+ combined fit, $m_i = n_i - b_i$, and $p_i(\boldsymbol{\theta})$ is the predicted number of events for the parameters $\boldsymbol{\theta}$.
The test statistic is
\begin{equation}
   nll(\boldsymbol{\theta}) = \left[\mathbf{m}-\mathbf{p}(\boldsymbol{\theta})\right]^{T} V(\boldsymbol{\theta})^{-1} \left[\mathbf{m}-\mathbf{p}(\boldsymbol{\theta})\right] + \ln\det V(\boldsymbol{\theta}),
   \label{eq:nll_joint}
\end{equation}
where $V(\boldsymbol{\theta})$ is the $193\times193$ covariance matrix of the joint bins.
It is the sum of five components:
\begin{equation}
    V(\boldsymbol{\theta}) = V^{\text{stat}}(\boldsymbol{\theta}) + V^{\text{norm}}(\boldsymbol{\theta}) + V^{\text{quench}}(\boldsymbol{\theta}) + V^{\text{calib}}(\boldsymbol{\theta}) + V^{\text{bkg}},
\end{equation}
corresponding to statistics, normalization, quenching, energy calibration and background respectively.
All components except $V^{\text{bkg}}$ depend on $\boldsymbol{\theta}$ through the prediction $\mathbf{p}(\boldsymbol{\theta})$. The uncertainty that each component produces on the total predicted signal is given in Table ~\ref{tab:cov_terms}, and the fractional covariance matrices are shown in Figure ~\ref{fig:fractional_covariance_matrices}.
The components are described below.

\begin{table}[h]
\centering
\begin{tabular}{lcc}
\toprule
Covariance Term & $\sigma_N$ [events] & (\% of $N_\text{\text{SM}}$) \\
\midrule
Statistical & 234 & (13.7\%) \\
Normalization & 65 & (3.8\%) \\
Quenching &  124 & (7.3\%) \\
Energy calibration & 136 & (8.0\%) \\
Background & 294 & (17.3\%) \\
\midrule
Total & 423 & (24.9\%) \\
\bottomrule
\end{tabular}
\caption{Uncertainty on the total predicted CE$\nu$NS events, $N_\text{\text{SM}} = 1701$, from each covariance term.}
\label{tab:cov_terms}
\end{table}

\subsection{Statistical} This component is a diagonal matrix, that accounts for the Poisson variance of the on-data following a prediction dependent Pearson approach ~\cite{Ji_2020}.
The diagonal elements are given by $V^{\text{stat}}_{ii} = p_i({\boldsymbol{\theta}}) + b_i$. In consistency checks by the CONUS+ collaboration ~\cite{conus_plus_run_2_analysis}, a factor of 1.3 is applied uniformly to the statistical variance to account for background description imperfections. That approach is not followed here, a background component $V^{\text{bkg}}$ is used instead, to account for normalization and shape effects in the background spectrum.

\subsection{Normalization} The normalization block of the covariance matrix is a fully correlated matrix, accounting for systematic effects of  CE$\nu$NS cross section (3.1\%), reactor antineutrino flux and spectrum (2.1\%), active germanium mass (0.7\%) and trigger efficiency (0.4\%). It is a single ${\boldsymbol{\theta}}$ dependent scale factor common to all 193 bins, given by: 
$V^{\text{norm}}_{ij}({\boldsymbol{\theta}}) = V^{\text{norm, frac}}_{ij}p_i({\boldsymbol{\theta}}) p_j({\boldsymbol{\theta}})$, where the fractional normalization matrix is $V^{\text{norm, frac}}_{ij}=\sigma_\text{norm}^2\boldsymbol{1_{193\times193}}$ and $\sigma_\text{norm} = 0.038$.

\subsection{Quenching} A covariance matrix propagates the uncertainty of the Lindhard parameter $k = k_0 \pm \sigma_k = 0.162 \pm 0.004$ to the predicted spectrum. It is constructed from $N_{t}=1000$ toy throws with a gaussian variation in the $k$ parameter, defined as $k_{l}'=k_{0}+\sigma_k z_{l}$ where $z_{l} \sim\mathcal{N}(0, 1)$. A prediction vector is calculated for each $k_{l}'$ toy throw, and a fractional covariance matrix is constructed as follows:
\begin{equation}
    V^{\text{quench, frac}}_{ij}=\frac{1}{N{_t}}\sum_{l=1}^{N_{t}}\frac{\left(p_{i}(k_{l}')-p_{i}(k_{0})\right)\left(p_{j}(k_{l}')-p_{j}(k_{0}) \right)}{p_{i}(k_{0}) p_{j}(k_{0}) },
\end{equation}
\noindent where $p_{i}(k_{0})$ and $p_{j}(k_{0})$ are the $i$th and $j$th bins of the prediction with the central value $k_{0}$. Since $k$ is common to all detectors, the matrix is correlated between detectors. This coincides with the conservative treatment reported in ~\cite{conus_plus_run_2_analysis}, where all prediction uncertainties are correlated between detectors. The parameter dependent quenching covariance matrix is calculated as:
\begin{equation}
    V^{\text{quench}}(\boldsymbol{\theta})_{ij}=p_{i}(\boldsymbol{\theta})p_{j}(\boldsymbol{\theta})V^{\text{quench, frac}}_{ij}.
\end{equation}

\subsection{Energy calibration} Following a similar treatment to the quenching parameter, a covariance matrix is constructed for the uncertainty in the energy calibration. This effect constitutes the largest source of systematic uncertainty in the results reported by CONUS+. Similarly, $N_{t}=1000$ toy throws are performed with a gaussian shift applied to the reconstructed energy, and a prediction is obtained with each toy: $E_{\text{rec}, l}'=E_{\text{rec}, 0} + \sigma_E z_{l}$, where $z_{l} \sim\mathcal{N}(0, 1)$. $\sigma_{E}$ is chosen as 3.85 eV to match the total 8\% relative effect of energy calibration uncertainty, as reported by CONUS+. 

\begin{multline}
  V^{\text{calib,frac}}_{ij} = \\
  \frac{1}{N_t}\sum_{l=1}^{N_t}
  \frac{\left(p_i(E'_{\text{rec},l}) - p_i(E_{\text{rec},0})\right)
        \left(p_j(E'_{\text{rec},l}) - p_j(E_{\text{rec},0})\right)}
       {p_i(E_{\text{rec},0})\, p_j(E_{\text{rec},0})} ,
\end{multline}

Following the conservative approach described above, the energy shift is taken as common to the three detectors, therefore the matrix is correlated between detectors. Analogously to the quenching block, for a set of physical parameters $\boldsymbol{\theta}$, the covariance matrix is:
\begin{equation}
    V^{\text{calib}}(\boldsymbol{\theta})_{ij}=p_{i}(\boldsymbol{\theta})p_{j}(\boldsymbol{\theta})V^{\text{calib, frac}}_{ij}.
\end{equation}

\subsection{Background}
The CONUS+ background model is built from simulated spectra of a variety of components. CONUS+ reports that this model does not describe the shape of the measured spectra perfectly. The combined detector fit, used in this study, has $\chi^2/\text{ndf} = 1.37$ for 381 effective degrees of freedom ($p = 7.1\times10^{-6}$), driven by the deviations in C6 and C3 ~\cite{conus_plus_run_2_analysis,conus_plus_run_2_letter}. The individual detector fits have similar imperfections, with a $\chi^2/\text{ndf}$ of 1.49 for C6, 1.03 for C7 and 1.61 for C3, with $p$-values from pseudo-experiments of $6.2\times10^{-4}$, $0.49$ and $5.0\times10^{-5}$ respectively ~\cite{conus_plus_run_2_analysis}. For C6 and C3, the deviations are found over the full ROI, with the largest local excess of data over the model for C3 reported between approximately 270 and 370 eV$_{ee}$. CONUS+ performs several consistency checks to assess the impact of the background-shape mismatch, including scaling the statistical variance of all bins in every detector uniformly by a factor of 1.3, cited as the smallest factor that results in $p>0.1$ ~\cite{conus_plus_run_2_analysis}. The mismatch is also found in the independent analysis of the CONUS+ run~2 data performed in Ref.~\cite{demirci2026probingphysicsstandardmodel}, where the SM fit with a fixed background shape gives $\chi^2/\text{dof} = 1.52$ over 192 bins, and the residuals show a wave-like structure, attributed to the background shape mismatch in C3 and C6.

Applying a common factor to the statistical variance treats the bins as independent from each other; however, the shape mismatch points instead at a correlated deviation,such as the excess in C3 reported by CONUS+, also seen as a wave-like structure in the residuals of Ref.~\cite{demirci2026probingphysicsstandardmodel}, which extend over several neighboring bins. Therefore, instead of a constant factor applied to the statistical variance, this work implements a covariance term that allows smooth, correlated variation of the background.

The background in bin $i$ is written as $b_i(1+\beta_i)$, where the vector $\boldsymbol{\beta}$ follows a multivariate Gaussian distribution with zero mean, variance $\sigma_b^2$, and correlation $\exp[-(E_{\text{rec, }i}-E_{\text{rec, }j})^2/2\ell_d^2]$ between bins $i$ and $j$ of the same detector $d$; bins of different detectors are uncorrelated, since each detector has its own background model. Marginalizing the likelihood over $\boldsymbol{\beta}$ adds the following term to the covariance matrix:
\begin{equation}
  V^{\text{bkg}}_{ij} =
  \begin{cases}
    \sigma_b^{2}\, b_i b_j \exp\!\left[-\dfrac{(E_{\text{rec, }i} - E_{\text{rec, }j})^2}{2\ell_d^{2}}\right], & i,j \in d,\\[4pt]
    0, & \text{otherwise},
  \end{cases}
  \label{eq:background_covariance}
\end{equation}
\noindent which is the squared-exponential kernel used to describe smooth backgrounds with Gaussian processes ~\cite{Frate:2017mai}, scaled by $b_i b_j$. Since the marginalization is exact, the matrix is computed analytically rather than from toy samples. As the background $b_i$ is fixed to the CONUS+ fit, this is the only term of the covariance matrix that does not depend on the parameters $\boldsymbol{\theta}$. The amplitude, $\sigma_{b} = 3.2\%$, is set to the value of the background model systematic uncertainty that CONUS+ obtains from its combined fit ~\cite{conus_plus_run_2_analysis,conus_plus_run_2_letter}.

The correlation length $\ell_d$ is set to the energy resolution of each detector, $\sigma_0 = \sigma_{\text{noise}}/\sqrt{8\ln 2}$, where $\sigma_{\text{noise}}$ is given by the FWHM values in Table ~\ref{tab:detector_parameters}. This gives 22.7 eV for C3, 22.1 eV for C6 and 22.0 eV for C7, approximately two bins. This ties the correlation length to a measured property of each detector instead of a free parameter, and makes the background term complementary to the statistical one, as detailed below.

The detector response smears the background spectrum over the detector energy resolution, so mismatches between the simulated and measured backgrounds are also expected to vary smoothly on this scale. The correlation length is set to $\ell_d=\sigma_0$ to allow for neighboring bins to exhibit coherent deviations in this scale while progressively reducing their correlation with increasing energy separation. This is complementary to the statistical covariance, $V^{\text{stat}}_{ii} = p_i({\boldsymbol{\theta}}) + b_i$, which describes independent fluctuations in individual bins. The background covariance instead accounts for correlated variations in the spectral shape, due to event migration between nearby bins, which cannot be described by independent statistical fluctuations alone. Additionally, correlations over scales longer than $\sigma_0$ are not excluded, they can appear as sequences of overlapping correlated windows deviating in the same direction.

\section{Results}\label{sec:results}

\subsection{Weak Mixing Angle}

The value of the weak mixing angle obtained in this work at $1\sigma$ is
\begin{equation}
    \sin^{2}\theta_{W} = 0.224^{+0.023}_{-0.022},
    \label{eq:weak_mixing_angle_result}
\end{equation}
\noindent which is in excellent agreement with the value reported by the CONUS+ collaboration, $0.225 \pm 0.022$~\cite{conus_plus_run_2_letter}, supporting the signal prediction and statistical treatment followed in this analysis. It is also in excellent agreement with the independent analysis of the CONUS+ run 2 data in Ref.~\cite{corona2026consistentneutrinodeterminationlowenergy}, which obtains $0.222^{+0.023}_{-0.021}$.

\begin{figure}[h]
    \centering
    \includegraphics[width=\linewidth]{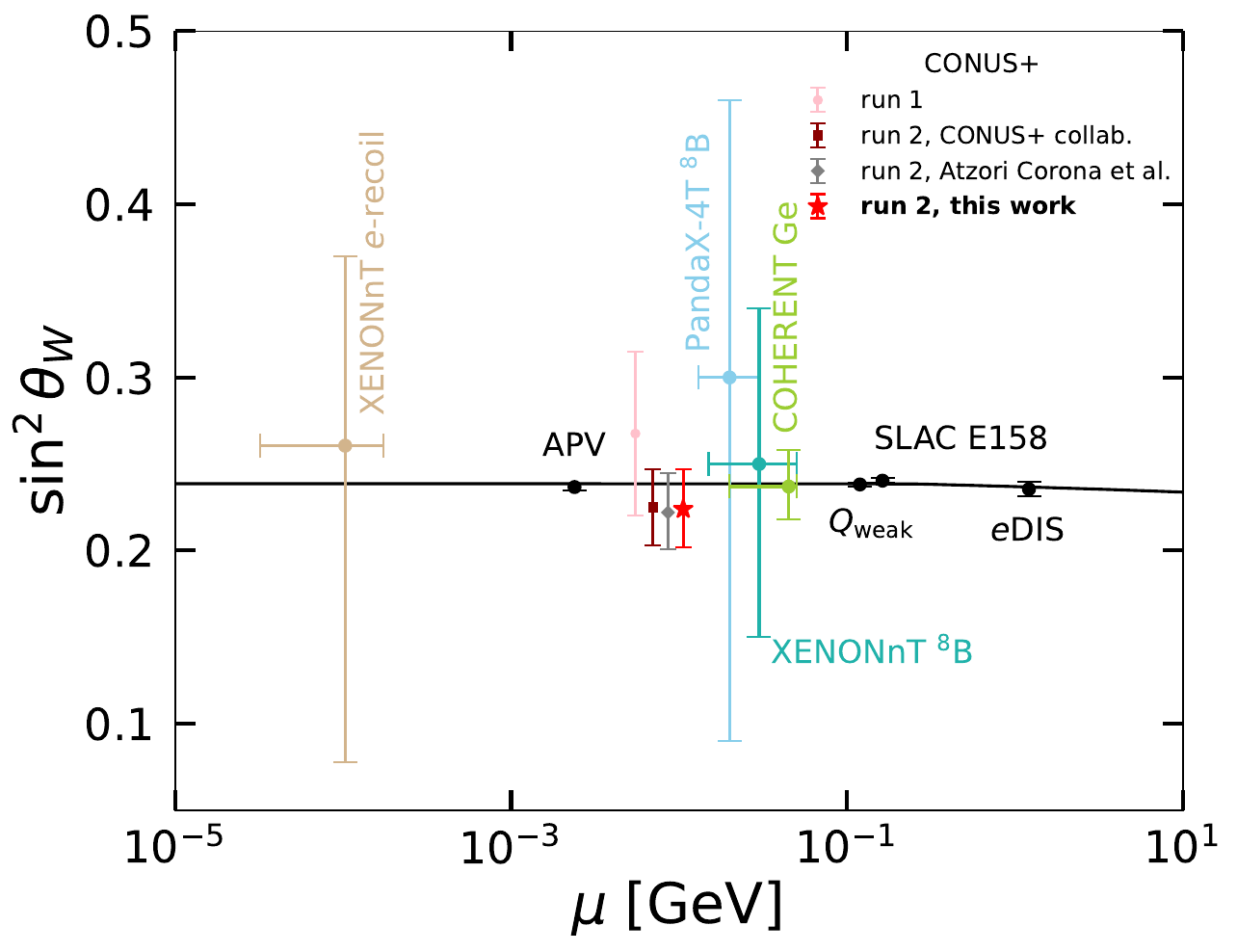}
    \caption{Running of the weak mixing angle in the $\overline{\mathrm{MS}}$ scheme as a function of the energy scale $\mu$~\cite{Erler:2017knj,ParticleDataGroup:2024cfk}, with each measurement shown at its characteristic momentum transfer. The CONUS+ determinations, from run 1~\cite{alpizar_conus_plus_run_1} and from run 2 by the CONUS+ collaboration~\cite{conus_plus_run_2_letter}, by Ref.~\cite{corona2026consistentneutrinodeterminationlowenergy} and in this work, are slightly shifted in energy scale for clarity. Measurements from other experiments are also shown~\cite{Antypas_2018,Prescott:1979dh,SLACE158:2005uay,Qweak:2018tjf,ParticleDataGroup:2024cfk,AtzoriCorona:2026wbu,maity2025constraintweakmixingangle,De_Romeri_2025}.}
    \label{fig:weakMixingAngle_run_2}
\end{figure}

Figure~\ref{fig:weakMixingAngle_run_2} compares this result with the other determinations from CONUS+ data and with measurements from other experiments, together with the running of the weak mixing angle predicted by the renormalization group equations (RGE) in the $\overline{\mathrm{MS}}$ scheme~\cite{Erler:2017knj,ParticleDataGroup:2024cfk}. The measurements shown include atomic parity violation (APV)~\cite{ParticleDataGroup:2024cfk,Antypas_2018}, elastic electron--proton scattering (Q$_\mathrm{weak}$)~\cite{Qweak:2018tjf}, M{\o}ller scattering (SLAC E158)~\cite{SLACE158:2005uay}, electron--deuteron deep inelastic scattering (eDIS)~\cite{Prescott:1979dh}, neutrino--electron scattering (XENONnT)~\cite{maity2025constraintweakmixingangle}, and CE$\nu$NS from spallation neutron source neutrinos (COHERENT Ge)~\cite{AtzoriCorona:2026wbu}, solar neutrinos (PandaX-4T and XENONnT)~\cite{De_Romeri_2025}, and the CONUS+ run 1 data~\cite{alpizar_conus_plus_run_1}.

The CONUS+ results for $\sin^{2}\theta_{W}$ are consistent with all the other measurements within $1\sigma$. Measurements using electrons (APV, Q$_\mathrm{weak}$, SLAC E158 and eDIS) have significantly smaller uncertainties than those using neutrinos (CONUS+, XENONnT, PandaX-4T and COHERENT). The uncertainty obtained in this work is significantly smaller than those of the analyses of the CONUS+ run 1 data~\cite{alpizar_conus_plus_run_1,PhysRevD.111.075025,ackermann2026newconstraintsphysicsstandard,Chattaraj:2025fvx,DeRomeri:2026dac}, and comparable to that of the COHERENT germanium determination~\cite{AtzoriCorona:2026wbu}.

\subsection{Magnetic Moment}

\begin{figure}[h]
    \centering
    \includegraphics[width=\linewidth]{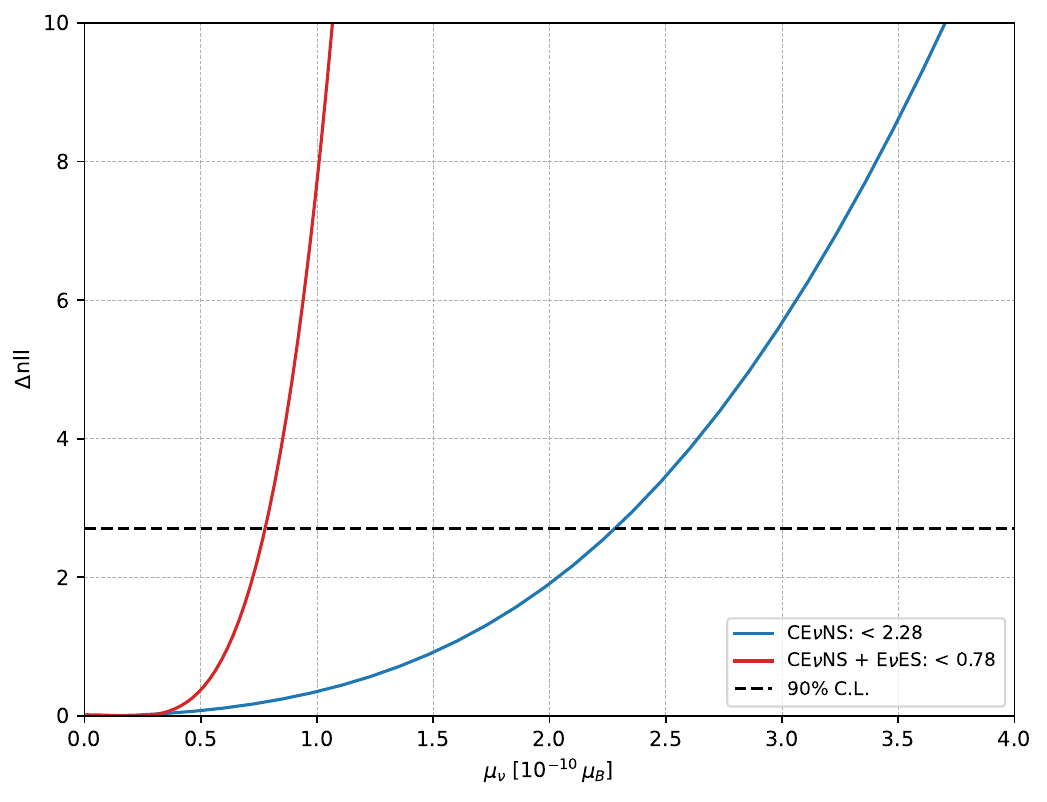}
    \caption{Negative log-likelihood profiles of the neutrino magnetic moment obtained in this work, considering only the CE$\nu$NS contribution (blue) and both CE$\nu$NS and E$\nu$ES (red). The dashed line indicates the 90\% C.L. threshold, $\Delta nll = 2.71$, and the corresponding upper limits given in the legend are in units of $10^{-10}\,\mu_{B}$.}
    \label{fig:magnetic_moment_profile}
\end{figure}

\begin{figure}[h]
    \centering
    \includegraphics[width=\linewidth]{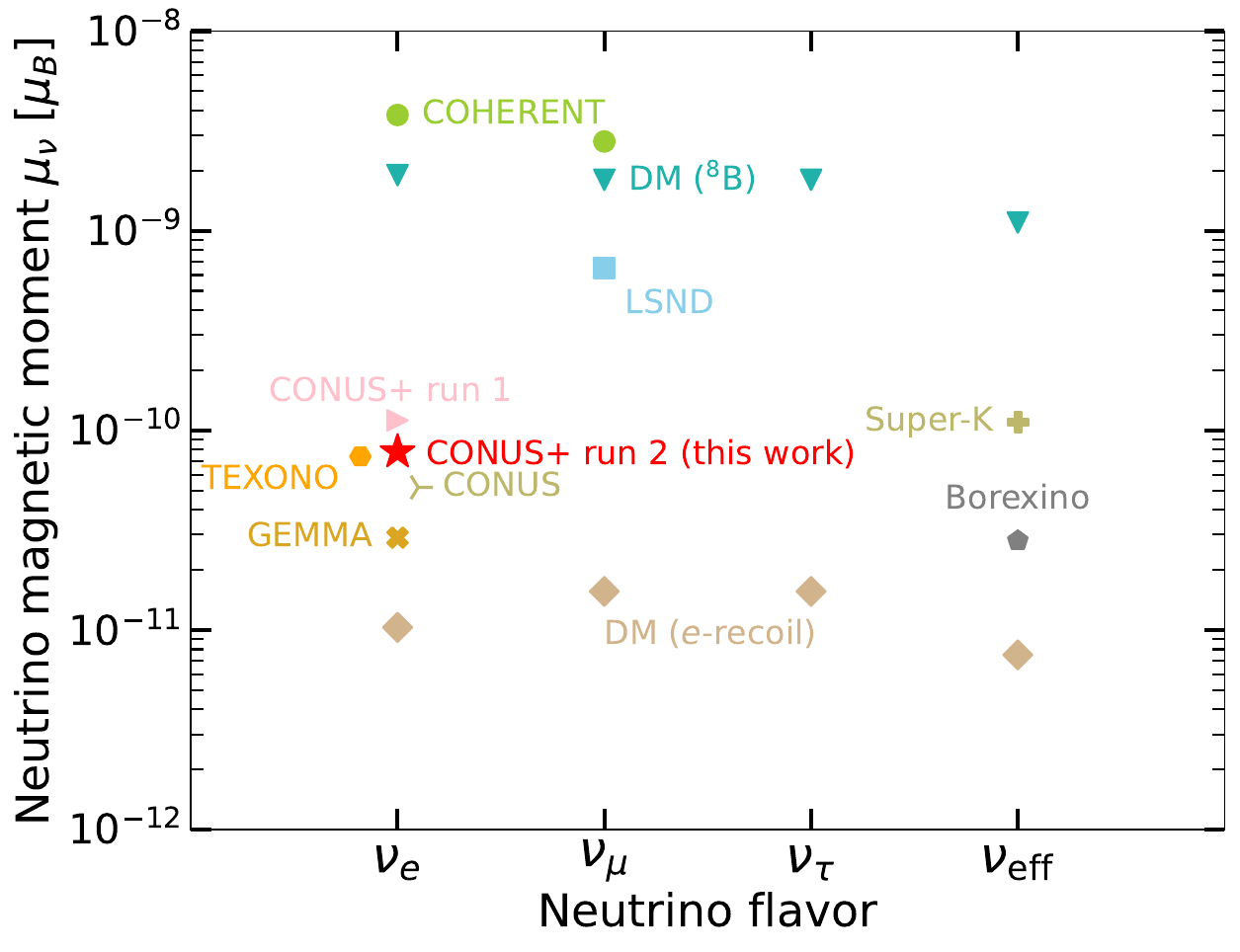}
    \caption{90\% C.L. upper limits on the neutrino magnetic moment for each neutrino flavor and for the effective magnetic moment $\nu_{\mathrm{eff}}$. The CE$\nu$NS + E$\nu$ES limit obtained in this work from CONUS+ run 2 is shown as a red star, together with the CE$\nu$NS + E$\nu$ES limit from the CONUS+ run 1 data~\cite{Chattaraj:2025fvx}. Limits from other reactor experiments (TEXONO~\cite{TEXONO:2006xds}, GEMMA~\cite{Beda:2012zz}, CONUS~\cite{ackermann2026newconstraintsphysicsstandard}), from CE$\nu$NS in COHERENT~\cite{DeRomeri:2022twg}, from dark matter direct detection experiments via solar $^{8}$B CE$\nu$NS~\cite{DeRomeri:2024hvc} and electron recoils~\cite{Giunti:2023yha}, and from LSND~\cite{LSND:2001akn}, Super-Kamiokande~\cite{Super-Kamiokande:2004wqk} and Borexino~\cite{Borexino:2017fbd} are also shown.}
    \label{fig:MagneticMomentLimits_run_2}
\end{figure}

The limits obtained on the neutrino magnetic moment from the $nll$ analysis of the CONUS+ data are presented in Fig.~\ref{fig:MagneticMomentLimits_run_2}. At 90\% C.L., the bound obtained in this work is $\mu_{\nu} < 2.28\times10^{-10}\,\mu_{B}$ when only the CE$\nu$NS contribution is considered, and $\mu_{\nu} < 7.8\times10^{-11}\,\mu_{B}$ when both CE$\nu$NS and E$\nu$ES are included; the corresponding profiles are shown in Fig.~\ref{fig:magnetic_moment_profile}. These limits improve on those obtained from the CONUS+ run 1 data, $1.12\times10^{-10}\,\mu_{B}$ from CE$\nu$NS and E$\nu$ES~\cite{Chattaraj:2025fvx} and $5.6\times10^{-10}\,\mu_{B}$ from CE$\nu$NS only~\cite{alpizar_conus_plus_run_1,AtzoriCorona:2025ygn}.

The CE$\nu$NS + E$\nu$ES limit is comparable to that of TEXONO~\cite{TEXONO:2006xds} and about a factor of three weaker than that of GEMMA~\cite{Beda:2012zz}, while the CONUS experiment sets a more stringent constraint, $\mu_{\nu} < 5.18\times10^{-11}\,\mu_{B}$~\cite{ackermann2026newconstraintsphysicsstandard}, due to to its larger exposure and broader energy region for E$\nu$ES. The most stringent limits come from electron recoils in dark matter direct detection experiments~\cite{Giunti:2023yha}, about an order of magnitude below the result of this work. Limits from CE$\nu$NS in COHERENT~\cite{DeRomeri:2022twg} and from solar $^{8}$B neutrinos in dark matter detectors~\cite{DeRomeri:2024hvc} are also shown.

\subsection{Millicharge}

\begin{figure}[h]
    \centering
    \includegraphics[width=\linewidth]{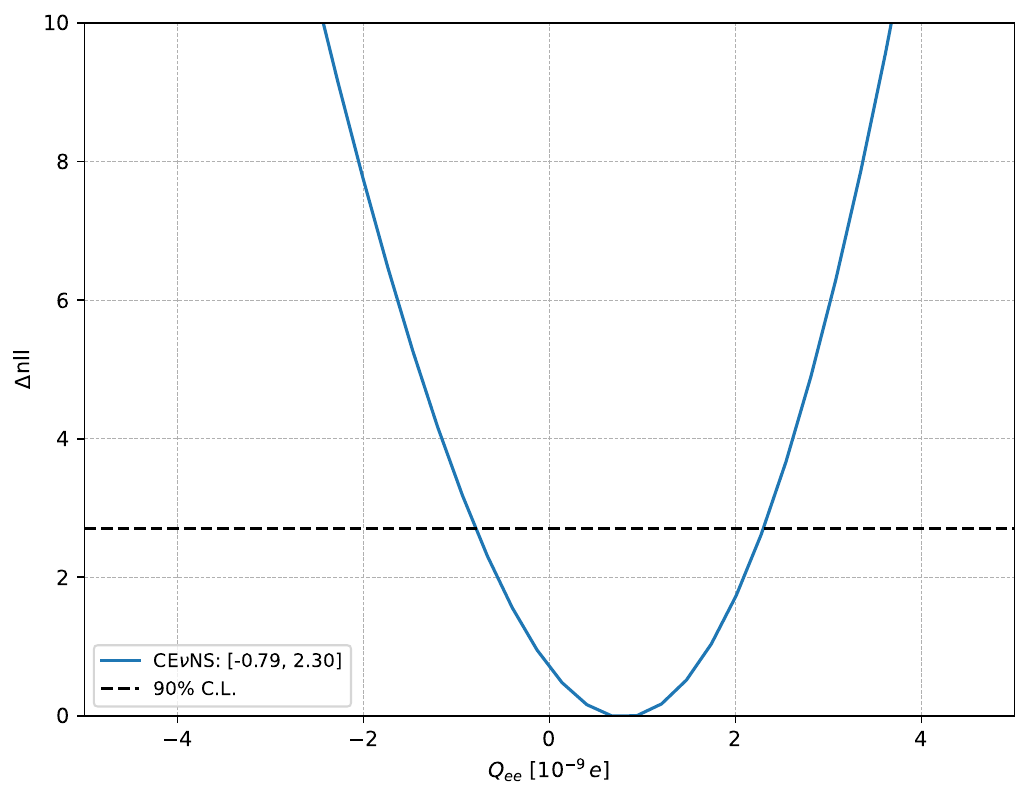}
    \caption{Negative log-likelihood profile of the neutrino millicharge $Q_{ee}$ obtained in this work considering only the CE$\nu$NS contribution. The dashed line indicates the 90\% C.L. threshold, $\Delta nll = 2.71$, and the corresponding allowed interval is given in the legend in units of $10^{-9}\,e$.}
    \label{fig:millicharge_profile}
\end{figure}

\begin{figure}[h]
    \centering
    \includegraphics[width=\linewidth]{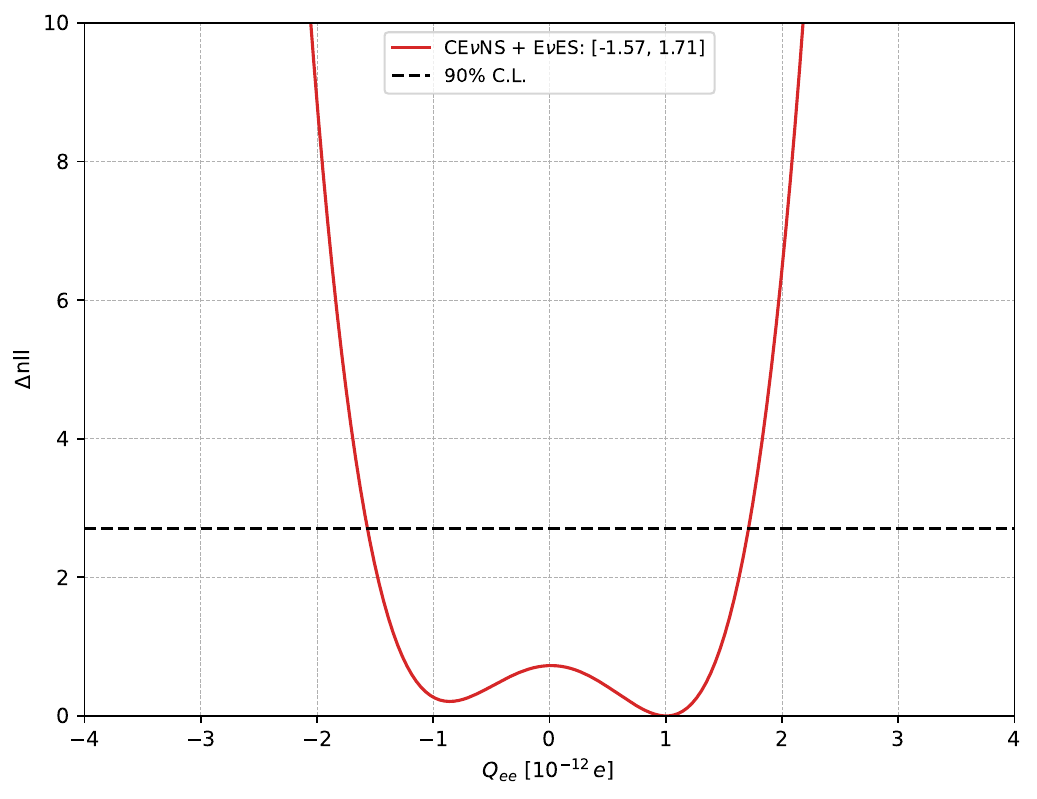}
    \caption{Negative log-likelihood profile of the neutrino millicharge $Q_{ee}$ obtained in this work considering both Millicharge profile CE$\nu$NS and+ E$\nu$ES. The dashed line indicates the 90\% C.L. threshold, $\Delta nll = 2.71$, and the corresponding allowed interval is given in the legend in units of $10^{-12}\,e$.}
    \label{fig:millicharge_profile_eves}
\end{figure}

The 90\% C.L. intervals obtained in this work for the electron neutrino millicharge are
\begin{equation}
    -0.79\times10^{-9} < Q_{ee}/e < 2.30\times10^{-9}
    \label{eq:millicharge_cevns_result}
\end{equation}
\noindent considering only the CE$\nu$NS contribution, and
\begin{equation}
    -1.57\times10^{-12} < Q_{ee}/e < 1.71\times10^{-12}
    \label{eq:millicharge_eves_result}
\end{equation}
\noindent when E$\nu$ES is also included. The corresponding profiles are shown in Figs.~\ref{fig:millicharge_profile} and~\ref{fig:millicharge_profile_eves}. Including E$\nu$ES improves the constraint by about three orders of magnitude, since the $1/q^{2}$ term is enhanced by the small electron mass and recoil energy (Eq.~\ref{eq:millicharge_eves}), in agreement with the behavior found in Ref.~\cite{AtzoriCorona:2025ygn}. The CE$\nu$NS + E$\nu$ES profile shows two nearly degenerate minima at $Q_{ee} \approx \pm 1\times10^{-12}\,e$, because at low recoil energies the term quadratic in $Q_{ee}$ dominates and increases the rate for both signs of the millicharge; the SM value, $Q_{ee} = 0$, lies well within the allowed interval, and no evidence for a non-zero millicharge is found. As discussed in Sec.~\ref{sec:millicharge_theory}, these limits apply to Dirac neutrinos.

These results are compared with other experiments and analyses in Table~\ref{tab:millicharge}. The CE$\nu$NS-only interval improves by about an order of magnitude on the one obtained from the CONUS+ run 1 data~\cite{Chattaraj:2025fvx}, and the CE$\nu$NS + E$\nu$ES interval is slightly more stringent than its run 1 counterpart~\cite{Chattaraj:2025fvx}. The latter is comparable to the limits from other reactor experiments using germanium detectors, CONUS~\cite{ackermann2026newconstraintsphysicsstandard} and GEMMA~\cite{BRUDANIN20162605}, and more stringent than those from Dresden-II and COHERENT~\cite{AtzoriCorona:2022qrf}, while TEXONO sets a stronger constraint~\cite{Chen:2014dsa}.The analyses of Ref.~\cite{AtzoriCorona:2025ygn} obtain more stringent limits from the CONUS+ run 1 and TEXONO data. Note that those analyses differ from this work in several aspects, including the description of E$\nu$ES: they use the equivalent photon approximation (EPA), which accounts for atomic ionization effects that enhance the millicharge signal at low recoil energies, while this work uses the more conservative free electron approximation (FEA) with $Z_{\text{eff}}(T_{e})$~\cite{AtzoriCorona:2022qrf}. The most stringent bounds come from solar neutrino electron recoils in xenon dark matter detectors~\cite{Giunti:2023yha}.

\begin{table*}[htpb!]
\centering
\caption{90\% C.L. limits on the electron neutrino millicharge $Q_{ee}$ from this work and from other experiments and analyses. Intervals are given where available; otherwise the upper limit on $|Q_{ee}|$ is shown. Unless marked otherwise, E$\nu$ES is described with the FEA and $Z_{\text{eff}}(T_{e})$. Results marked with $^{*}$ use the EPA and those with $^{\dagger}$ an ab initio atomic calculation (MCRRPA); the limit marked with $^{\ddagger}$ is derived from the corresponding magnetic moment limit. The Dresden-II bound corresponds to the HMK reactor flux and Fef quenching.}
\label{tab:millicharge}
\begin{tabular}{l l c}
\hline
Data set (analysis) & Process & $Q_{ee}$ [$10^{-12}\,e$] \\
\hline
CONUS+ run 2 (this work) & CE$\nu$NS & $[-790,\ 2300]$ \\
CONUS+ run 2 (this work) & CE$\nu$NS + E$\nu$ES & $[-1.57,\ 1.71]$ \\
CONUS+ run 1~\cite{Chattaraj:2025fvx} & CE$\nu$NS & $[-4900,\ 32200]$ \\
CONUS+ run 1~\cite{Chattaraj:2025fvx} & CE$\nu$NS + E$\nu$ES & $[-1.8,\ 1.9]$ \\
CONUS+ run 1~\cite{AtzoriCorona:2025ygn} & CE$\nu$NS + E$\nu$ES$^{*}$ & $[-0.6,\ 0.6]$ \\
TEXONO~\cite{AtzoriCorona:2025ygn} & CE$\nu$NS + E$\nu$ES$^{*}$ & $[-1.2,\ 1.2]$ \\
TEXONO~\cite{Chen:2014dsa} & E$\nu$ES$^{\dagger}$ & $< 1.0$ \\
GEMMA~\cite{BRUDANIN20162605} & E$\nu$ES & $< 2.7$ \\
CONUS~\cite{ackermann2026newconstraintsphysicsstandard} & E$\nu$ES$^{\ddagger}$ & $< 1.76$ \\
Dresden-II~\cite{AtzoriCorona:2022qrf} & CE$\nu$NS + E$\nu$ES & $[-8.6,\ 8.7]$ \\
COHERENT CsI~\cite{AtzoriCorona:2022qrf} & CE$\nu$NS + E$\nu$ES & $[-500,\ 500]$ \\
PandaX-4T + LZ + XENONnT~\cite{Giunti:2023yha} & E$\nu$ES (solar) & $[-0.20,\ 0.70]$ \\
\hline
\end{tabular}
\end{table*}

\subsection{Charge Radius}

\begin{figure}[h]
    \centering
    \includegraphics[width=\linewidth]{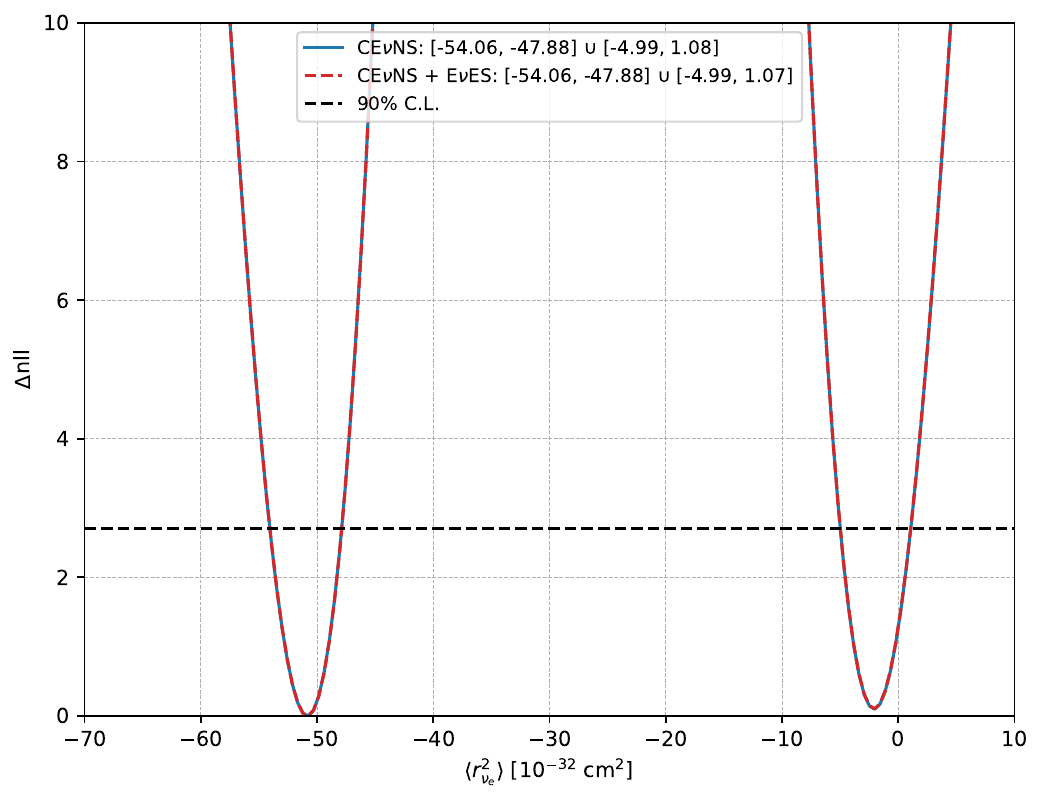}
    \caption{Negative log-likelihood profiles of the electron neutrino charge radius obtained in this work, considering only the CE$\nu$NS contribution (blue) and both CE$\nu$NS and E$\nu$ES (dashed red). The dashed black line indicates the 90\% C.L. threshold, $\Delta nll = 2.71$, and the corresponding allowed intervals are given in the legend in units of $10^{-32}\,\text{cm}^{2}$.}
    \label{fig:charge_radius_profile_eves}
\end{figure}

The 90\% C.L. allowed intervals obtained in this work for the electron neutrino charge radius are
\begin{equation}
    \langle r^{2}_{\nu_{e}}\rangle \in [-54.06,\ -47.88] \cup [-4.99,\ 1.08]\times10^{-32}\,\text{cm}^{2}
    \label{eq:charge_radius_result}
\end{equation}
\noindent considering only the CE$\nu$NS contribution, and $[-54.06,\ -47.88] \cup [-4.99,\ 1.07]\times10^{-32}\,\text{cm}^{2}$ when E$\nu$ES is also included. The corresponding profiles are shown in Fig.~\ref{fig:charge_radius_profile_eves}.The CE$\nu$NS and CE$\nu$NS + E$\nu$ES profiles are practically indistinguishable. As anticipated in Sec.~\ref{sec:theory}, the charge radius contribution has no $1/q^{2}$ enhancement at low recoil energies and amounts to a constant shift in $\sin^{2}\theta_W$, which substantially modifies the strongly suppressed proton coupling $g_{p}^{V}$ in CE$\nu$NS but changes the much larger electron vector coupling $g_{V}$ of E$\nu$ES only slightly.

The second allowed interval corresponds to the degeneracy discussed in the theory section, where the shifted proton coupling reverses the sign of $Q_{w}$ while approximately preserving its magnitude. The SM prediction, $\langle r^{2}_{\nu_{e}}\rangle_{\text{SM}} = -0.83\times10^{-32}\,\text{cm}^{2}$~\cite{AtzoriCorona:2022qrf}, lies within the main allowed interval.

These results are compared with other experiments and analyses in Table~\ref{tab:charge_radius}. The main interval obtained in this work significantly improves on the CONUS+ run 1 results~\cite{Chattaraj:2025fvx,AtzoriCorona:2025ygn}, and its upper bound is more stringent than those from the combined Dresden-II and COHERENT analysis~\cite{AtzoriCorona:2022qrf} and from E$\nu$ES measurements at reactors and accelerators~\cite{Vidyakin:1992nf,TEXONO:2009knm,LSND:2001akn}, while its lower bound is slightly less stringent than that of TEXONO~\cite{TEXONO:2009knm}. Since E$\nu$ES measurements do not present the degeneracy of CE$\nu$NS, they exclude the second allowed interval.

\begin{table*}[htpb!]
\centering
\caption{90\% C.L. limits on the electron neutrino charge radius $\langle r^{2}_{\nu_{e}}\rangle$ from this work and from other experiments and analyses. Intervals are given where available; otherwise the upper limit on $|\langle r^{2}_{\nu_{e}}\rangle|$ is shown. The Dresden-II + COHERENT result corresponds to the Fef quenching and considers only diagonal charge radii.}
\label{tab:charge_radius}
\begin{tabular}{l l c}
\hline
Data set (analysis) & Process & $\langle r^{2}_{\nu_{e}}\rangle$ [$10^{-32}\,\text{cm}^{2}$] \\
\hline
CONUS+ run 2 (this work) & CE$\nu$NS & $[-54.06,\ -47.88] \cup [-4.99,\ 1.08]$ \\
CONUS+ run 2 (this work) & CE$\nu$NS + E$\nu$ES & $[-54.06,\ -47.88] \cup [-4.99,\ 1.07]$ \\
CONUS+ run 2~\cite{demirci2026probingphysicsstandardmodel}& CE$\nu$NS & $[-54.21,\ -48.11] \cup [-4.70,\ 1.03]$ \\
CONUS+ run 1~\cite{Chattaraj:2025fvx} & CE$\nu$NS + E$\nu$ES & $[-59.76,\ 8.33]$ \\
CONUS+ run 1~\cite{AtzoriCorona:2025ygn} & CE$\nu$NS & $[-76,\ -57] \cup [-8,\ 11]$ \\
Dresden-II + COHERENT~\cite{AtzoriCorona:2022qrf} & CE$\nu$NS + E$\nu$ES & $[-7.1,\ 5]$ \\
TEXONO~\cite{TEXONO:2009knm} & E$\nu$ES & $[-4.2,\ 6.6]$ \\
LSND~\cite{LSND:2001akn} & E$\nu$ES & $[-5.94,\ 8.28]$ \\
Krasnoyarsk~\cite{Vidyakin:1992nf} & E$\nu$ES & $< 7.3$ \\
\hline
\end{tabular}
\end{table*}

\subsection{NSI}\label{subsec:nsi}
\begin{figure*}
    \centering
    \includegraphics[width=1.0\linewidth]{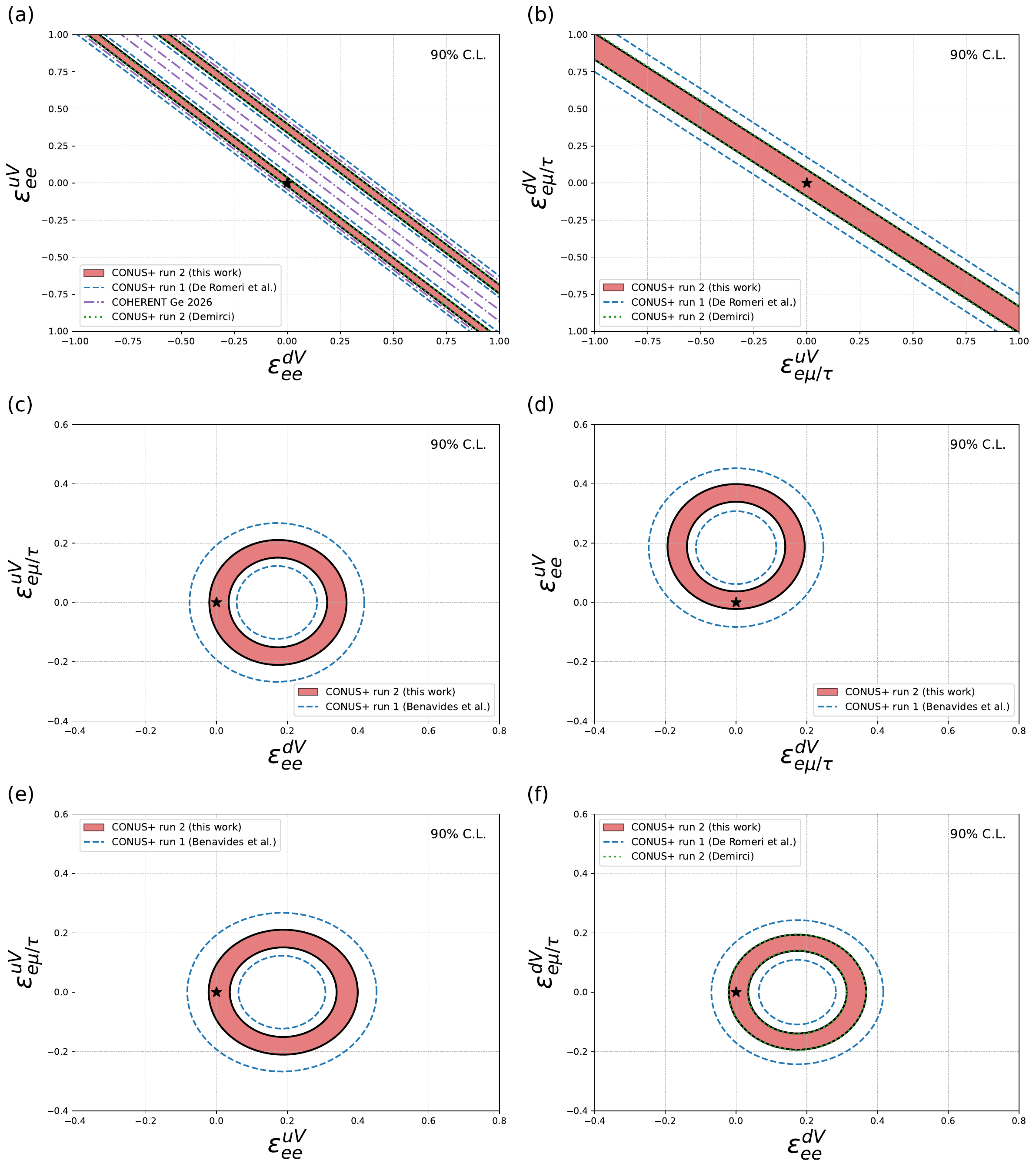}
    \caption{Allowed regions at 90\% C.L. for pairs of vector NSI couplings obtained from the CONUS+ run~2 data (red shaded regions with black contours): (a) $\epsilon^{dV}_{ee}$--$\epsilon^{uV}_{ee}$, (b) $\epsilon^{uV}_{e\mu/\tau}$--$\epsilon^{dV}_{e\mu/\tau}$, (c) $\epsilon^{dV}_{ee}$--$\epsilon^{uV}_{e\mu/\tau}$, (d) $\epsilon^{dV}_{e\mu/\tau}$--$\epsilon^{uV}_{ee}$, (e) $\epsilon^{uV}_{ee}$--$\epsilon^{uV}_{e\mu/\tau}$, and (f) $\epsilon^{dV}_{ee}$--$\epsilon^{dV}_{e\mu/\tau}$. All couplings not shown are set to zero. Other results are presented for comparison: the CONUS+ run~1 regions from Ref.~\cite{PhysRevD.111.075025} (panels a, b and f) and Ref.~\cite{mwvn-zgkr} (panels c, d and e) are shown as blue dashed lines, the CONUS+ run~2 regions from Ref.~\cite{demirci2026probingphysicsstandardmodel} as green dotted lines (panels a, b and f), and the COHERENT Ge 2026 region from Ref.~\cite{AtzoriCorona:2026wbu} as purple dash-dotted lines (panel a). The symbol $\star$ in all panels indicates the SM point (0, 0).}
    \label{fig:nsi_combined_6_panels_with_references}
\end{figure*}

The 90\% C.L. allowed contours for 6 combinations of NSI parameters obtained in this work are shown in Figure~\ref{fig:nsi_combined_6_panels_with_references}. In the flavor-conserving plane (panel (a)), the allowed region consists of two parallel bands with slope $-(Z+2N)/(2Z+N)$: one contains the SM point, and the other corresponds to the degenerate solution in which the NSI contribution reverses the sign of the weak charge, $Q_{\rm NSI}\simeq -Q_{\rm SM}$. When only flavor-changing couplings are present (panel (b)), no interference with the SM amplitude takes place, and a single band centered on the SM point is obtained. When a flavor-conserving and a flavor-changing coupling are varied simultaneously (panels (c) through (f)), the quadratic sum of both contributions results in ring-shaped allowed regions.

The constraints obtained in this work are more stringent than those derived from CONUS+ run~1 data in all six planes~\cite{PhysRevD.111.075025,mwvn-zgkr}, with the widths of the allowed bands and rings reduced by more than a factor of two. In the flavor-conserving plane, the allowed bands are also narrower than those obtained from the COHERENT Ge 2026 data~\cite{AtzoriCorona:2026wbu}. The results are in close agreement with the independent analysis of the CONUS+ run~2 data in Ref.~\cite{demirci2026probingphysicsstandardmodel}, which was performed with a binned Poisson likelihood, a fixed background shape, and a single signal normalization uncertainty: the allowed regions in panels (a), (b), and (f) are nearly indistinguishable.

The $1\sigma$ allowed intervals obtained when a single coupling is varied, with all others set to zero, are listed in Table~\ref{tab:nsi_1d}, together with those of Refs.~\cite{PhysRevD.111.075025,demirci2026probingphysicsstandardmodel}, which are quoted at the same confidence level. For the flavor-conserving couplings, two disjoint intervals are obtained, corresponding to the solution containing the SM point and the degenerate solution mentioned above. The intervals obtained in this work are narrower than the CONUS+ run~1 intervals by more than a factor of two, and agree with those of Ref.~\cite{demirci2026probingphysicsstandardmodel} within 0.003.

\begin{table*}[htpb!]
    \centering
    \caption{Allowed intervals at $1\sigma$ for vector NSI couplings, obtained by varying one coupling at a time with all others set to zero, compared with the CONUS+ run~1 results of Ref.~\cite{PhysRevD.111.075025} and the CONUS+ run~2 results of Ref.~\cite{demirci2026probingphysicsstandardmodel}.}
    \label{tab:nsi_1d}
    \begin{tabular}{lccc}
        \hline
        Coupling & This work & CONUS+ run~1~\cite{PhysRevD.111.075025} & CONUS+ run~2~\cite{demirci2026probingphysicsstandardmodel} \\
        \hline
        $\varepsilon^{uV}_{ee}$ & $[-0.005, 0.023] \cup [0.354, 0.382]$ & $[-0.037, 0.026] \cup [0.348, 0.411]$ & $[-0.003, 0.021] \cup [0.352, 0.379]$ \\
        $\varepsilon^{dV}_{ee}$ & $[-0.004, 0.021] \cup [0.326, 0.351]$ & $[-0.034, 0.024] \cup [0.322, 0.380]$ & $[-0.004, 0.020] \cup [0.326, 0.350]$ \\
        $\varepsilon^{uV}_{e\mu}, \varepsilon^{uV}_{e\tau}$ & $[-0.055, 0.055]$ & $[-0.123, 0.123]$ & $[-0.055, 0.055]$ \\
        $\varepsilon^{dV}_{e\mu}, \varepsilon^{dV}_{e\tau}$ & $[-0.050, 0.050]$ & $[-0.114, 0.114]$ & $[-0.051, 0.051]$ \\
        \hline
    \end{tabular}
\end{table*}

\subsection{\text{NGI}}\label{subsec:ngi}

\begin{figure*}
    \centering
    \includegraphics[width=1.0\linewidth]{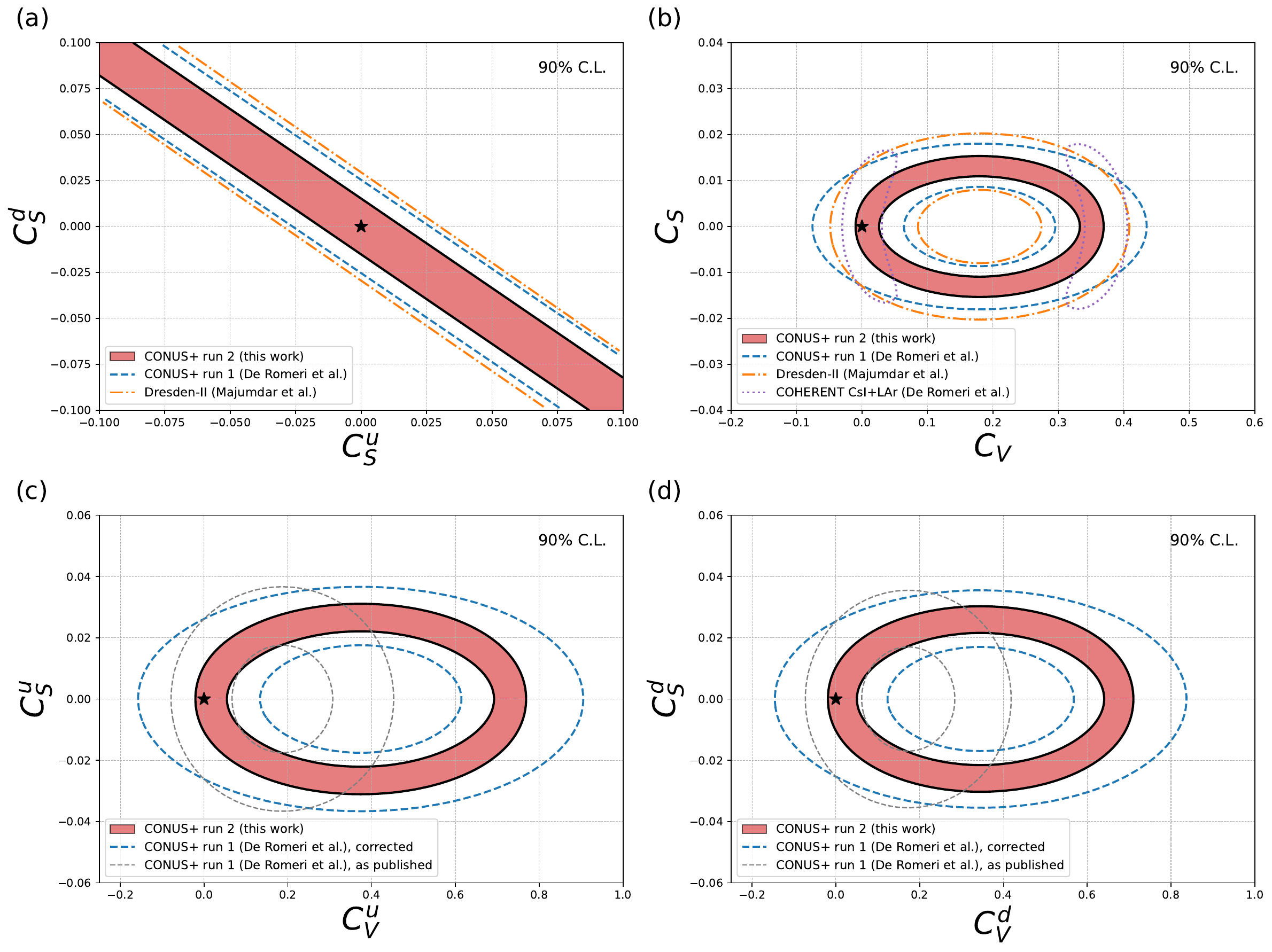}
    \caption{Allowed regions at 90\% C.L. for scalar and vector NGI couplings obtained from the CONUS+ run~2 data (red shaded regions with black contours): (a) $C^{u}_{S}$--$C^{d}_{S}$, (b) $C_{V}$--$C_{S}$, with universal quark couplings $C^{u}_{S} = C^{d}_{S} \equiv C_{S}$ and $C^{u}_{V} = C^{d}_{V} \equiv C_{V}$, (c) $C^{u}_{V}$--$C^{u}_{S}$, and (d) $C^{d}_{V}$--$C^{d}_{S}$. All couplings not shown are set to zero. For comparison, the CONUS+ run~1 regions from Ref.~\cite{PhysRevD.111.075025} are shown as blue dashed lines in all panels, and the Dresden-II~\cite{Majumdar:2022nby} and COHERENT CsI+LAr~\cite{DeRomeri:2022twg} regions, as shown in Ref.~\cite{PhysRevD.111.075025}, as orange dash-dotted and purple dotted lines in panels (a) and (b). In panels (c) and (d), the run~1 regions are shown with $C_V$ multiplied by two (blue dashed), correcting an erroneous factor of $1/2$ confirmed by the authors (further details are provided in the text), and as published (gray dashed). The symbol $\star$ in all panels indicates the SM point (0, 0).}
    \label{fig:ngi_combined_4_panels_with_references}
\end{figure*}

The NGI 90\% C.L. allowed regions obtained in this analysis are presented in Figure~\ref{fig:ngi_combined_4_panels_with_references}. Four variants are shown: (a) $C^{u}_{S}$--$C^{d}_{S}$, (b) $C_{V}$--$C_{S}$, with universal quark couplings $C^{u}_{S} = C^{d}_{S} \equiv C_{S}$ and $C^{u}_{V} = C^{d}_{V} \equiv C_{V}$, (c) $C^{u}_{V}$--$C^{u}_{S}$, and (d) $C^{d}_{V}$--$C^{d}_{S}$. Since the scalar interaction does not interfere with the SM, the scalar-only region in panel (a) is a single band, while the interference of the vector interaction with the SM produces the ring-shaped regions of panels (b) through (d). All regions are symmetric under $C^{q}_{S} \rightarrow -C^{q}_{S}$, as discussed in Sec.~\ref{sec:theory}, and the SM point lies inside the allowed region in all panels. The regions obtained in this work are narrower than those derived from the CONUS+ run~1 data~\cite{PhysRevD.111.075025}: the scalar band in panel (a) is narrower by a factor of about 1.7, and the ring in panel (b) is narrower by a factor of about 2 along $C_S$ and about 4 along $C_V$.

In the $(C_V, C_S)$ plane, the CONUS+ run~1 ring of Ref.~\cite{PhysRevD.111.075025} and that of the Dresden-II analysis of Ref.~\cite{Majumdar:2022nby} are centered at $C_V \simeq 0.18$, where the vector contribution cancels the SM weak charge for universal quark couplings, in agreement with this work. In the $(C^{u}_V, C^{u}_S)$ and $(C^{d}_V, C^{d}_S)$ planes, the published rings of Ref.~\cite{PhysRevD.111.075025} are centered at $C^{u}_{V} \simeq 0.187$ and $C^{d}_{V} \simeq 0.173$, half the cancellation points $2|Q_w|/(2Z+N) \simeq 0.37$ and $2|Q_w|/(Z+2N) \simeq 0.35$ that follow from Eqs.~\ref{eq:ngi_cross_section} and \ref{eq:ngi_vector_charge}. The authors of Ref.~\cite{PhysRevD.111.075025} have confirmed that these two panels contain an erroneous factor of $1/2$ in the vector coupling~\cite{SanchezGarcia_private}. Once their $C^{q}_V$ axis is multiplied by two, their run~1 rings are centered at the same points as those of this work, and the comparison shows the narrowing of the allowed regions obtained with the run~2 data. Both the published and the corrected contours are shown in panels (c) and (d).

\subsection{Light Vector and Scalar Mediators}\label{subsec:vector_mediators}

\begin{figure*}
    \centering
    \includegraphics[width=1.0\linewidth]{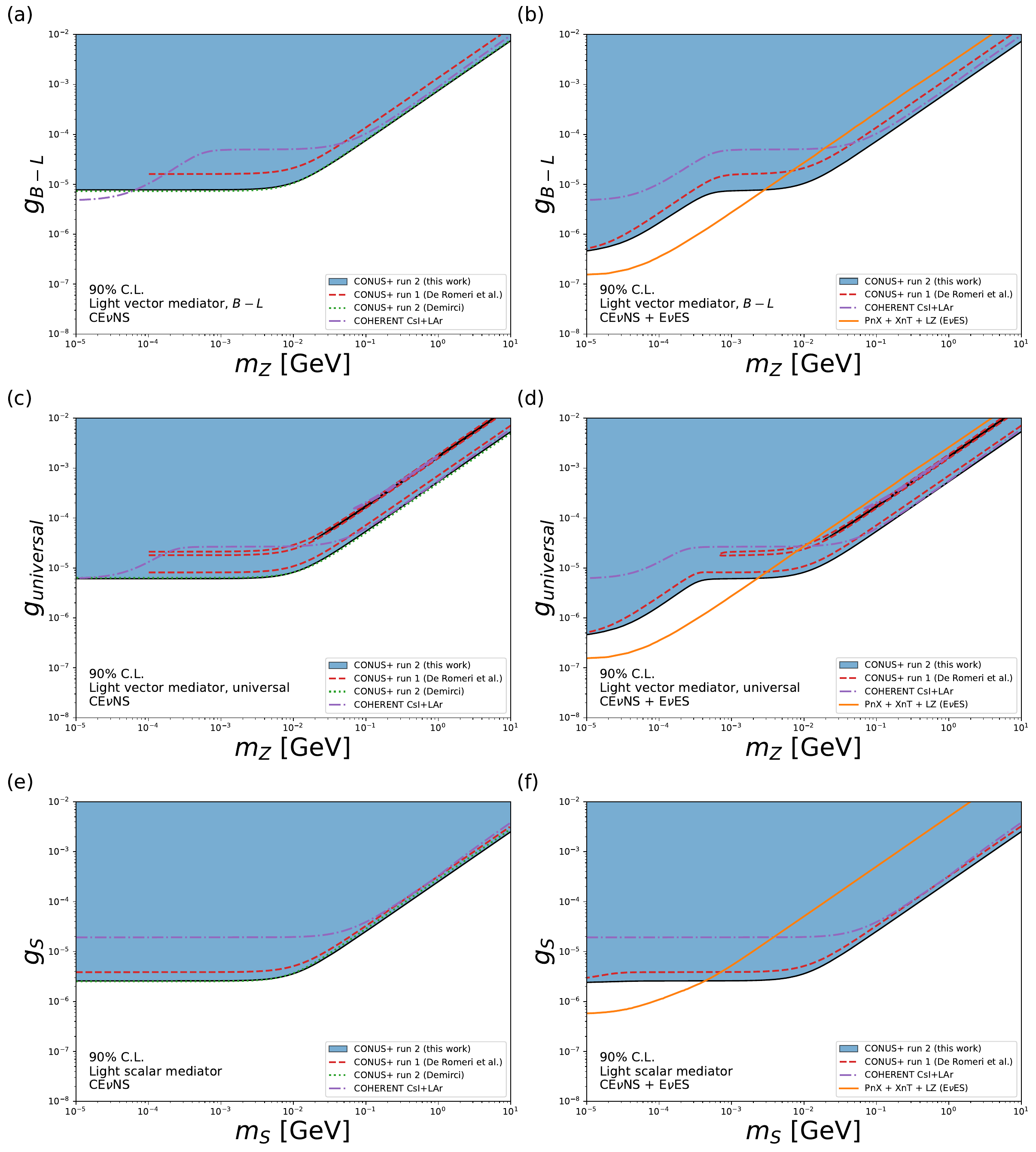}
    \caption{90\% C.L. exclusion regions for light mediators obtained from the CONUS+ run~2 data (blue shaded regions with black contours), considering only CE$\nu$NS (left) and both CE$\nu$NS and E$\nu$ES (right): (a, b) B$-$L vector, (c, d) universal vector, and (e, f) scalar mediator. For comparison, the CONUS+ run~1 limits from Ref.~\cite{PhysRevD.111.075025} are shown as red dashed lines (CE$\nu$NS only on the left, CE$\nu$NS + E$\nu$ES on the right), the CONUS+ run~2 limits from Ref.~\cite{demirci2026probingphysicsstandardmodel} as green dotted lines (left), the COHERENT CsI+LAr limits from Ref.~\cite{DeRomeri:2022twg} (which include E$\nu$ES on CsI) as purple dash-dotted lines, and the PandaX-4T + XENONnT + LZ E$\nu$ES limits, as shown in Ref.~\cite{PhysRevD.111.075025}, as orange solid lines (right). The narrow allowed strip of the universal model is shown in Appendix~\ref{app:allowed_strip}.}
\label{fig:light_mediators_combined_6_panels_with_references}
\end{figure*}

The 90\% C.L. exclusion regions for light vector and scalar mediators obtained in this analysis are presented in Figure~\ref{fig:light_mediators_combined_6_panels_with_references}, considering only the CE$\nu$NS contribution (left panels) and both CE$\nu$NS and E$\nu$ES (right panels). In agreement with the discussion of the CONUS+ run~2 data in Ref.~\cite{demirci2026probingphysicsstandardmodel}, all regions show two kinematic regimes, set by the momentum transfer $|\vec{q}| = \sqrt{2M_N T} \sim \mathcal{O}(1\text{--}10)$~MeV: a plateau that does not depend on the mediator mass for $m \ll |\vec{q}|$, and a linear growth of the coupling with the mass for $m \gg |\vec{q}|$, where the heavy mediator limit of the NGI is recovered (as discussed in Section~\ref{sec:light_vector_mediator}). For the universal vector mediator, the destructive interference with the SM produces a narrow allowed strip, where the $Z'$ contribution reverses the sign of the weak charge. The strip is barely resolved in Figure~\ref{fig:light_mediators_combined_6_panels_with_references}; a dedicated scan around the cancellation coupling is presented in Appendix~\ref{app:allowed_strip}.

Considering only CE$\nu$NS, the plateau limits obtained in this work are $g_{B-L} < 7.8\times10^{-6}$, $g_{\text{universal}} < 6.2\times10^{-6}$, and $g_{S} < 2.7\times10^{-6}$. These are more stringent than those derived from the CONUS+ run~1 data~\cite{PhysRevD.111.075025} over the full mass range, by a factor of about 2 for the B$-$L model and between 1.2 and 1.4 for the universal vector and scalar mediators. The results are practically identical to those of the independent analysis of the CONUS+ run~2 data in Ref.~\cite{demirci2026probingphysicsstandardmodel}, with differences below 10\%, comparable to the resolution of the grid used in this work. This shows agreement between the two analyses approaches followed in both works. Compared with the COHERENT CsI+LAr data~\cite{De_Romeri_2023}, the limits are more stringent for mediator masses between about 0.1 and 100~MeV, and comparable at higher masses. Below about 0.1~MeV, the COHERENT vector limits, which include E$\nu$ES on CsI, become stronger than the CE$\nu$NS-only limits of this work.

Including E$\nu$ES significantly improves the exclusion of light vector mediators at low masses, since the E$\nu$ES contribution is enhanced by the small momentum transfer $2m_eT_e$ (Eq.~\ref{eq:light_vector_eves}): at $m_{Z'} = 10$~keV, the limit improves by a factor of about 16 for both vector models, reaching $g < 4.9\times10^{-7}$. For the scalar mediator, whose E$\nu$ES contribution does not interfere with the SM and has no coherent enhancement (Eq.~\ref{eq:light_scalar_eves}), including E$\nu$ES improves the limit by only about 10\% at the lowest masses. At these low masses, the limits derived from solar neutrino E$\nu$ES in xenon dark matter detectors (PandaX-4T, XENONnT, and LZ)~\cite{K_A__2023, De_Romeri_2024} remain more stringent than the results of this work, which become the strongest among those shown above about 3~MeV for vector mediators and above about 0.4~MeV for the scalar mediator.

Considering only CE$\nu$NS, the plateau limits obtained in this work are $g_{B-L} < 7.8\times10^{-6}$, $g_{\text{universal}} < 6.2\times10^{-6}$, and $g_{S} < 2.7\times10^{-6}$. These are more stringent than those derived from the CONUS+ run~1 data~\cite{PhysRevD.111.075025} over the full mass range, by a factor of about 2 for the B$-$L model and between 1.2 and 1.4 for the universal vector and scalar mediators. They are practically identical to those of the independent analysis of the CONUS+ run~2 data in Ref.~\cite{demirci2026probingphysicsstandardmodel}, with differences within about 10\%, partly due to the resolution of the grid used in this work, which indicates that the two statistical treatments lead to consistent results. Compared with the COHERENT CsI+LAr data~\cite{De_Romeri_2023}, whose limits include E$\nu$ES on CsI, the CE$\nu$NS-only limits of this work are more stringent for mediator masses between about 0.1 and 100~MeV and comparable at higher masses. At lower masses, the E$\nu$ES contribution brings the COHERENT limits down to the plateau of this work for the universal vector mediator, and below it for the B$-$L model under about 0.06~MeV.

Including E$\nu$ES significantly improves the exclusion of light vector mediators at low masses, since the E$\nu$ES contribution is enhanced by the small momentum transfer $2m_eT_e$ (Eq.~\ref{eq:light_vector_eves}): at $m_{Z'} = 10$~keV, both vector models reach $g < 4.9\times10^{-7}$, an improvement by factors of about 16 (B$-$L) and 13 (universal), well below the COHERENT CsI+LAr limits. For the scalar mediator, whose E$\nu$ES contribution does not interfere with the SM and has no coherent enhancement (Eq.~\ref{eq:light_scalar_eves}), including E$\nu$ES improves the limit by only about 10\% at the lowest masses. At low masses, the limits derived from solar neutrino E$\nu$ES in xenon dark matter detectors (PandaX-4T, XENONnT, and LZ)~\cite{K_A__2023, De_Romeri_2024} remain more stringent than those of this work, which become the strongest among those shown above $\approx$3~MeV for vector mediators and above $\approx$0.4~MeV for the scalar mediator.

\subsection{Sterile Neutrino Oscillations}

\begin{figure*}[htpb!]
    \centering
    \includegraphics[width=\linewidth]{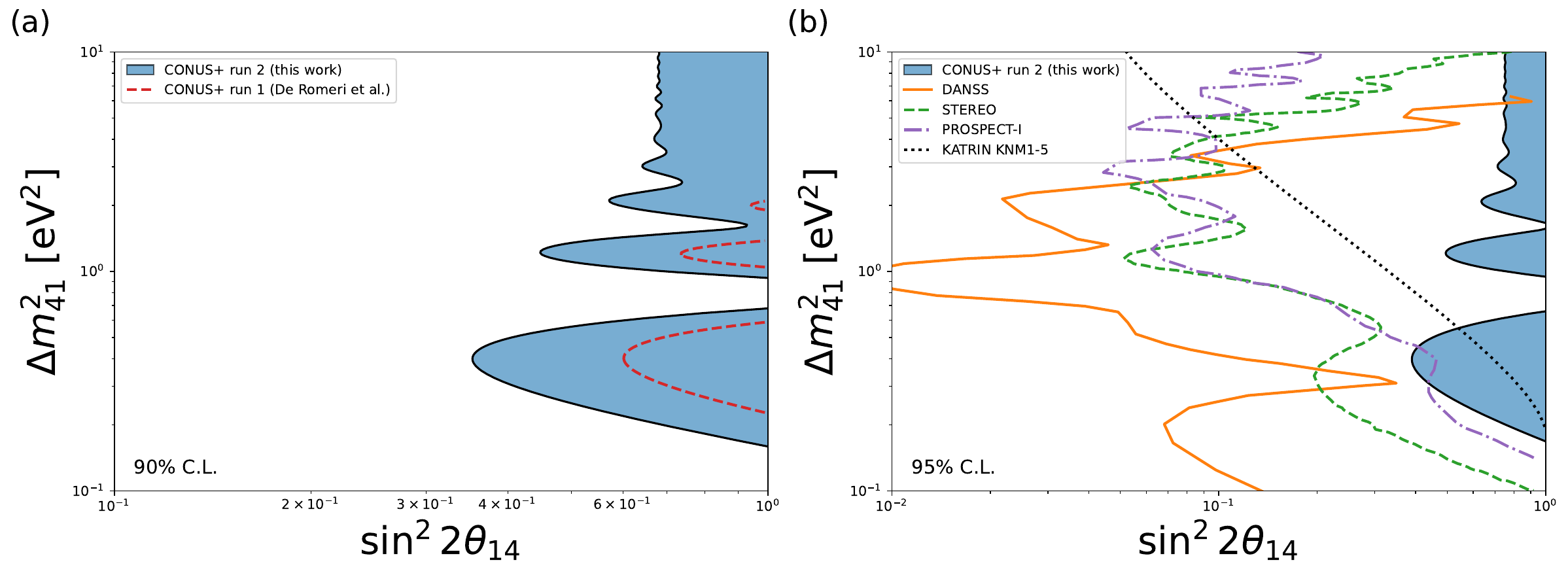}
    \caption{Exclusion regions for 3+1 sterile neutrino oscillations obtained from the CONUS+ run~2 data (blue shaded regions with black contours). (a) 90\% C.L., compared with the CONUS+ run~1 result of Ref.~\cite{PhysRevD.111.075025} (red dashed lines). (b) 95\% C.L., compared with the 95\% C.L. exclusions of DANSS~\cite{DANSS_2022} (orange solid), STEREO~\cite{STEREO_2023} (green dashed), PROSPECT-I~\cite{PROSPECT_2024} (purple dash-dotted), and KATRIN KNM1--5~\cite{Acharya2025} (black dotted); the regions are excluded to the right of each curve. The DANSS, STEREO, and KATRIN curves are taken from Ref.~\cite{Acharya2025}. The contours of this work correspond to $\Delta nll = 4.61$ and $5.99$ for two degrees of freedom, while the reference experiments use a variety of statistical methods.}
    \label{fig:sterile_combined_panels_with_references}
\end{figure*}

The 90\% and 95\% C.L. exclusion regions obtained in this analysis for the sterile neutrino oscillation parameters $\sin^{2}2\theta_{14}$ and $\Delta m^{2}_{41}$ are shown in Figure~\ref{fig:sterile_combined_panels_with_references}. At 90\% C.L. (left panel), the region excluded by the run~2 data is significantly larger than that obtained from the run~1 data~\cite{PhysRevD.111.075025}, reaching $\sin^{2}2\theta_{14} \simeq 0.35$ at $\Delta m^{2}_{41} \simeq 0.4$~eV$^{2}$, compared with $\simeq 0.60$ for run~1. The three isolated regions excluded with the run~1 data, located below $\Delta m^{2}_{41} \simeq 2$~eV$^{2}$, are contained in the run~2 exclusion, which consists of an isolated region between 0.16 and 0.67~eV$^{2}$ and a continuous region from about 0.9~eV$^{2}$ up to the largest mass splittings considered, 10~eV$^{2}$.

In the right panel, the run~2 exclusion at 95\% C.L. is compared with the 95\% C.L. exclusions of dedicated oscillation experiments: the reactor experiments DANSS~\cite{DANSS_2022}, STEREO~\cite{STEREO_2023}, and PROSPECT-I~\cite{PROSPECT_2024}, and the tritium $\beta$-decay experiment KATRIN~\cite{Acharya2025}. The constraints obtained in this work are not competitive with these experiments, which exclude mixing angles down to $\sin^{2}2\theta_{14} \sim 10^{-2}$--$10^{-1}$. Individually, DANSS does not cover the region excluded here above $\Delta m^{2}_{41} \simeq 6$~eV$^{2}$, PROSPECT-I leaves a narrow window around $\Delta m^{2}_{41} \simeq 0.4$~eV$^{2}$, and KATRIN is not sensitive below $\Delta m^{2}_{41} \simeq 0.5$~eV$^{2}$, while STEREO covers the whole region excluded in this work. Combined, these experiments exclude a much larger region of the parameter space.

The lower sensitivity of CE$\nu$NS is expected: CONUS+ measures the absolute rate at a single baseline, so its sensitivity is limited by the reactor flux normalization and the CE$\nu$NS systematic uncertainties, whereas the reactor oscillation experiments compare energy spectra at several baselines, canceling most of the flux model dependence. On the other hand, since CE$\nu$NS is a neutral current process, equally sensitive to all active flavors, it is reduced only by oscillations into sterile states. Precise CE$\nu$NS measurements therefore provide a direct test of active-to-sterile oscillations, complementary to the $\bar\nu_e$ disappearance searches based on charged-current interactions.

\section{Conclusions}\label{sec:conclusions}

Phenomenological analyses of the CONUS+ run~2 CE$\nu$NS measurement have been performed with a Gaussian likelihood and a covariance matrix that includes statistical, normalization, quenching, energy calibration, and correlated background shape uncertainties, fitting the three detectors simultaneously. With a reactor on exposure four times larger than that of run~1 and reduced systematic uncertainties, the run~2 data lead to more precise determinations and more stringent constraints for all the parameters and scenarios considered in this work. 

Within the SM, the weak mixing angle is determined as $\sin^{2}\theta_{W} = 0.224^{+0.023}_{-0.022}$, in agreement with the CONUS+ collaboration and with the low-energy SM prediction, and with an uncertainty significantly smaller than those obtained from the run~1 data. For the electromagnetic properties of the electron neutrino, the 90\% C.L. limits $\mu_{\nu} < 2.28\times10^{-10}\,\mu_{B}$ (CE$\nu$NS) and $\mu_{\nu} < 7.8\times10^{-11}\,\mu_{B}$ (CE$\nu$NS + E$\nu$ES) are obtained for the magnetic moment, $-1.57\times10^{-12} < Q_{ee}/e < 1.71\times10^{-12}$ for the millicharge when E$\nu$ES is included, and $\langle r^{2}_{\nu_{e}}\rangle \in [-54.06,\ -47.88] \cup [-4.99,\ 1.08]\times10^{-32}$~cm$^{2}$ for the charge radius. The allowed regions for vector NSI are reduced by more than a factor of two with respect to run~1, and the NGI regions are more stringent as well. For light mediators, the CE$\nu$NS limits improve on run~1 over the full mass range, and the inclusion of E$\nu$ES strengthens the vector mediator limits by more than an order of magnitude at low masses. The constraints on active to sterile oscillations improve on those from run~1, although they are not competitive with those of dedicated oscillation experiments.

The CONUS+ background model does not perfectly describe the shape of the measured spectra. In the independent analysis of the CONUS+ run~2 data in Ref.~\cite{demirci2026probingphysicsstandardmodel}, the constraints are derived from the CE$\nu$NS channel only, since the residual mismatch between the background model and the data above the CE$\nu$NS signal region would affect searches including E$\nu$ES. In this work, this mismatch is accounted for by a correlated background-shape term in the covariance matrix (Sec.~\ref{sec:statistical_framework}), which allows E$\nu$ES to be included across the full ROI. Where the two analyses overlap, the constraints obtained in this work are nearly identical to those of Ref.~\cite{demirci2026probingphysicsstandardmodel}, so the additional background treatment comes at a negligible cost in sensitivity, while the inclusion of E$\nu$ES improves the limits on the magnetic moment, the millicharge, and light vector mediators at low masses. The incorporation of E$\nu$ES is further enabled by adopting the free electron approximation with $Z_{\text{eff}}(T_{e})$, which provides a conservative treatment of the uncertainty in the description of atomic binding effects in germanium.

The CE$\nu$NS signal measured by CONUS+ is currently statistics-dominated, and with the current configuration it is expected to become systematics-dominated at a total exposure of about 1900~kg$\cdot$d, i.e.\ roughly 600~kg$\cdot$d beyond run~2~\cite{conus_plus_run_2_analysis}. The energy calibration at threshold and the quenching factor are the largest sources of systematic uncertainty in the predictions on which the limits presented in this work rely. Neutron irradiation campaigns, aimed at reducing the calibration uncertainty at threshold below 2~eV$_{ee}$, and new quenching factor measurements in germanium~\cite{conus_plus_run_2_analysis} would therefore directly improve the constraints derived in this work. In the statistical framework used here, the background-shape term is the largest systematic contribution (Table~\ref{tab:cov_terms}). It is introduced as a correlated uncertainty that captures background-shape effects that cannot be described by a constant factor in the statistical variance. Additional background measurements at the reactor site would better constrain the individual background components, improving the description of the background shape in the CE$\nu$NS ROI and further strengthening the constraints from both CE$\nu$NS and E$\nu$ES.

The authors note that the results presented in this work are derived under the assumption that the Lindhard model, with the value of $k$ measured in Ref.~\cite{Bonhomme2022}, adequately describes the quenching in germanium at the nuclear recoil energies relevant for CONUS+. Understanding whether, and why, the Lindhard model remains applicable at these energies will be important for supporting the precision of the results obtained in this and similar analyses.

\section{Acknowledgments}
This work was partially supported by DGAPA-UNAM grant PAPIIT-IN104026, and SECIHTI grant CF-2023-I-1169. Mario Alpízar-Venegas acknowledges support from the Universidad Nacional Aut\'onoma de M\'exico (UNAM) through the DGAPA postdoctoral fellowship program ``Programa de Becas Posdoctorales en la UNAM 2026'' at Instituto de Ciencias Nucleares. 

The authors thank G. Sanchez Garcia for the helpful exchange on the NGI results of Ref.~\cite{PhysRevD.111.075025}.

\appendix

\section{Covariance matrices in events$^2$}
\label{app:covariance_events}

\begin{figure*}[htpb!]
    \centering
    \includegraphics[width=1.0\linewidth]{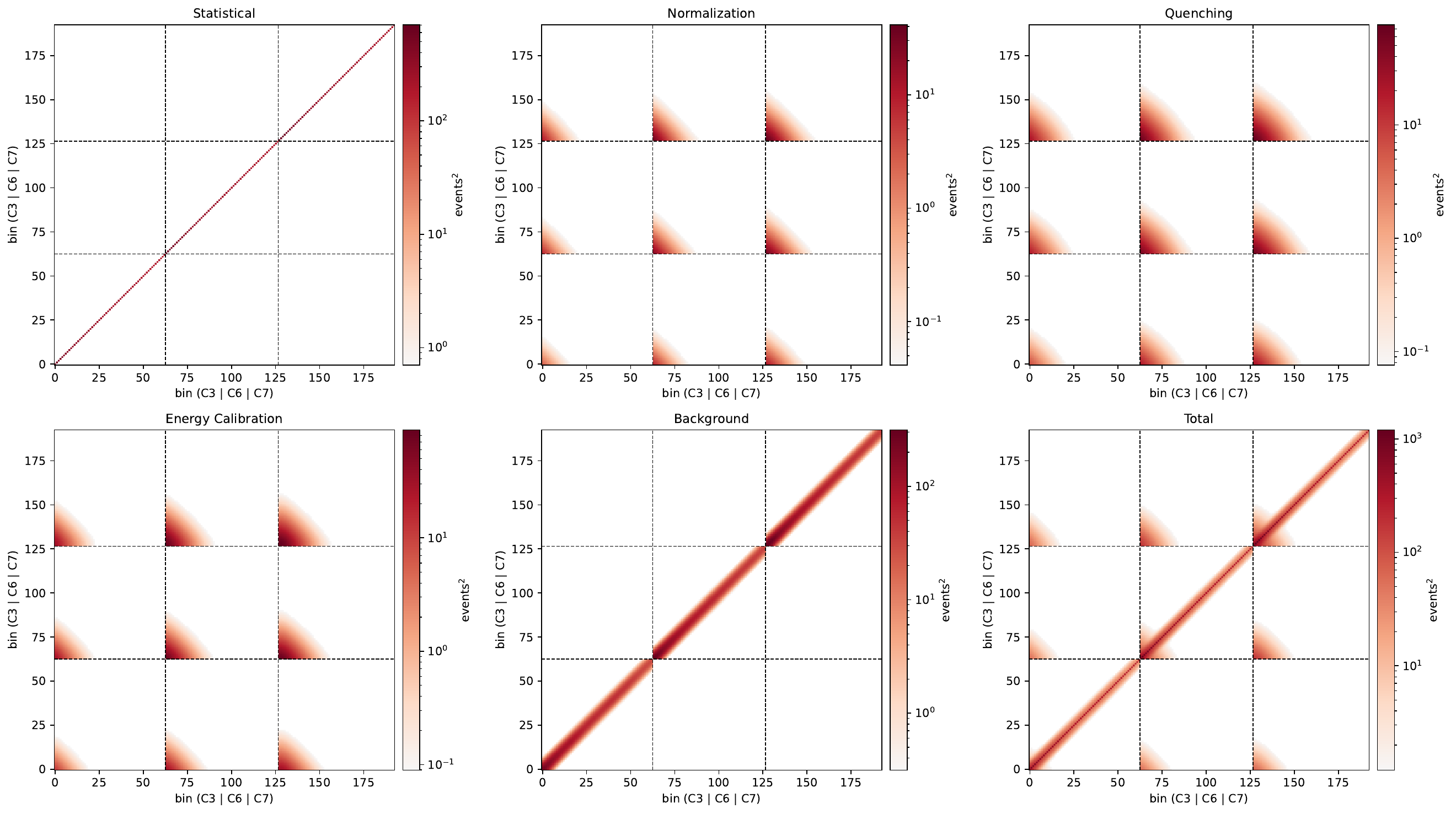}
    \caption{Covariance matrices $V_{ij}$ for the SM prediction, in events$^2$ and on a logarithmic color scale, of the statistical, normalization, quenching, energy calibration and background components, together with the total matrix given by their sum, for the 193 joint bins of C3, C6 and C7. The normalization, quenching and energy calibration terms are concentrated in the lowest-energy bins of each detector, where the predicted signal is largest, and are correlated between detectors. The statistical term is diagonal, and the background term is correlated only between neighboring bins of the same detector. Each panel has its own color scale, spanning three orders of magnitude below its maximum; smaller entries, including zeros, are shown in white.}
    \label{fig:covariance_matrices_with_total_joint_run_2}
\end{figure*}

The covariance matrices of Fig.~\ref{fig:fractional_covariance_matrices} are shown in Fig.~\ref{fig:covariance_matrices_with_total_joint_run_2} in units of events$^2$, without dividing by the reference values, on a logarithmic color scale, together with the total matrix given by the sum of all the components. The matrices shown are evaluated for the central SM prediction, $P_i$. In the parameter scans, all the terms except the background term are recomputed with the predicted events at each point of the parameter space, as described in Sec.~\ref{sec:statistical_framework}. While the fractional matrices show the relative size of each uncertainty, the matrices in events$^2$ show its absolute weight in the likelihood. The statistical term dominates in absolute size, with variances of up to about 700~events$^2$ in the lowest-energy bins of C6 and C7, where both the predicted signal and the background are largest. The normalization, quenching and energy calibration terms are proportional to $P_i P_j$, so they are concentrated in the lowest-energy bins of each detector and decrease rapidly with energy. They are smaller by about an order of magnitude, reaching about 40, 75 and 90~events$^2$, respectively. Since these uncertainties are common to the three detectors, they also populate the off-diagonal blocks, while the contribution of C3 is smaller owing to its lower predicted signal. The background term is proportional to $B_i B_j$ and reaches about 300~events$^2$ near threshold. It appears as a band along the diagonal whose width is set by the energy resolution, since it correlates only neighboring bins of the same detector. Near threshold, it is the largest systematic contribution, in agreement with Table~\ref{tab:cov_terms}. The diagonal of the total matrix is dominated by the statistical term, followed by the background term, while its off-diagonal blocks are populated only by the normalization, quenching and energy calibration terms, which add correlated covariance between the lowest-energy bins of the three detectors.

\section{Scan of Allowed Strip in Universal Light Vector Mediators around the Cancellation Coupling}
\label{app:allowed_strip}

\begin{figure}[htpb!]
    \centering
    \includegraphics[width=1.0\linewidth]{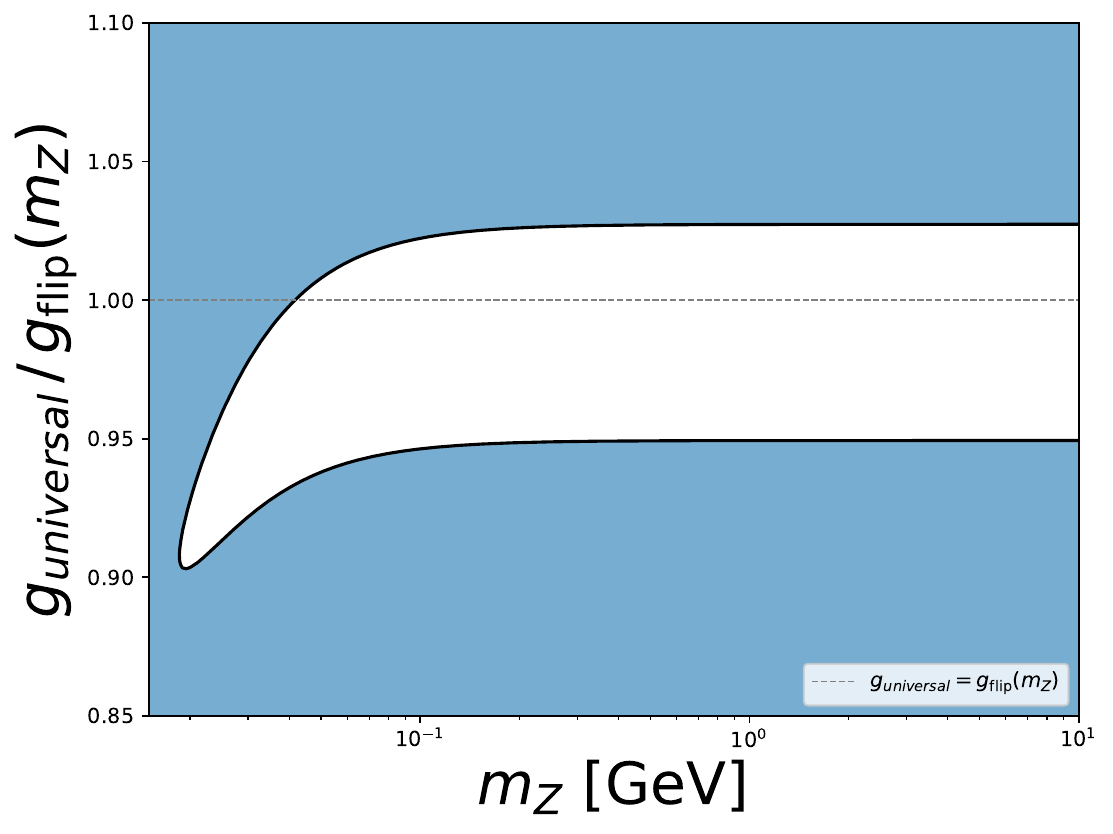}
    \caption{The dashed line marks $g = g_{\text{flip}}(m_Z)$ (Eq.~\ref{eq:g_flip}), the coupling for which the $Z'$ contribution reverses the sign of the weak charge while preserving its magnitude, reproducing the SM rate.}
    \label{fig:allowed_strip_scan_cevns}
\end{figure}

Since $Q_{w} < 0$, the sign of $Q_{Z'}$ determines if the interference is constructive or destructive. In the B$-$L model, $Q_{Z'} < 0$ and the interference is always constructive. In the universal model, $Q_{Z'} > 0$ and the interference is destructive. For couplings where $Q_{Z'} \approx -2Q_{w}$, the weak charge reverses its sign while keeping its magnitude, reproducing the SM rate. This leads to a narrow allowed strip in the $(m_{Z'}, g_{Z'})$ plane. It follows from Eqs. \ref{eq:weak_charge_light_vector_mediator}, \ref{eq:light_vector_weak_charge} and using $\kappa=1$ for the universal model, that the sign flip occurs at the following coupling value:
\begin{equation}
    g_{\text{flip}}^{2}(m_{Z'}) = \frac{2\sqrt{2}\,G_{F}\,|Q_{w}|\left(q^{2} + m_{Z'}^{2}\right)}{3A}.
    \label{eq:g_flip}
\end{equation}
\noindent Because $Q_{Z'}$ depends on the recoil energy through $q^{2}=2M_{N}T$, the cancellation is exact only at a single value of $T$. To visualize the allowed strip, Eq.~\ref{eq:g_flip} is evaluated at a reference nuclear recoil energy, $T_{\text{ref}} = 1.5$~keV, and averaged over the germanium isotopes, weighted by their natural abundances. This reference recoil energy corresponds to about 0.28~keV$_{ee}$ after quenching,  well within the CE$\nu$NS ROI, and to a momentum transfer of $q \approx 14$~MeV. For $m_{Z'} \gg q$, the $Z'$ exchange becomes a contact interaction, independent of $q$. $Q_{Z'}$ is then the same at all recoil energies and is equivalent to vector NSI with $\varepsilon^{uV}_{ee} = \varepsilon^{dV}_{ee} = g_{Z'}^{2}/(\sqrt{2}\,G_{F}\,m_{Z'}^{2})$, or to vector NGI with $C_{V} = 2\varepsilon_{ee}^{uV} = 2\varepsilon_{ee}^{dV}$ (Secs.~\ref{subsec:nsi} and \ref{subsec:ngi}). In this regime, a single coupling then reproduces the SM spectrum at all recoil energies, and the strip is narrow. For $m_{Z'} \lesssim q$, $Q_{Z'}$ decreases with the recoil energy, so a coupling that reverses the sign of the weak charge at one recoil energy overcompensates it at lower energies and undercompensates it at higher energies. The predicted spectrum is then distorted with respect to the SM for any coupling, and the strip closes. Light mediators therefore probe the momentum dependence of the interaction, which is absent in the contact limit described by NSI and NGI. The choice of $T_{\text{ref}}$ only defines the variable $g_{Z'}/g_{\text{flip}}$ used to display the results; the likelihood is always computed with the full $q^{2}$ dependence of the cross section. To resolve the strip, the results for the universal model are shown in terms of $g_{Z'}/g_{\text{flip}}$ in Figure~\ref{fig:allowed_strip_scan_cevns}.

\bibliographystyle{apsrev4-1}
\bibliography{bibliography}

@article{Super-Kamiokande:2004wqk,
    author = "Liu, D. W. and others",
    collaboration = "Super-Kamiokande",
    title = "{Limits on the neutrino magnetic moment using 1496 days of Super-Kamiokande-I solar neutrino data}",
    eprint = "hep-ex/0402015",
    archivePrefix = "arXiv",
    doi = "10.1103/PhysRevLett.93.021802",
    journal = "Phys. Rev. Lett.",
    volume = "93",
    pages = "021802",
    year = "2004"
}

@article{DeRomeri:2024hvc,
    author = "De Romeri, Valentina and Papoulias, Dimitrios K. and Sanchez Garcia, Gonzalo and Ternes, Christoph A. and T{\'o}rtola, Mariam",
    title = "{Neutrino electromagnetic properties and sterile dipole portal in light of the first solar CE{\ensuremath{\nu}}NS~data}",
    eprint = "2412.14991",
    archivePrefix = "arXiv",
    primaryClass = "hep-ph",
    doi = "10.1088/1475-7516/2025/05/080",
    journal = "JCAP",
    volume = "05",
    pages = "080",
    year = "2025"
}

@article{Giunti:2023yha,
    author = "Giunti, Carlo and Ternes, Christoph A.",
    title = "{Testing neutrino electromagnetic properties at current and future dark matter experiments}",
    eprint = "2309.17380",
    archivePrefix = "arXiv",
    primaryClass = "hep-ph",
    doi = "10.1103/PhysRevD.108.095044",
    journal = "Phys. Rev. D",
    volume = "108",
    number = "9",
    pages = "095044",
    year = "2023"
}

@article{Prescott:1979dh,
    author = "Prescott, C. Y. and others",
    title = "{Further Measurements of Parity Nonconservation in Inelastic electron Scattering}",
    reportNumber = "SLAC-PUB-2319",
    doi = "10.1016/0370-2693(79)91253-X",
    journal = "Phys. Lett. B",
    volume = "84",
    pages = "524--528",
    year = "1979"
}

@article{SLACE158:2005uay,
    author = "Anthony, P. L. and others",
    collaboration = "SLAC E158",
    title = "{Precision measurement of the weak mixing angle in Moller scattering}",
    eprint = "hep-ex/0504049",
    archivePrefix = "arXiv",
    reportNumber = "SLAC-PUB-11149",
    doi = "10.1103/PhysRevLett.95.081601",
    journal = "Phys. Rev. Lett.",
    volume = "95",
    pages = "081601",
    year = "2005"
}

@article{Qweak:2018tjf,
    author = "Androi\'c, D. and others",
    collaboration = "Qweak",
    title = "{Precision measurement of the weak charge of the proton}",
    eprint = "1905.08283",
    archivePrefix = "arXiv",
    primaryClass = "nucl-ex",
    doi = "10.1038/s41586-018-0096-0",
    journal = "Nature",
    volume = "557",
    number = "7704",
    pages = "207--211",
    year = "2018"
}

@article{DeRomeri:2022twg,
    author = "De Romeri, V. and Miranda, O. G. and Papoulias, D. K. and Sanchez Garcia, G. and T\'ortola, M. and Valle, J. W. F.",
    title = "{Physics implications of a combined analysis of COHERENT CsI and LAr data}",
    eprint = "2211.11905",
    archivePrefix = "arXiv",
    primaryClass = "hep-ph",
    doi = "10.1007/JHEP04(2023)035",
    journal = "JHEP",
    volume = "04",
    pages = "035",
    year = "2023"
}

@misc{maity2025constraintweakmixingangle,
      title={First constraint on the weak mixing angle using direct detection experiments}, 
      author={Tarak Nath Maity and Celine Boehm},
      year={2025},
      eprint={2409.04385},
      archivePrefix={arXiv},
      primaryClass={hep-ph},
      url={https://arxiv.org/abs/2409.04385}, 
}

@article{De_Romeri_2025,
   title={Bounds on new neutrino interactions from the first CEνNS data at direct detection experiments},
   volume={2025},
   ISSN={1475-7516},
   url={http://dx.doi.org/10.1088/1475-7516/2025/05/012},
   DOI={10.1088/1475-7516/2025/05/012},
   number={05},
   journal={Journal of Cosmology and Astroparticle Physics},
   publisher={IOP Publishing},
   author={De Romeri, Valentina and Papoulias, Dimitrios K. and Ternes, Christoph A.},
   year={2025},
   month=May, pages={012} }

@article{ParticleDataGroup:2024cfk,
    author = "Navas, S. and others",
    collaboration = "Particle Data Group",
    title = "{Review of particle physics}",
    doi = "10.1103/PhysRevD.110.030001",
    journal = "Phys. Rev. D",
    volume = "110",
    number = "3",
    pages = "030001",
    year = "2024"
}

@article{Erler:2017knj,
    author = "Erler, Jens and Ferro-Hern\'andez, Rodolfo",
    title = "{Weak Mixing Angle in the Thomson Limit}",
    eprint = "1712.09146",
    archivePrefix = "arXiv",
    primaryClass = "hep-ph",
    doi = "10.1007/JHEP03(2018)196",
    journal = "JHEP",
    volume = "03",
    pages = "196",
    year = "2018"
}

@article{Alfonso-Pita:2022eli,
    author = "Alfonso-Pita, E. and Flores, L. J. and Peinado, Eduardo and V\'azquez-J\'auregui, E.",
    title = "{New physics searches in a low threshold scintillating argon bubble chamber measuring coherent elastic neutrino-nucleus scattering in reactors}",
    eprint = "2203.05982",
    archivePrefix = "arXiv",
    primaryClass = "hep-ph",
    doi = "10.1103/PhysRevD.105.113005",
    journal = "Phys. Rev. D",
    volume = "105",
    number = "11",
    pages = "113005",
    year = "2022"
}

@article{COHERENT:2024axu,
    author = "Adamski, S. and others",
    collaboration = "COHERENT",
    title = "{Evidence of Coherent Elastic Neutrino-Nucleus Scattering with COHERENT{\textquoteright}s Germanium Array}",
    eprint = "2406.13806",
    archivePrefix = "arXiv",
    primaryClass = "hep-ex",
    doi = "10.1103/PhysRevLett.134.231801",
    journal = "Phys. Rev. Lett.",
    volume = "134",
    number = "23",
    pages = "231801",
    year = "2025"
}

@article{XENON:2024ijk,
    author = "Aprile, Elena and others",
    collaboration = "XENON",
    title = "{First Indication of Solar B8 Neutrinos via Coherent Elastic Neutrino-Nucleus Scattering with XENONnT}",
    eprint = "2408.02877",
    archivePrefix = "arXiv",
    primaryClass = "nucl-ex",
    doi = "10.1103/PhysRevLett.133.191002",
    journal = "Phys. Rev. Lett.",
    volume = "133",
    number = "19",
    pages = "191002",
    year = "2024"
}

@article{PandaX:2024muv,
    author = "Bo, Zihao and others",
    collaboration = "PandaX",
    title = "{First Indication of Solar B8 Neutrinos through Coherent Elastic Neutrino-Nucleus Scattering in PandaX-4T}",
    eprint = "2407.10892",
    archivePrefix = "arXiv",
    primaryClass = "hep-ex",
    doi = "10.1103/PhysRevLett.133.191001",
    journal = "Phys. Rev. Lett.",
    volume = "133",
    number = "19",
    pages = "191001",
    year = "2024"
}

@article{Marshak:1979fm,
    author = "Marshak, R.E. and Mohapatra, Rabindra N.",
    title = "{Quark - Lepton Symmetry and B-L as the U(1) Generator of the Electroweak Symmetry Group}",
    reportNumber = "Print-80-0096 (VIRGINIA TECH)",
    doi = "10.1016/0370-2693(80)90436-0",
    journal = "Phys. Lett. B",
    volume = "91",
    pages = "222--224",
    year = "1980"
}

@article{Mohapatra:1980qe,
      author         = "Mohapatra, Rabindra N. and Marshak, R. E.",
      title          = "{Local B-L Symmetry of Electroweak Interactions, Majorana
                        Neutrinos and Neutron Oscillations}",
      journal        = "Phys. Rev. Lett.",
      volume         = "44",
      year           = "1980",
      pages          = "1316-1319",
      doi            = "10.1103/PhysRevLett.44.1644.2,
                        10.1103/PhysRevLett.44.1316",
      note           = "[Erratum: Phys. Rev. Lett.44,1643(1980)]",
      reportNumber   = "VPI-HEP-80/1",
      SLACcitation   = "%%CITATION = PRLTA,44,1316;%%"
}

@article{Vogel:1989iv,
    author = "Vogel, P. and Engel, J.",
    title = "{Neutrino Electromagnetic Form-Factors}",
    reportNumber = "CALT-63-539",
    doi = "10.1103/PhysRevD.39.3378",
    journal = "Phys. Rev. D",
    volume = "39",
    pages = "3378",
    year = "1989"
}

@article{Akimov_2017,
   title={Observation of coherent elastic neutrino-nucleus scattering},
   volume={357},
   ISSN={1095-9203},
   url={http://dx.doi.org/10.1126/science.aao0990},
   DOI={10.1126/science.aao0990},
   number={6356},
   journal={Science},
   publisher={American Association for the Advancement of Science (AAAS)},
   author={Akimov, D. and others},
   year={2017},
   month={Aug},
   pages={1123–1126}
}

@article{BRUDANIN20162605,
title = "New bounds on neutrino electric millicharge from GEMMA experiment on neutrino magnetic moment",
journal = "Nuclear and Particle Physics Proceedings",
volume = "273-275",
pages = "2605 - 2608",
year = "2016",
note = "37th International Conference on High Energy Physics (ICHEP)",
issn = "2405-6014",
doi = "https://doi.org/10.1016/j.nuclphysbps.2015.10.004",
url = "http://www.sciencedirect.com/science/article/pii/S2405601415009633",
author = "Victor B. Brudanin and Dmitry V. Medvedev and Alexander S. Starostin and Alexander I. Studenikin"
}

@article{Borexino:2017fbd,
    author = "Agostini, M. and others",
    collaboration = "Borexino",
    title = "{Limiting neutrino magnetic moments with Borexino Phase-II solar neutrino data}",
    eprint = "1707.09355",
    archivePrefix = "arXiv",
    
    doi = "10.1103/PhysRevD.96.091103",
    journal = "Phys. Rev. D",
    volume = "96",
    number = "9",
    pages = "091103",
    year = "2017"
}

@article{Antypas_2018,
    author = "Antypas, D. and others",
    title = "{Isotopic variation of parity violation in atomic ytterbium}",
    eprint = "1804.05747",
    archivePrefix = "arXiv",
    
    doi = "10.1038/s41567-018-0312-8",
    journal = "Nature Phys.",
    volume = "15",
    number = "2",
    pages = "120--123",
    year = "2019"
}

@article{LSND:1996ubh,
    author = "Athanassopoulos, C. and others",
    collaboration = "LSND",
    title = "{Evidence for anti-muon-neutrino ---\ensuremath{>} anti-electron-neutrino oscillations from the LSND experiment at LAMPF}",
    eprint = "nucl-ex/9605003",
    archivePrefix = "arXiv",
    reportNumber = "LA-UR-96-1582",
    doi = "10.1103/PhysRevLett.77.3082",
    journal = "Phys. Rev. Lett.",
    volume = "77",
    pages = "3082--3085",
    year = "1996"
}

@article{MiniBooNE:2013uba,
    author = "Aguilar-Arevalo, A. A. and others",
    collaboration = "MiniBooNE",
    title = "{Improved Search for $\bar \nu_\mu \rightarrow \bar \nu_e$ Oscillations in the MiniBooNE Experiment}",
    eprint = "1303.2588",
    archivePrefix = "arXiv",
    primaryClass = "hep-ex",
    reportNumber = "FERMILAB-PUB-13-066-AD-E-PPD, LA-UR-13-21523",
    doi = "10.1103/PhysRevLett.110.161801",
    journal = "Phys. Rev. Lett.",
    volume = "110",
    pages = "161801",
    year = "2013"
}

@article{COHERENT:2017ipa,
    author = "Akimov, D. and others",
    collaboration = "COHERENT",
    title = "{Observation of Coherent Elastic Neutrino-Nucleus Scattering}",
    eprint = "1708.01294",
    archivePrefix = "arXiv",
    primaryClass = "nucl-ex",
    doi = "10.1126/science.aao0990",
    journal = "Science",
    volume = "357",
    number = "6356",
    pages = "1123--1126",
    year = "2017"
}

@article{COHERENT:2020iec,
    author = "Akimov, D. and others",
    collaboration = "COHERENT",
    title = "{First Measurement of Coherent Elastic Neutrino-Nucleus Scattering on Argon}",
    eprint = "2003.10630",
    archivePrefix = "arXiv",
    primaryClass = "nucl-ex",
    doi = "10.1103/PhysRevLett.126.012002",
    journal = "Phys. Rev. Lett.",
    volume = "126",
    number = "1",
    pages = "012002",
    year = "2021"
}

@article{Miranda:2020syh,
    author = "Miranda, O. G. and Papoulias, D. K. and Sanders, O. and T\'ortola, M. and Valle, J. W. F.",
    title = "{Future CEvNS experiments as probes of lepton unitarity and light-sterile neutrinos}",
    eprint = "2008.02759",
    archivePrefix = "arXiv",
    primaryClass = "hep-ph",
    doi = "10.1103/PhysRevD.102.113014",
    journal = "Phys. Rev. D",
    volume = "102",
    pages = "113014",
    year = "2020"
}

@article{Vidyakin:1992nf,
    author = "Vidyakin, G. S. and Vyrodov, V. N. and Gurevich, I. I. and Kozlov, Yu. V. and Martemyanov, V. P. and Sukhotin, S. V. and Tarasenkov, V. G. and Turbin, E. V. and Khakhimov, S. Kh.",
    title = "{Limitations on the magnetic moment and charge radius of the electron-anti-neutrino}",
    journal = "JETP Lett.",
    volume = "55",
    pages = "206--210",
    year = "1992"
}

@article{MUNU:2005xnz,
    author = "Daraktchieva, Z. and others",
    collaboration = "MUNU",
    title = "{Final results on the neutrino magnetic moment from the MUNU experiment}",
    eprint = "hep-ex/0502037",
    archivePrefix = "arXiv",
    doi = "10.1016/j.physletb.2005.04.030",
    journal = "Phys. Lett. B",
    volume = "615",
    pages = "153--159",
    year = "2005"
}

@article{TEXONO:2006xds,
    author = "Wong, H. T. and others",
    collaboration = "TEXONO",
    title = "{A Search of Neutrino Magnetic Moments with a High-Purity Germanium Detector at the Kuo-Sheng Nuclear Power Station}",
    eprint = "hep-ex/0605006",
    archivePrefix = "arXiv",
    reportNumber = "AS-TEXONO-06-03",
    doi = "10.1103/PhysRevD.75.012001",
    journal = "Phys. Rev. D",
    volume = "75",
    pages = "012001",
    year = "2007"
}

@article{Beda:2012zz,
    author = "Beda, A. G. and Brudanin, V. B. and Egorov, V. G. and Medvedev, D. V. and Pogosov, V. S. and Shirchenko, M. V. and Starostin, A. S.",
    title = "{The results of search for the neutrino magnetic moment in GEMMA experiment}",
    doi = "10.1155/2012/350150",
    journal = "Adv. High Energy Phys.",
    volume = "2012",
    pages = "350150",
    year = "2012"
}

@article{CONUS:2022qbb,
    author = "Bonet, H. and others",
    collaboration = "CONUS",
    title = "{First upper limits on neutrino electromagnetic properties from the CONUS experiment}",
    eprint = "2201.12257",
    archivePrefix = "arXiv",
    primaryClass = "hep-ex",
    doi = "10.1140/epjc/s10052-022-10722-1",
    journal = "Eur. Phys. J. C",
    volume = "82",
    number = "9",
    pages = "813",
    year = "2022"
}

@article{LSND:2001akn,
    author = "Auerbach, L. B. and others",
    collaboration = "LSND",
    title = "{Measurement of electron - neutrino - electron elastic scattering}",
    eprint = "hep-ex/0101039",
    archivePrefix = "arXiv",
    doi = "10.1103/PhysRevD.63.112001",
    journal = "Phys. Rev. D",
    volume = "63",
    pages = "112001",
    year = "2001"
}

@article{AtzoriCorona:2022qrf,
    author = "Atzori Corona, M. and Cadeddu, M. and Cargioli, N. and Dordei, F. and Giunti, C. and Li, Y. F. and Ternes, C. A. and Zhang, Y. Y.",
    title = "{Impact of the Dresden-II and COHERENT neutrino scattering data on neutrino electromagnetic properties and electroweak physics}",
    eprint = "2205.09484",
    archivePrefix = "arXiv",
    primaryClass = "hep-ph",
    doi = "10.1007/JHEP09(2022)164",
    journal = "JHEP",
    volume = "09",
    pages = "164",
    year = "2022"
}

@article{Giunti:2014ixa,
    author = "Giunti, Carlo and Studenikin, Alexander",
    title = "{Neutrino electromagnetic interactions: a window to new physics}",
    eprint = "1403.6344",
    archivePrefix = "arXiv",
    primaryClass = "hep-ph",
    doi = "10.1103/RevModPhys.87.531",
    journal = "Rev. Mod. Phys.",
    volume = "87",
    pages = "531",
    year = "2015"
}

@article{Fujikawa:1980yx,
    author = "Fujikawa, Kazuo and Shrock, Robert",
    title = "{The Magnetic Moment of a Massive Neutrino and Neutrino Spin Rotation}",
    reportNumber = "ITP-SB-80-38",
    doi = "10.1103/PhysRevLett.45.963",
    journal = "Phys. Rev. Lett.",
    volume = "45",
    pages = "963",
    year = "1980"
}

@article{Pal:1981rm,
    author = "Pal, Palash B. and Wolfenstein, Lincoln",
    title = "{Radiative Decays of Massive Neutrinos}",
    reportNumber = "COO-3066-167-REV, COO-3066-167",
    doi = "10.1103/PhysRevD.25.766",
    journal = "Phys. Rev. D",
    volume = "25",
    pages = "766",
    year = "1982"
}

@article{Shrock:1982sc,
    author = "Shrock, Robert E.",
    title = "{Electromagnetic Properties and Decays of Dirac and Majorana Neutrinos in a General Class of Gauge Theories}",
    reportNumber = "ITP-SB-82-2",
    doi = "10.1016/0550-3213(82)90273-5",
    journal = "Nucl. Phys. B",
    volume = "206",
    pages = "359--379",
    year = "1982"
}

@article{Dvornikov:2003js,
    author = "Dvornikov, Maxim and Studenikin, Alexander",
    title = "{Electric charge and magnetic moment of massive neutrino}",
    eprint = "hep-ph/0305206",
    archivePrefix = "arXiv",
    doi = "10.1103/PhysRevD.69.073001",
    journal = "Phys. Rev. D",
    volume = "69",
    pages = "073001",
    year = "2004"
}

@article{Dvornikov:2004sj,
    author = "Dvornikov, Maxim S. and Studenikin, Alexander I.",
    title = "{Electromagnetic form-factors of a massive neutrino}",
    eprint = "hep-ph/0411085",
    archivePrefix = "arXiv",
    doi = "10.1134/1.1800181",
    journal = "J. Exp. Theor. Phys.",
    volume = "99",
    pages = "254--269",
    year = "2004"
}

@article{Barr:1990um,
    author = "Barr, Stephen M. and Freire, E. M. and Zee, A.",
    title = "{A Mechanism for large neutrino magnetic moments}",
    reportNumber = "BA-90-50",
    doi = "10.1103/PhysRevLett.65.2626",
    journal = "Phys. Rev. Lett.",
    volume = "65",
    pages = "2626--2629",
    year = "1990"
}

@article{Babu:1990wv,
    author = "Babu, K. S. and Mohapatra, Rabindra N.",
    title = "{Large transition magnetic moment of the neutrino from horizontal symmetry}",
    reportNumber = "UMD-PP-91-040",
    doi = "10.1103/PhysRevD.42.3778",
    journal = "Phys. Rev. D",
    volume = "42",
    pages = "3778--3793",
    year = "1990"
}

@article{Pal:1991qr,
    author = "Pal, B. K.",
    title = "{Zee model on Majorana neutrino mass and magnetic moment}",
    doi = "10.1103/PhysRevD.44.2261",
    journal = "Phys. Rev. D",
    volume = "44",
    pages = "2261--2264",
    year = "1991"
}

@article{Boyarkin:2014oza,
    author = "Boyarkin, O. M. and Boyarkina, G. G.",
    title = "{Electromagnetic properties of neutrinos in the left-right model}",
    doi = "10.1103/PhysRevD.90.025001",
    journal = "Phys. Rev. D",
    volume = "90",
    number = "2",
    pages = "025001",
    year = "2014"
}

@article{Giunti:2024gec,
    author = "Giunti, Carlo and Kouzakov, Konstantin and Li, Yu-Feng and Studenikin, Alexander",
    title = "{Neutrino Electromagnetic Properties}",
    eprint = "2411.03122",
    archivePrefix = "arXiv",
    primaryClass = "hep-ph",
    doi = "10.1146/annurev-nucl-102122-023242",
    journal = "Ann. Rev. Nucl. Part. Sci.",
    volume = "75",
    number = "1",
    pages = "1--33",
    year = "2025"
}

@Article{conus_plus_run_1,
author={Ackermann, N.
and Bonet, H.
and Bonhomme, A.
and Buck, C.
and F{\"u}lber, K.
and Hakenm{\"u}ller, J.
and Hempfling, J.
and Heusser, G.
and Lindner, M.
and Maneschg, W.
and Ni, K.
and Rank, M.
and Rink, T.
and S{\'a}nchez Garc{\'i}a, E.
and Stalder, I.
and Strecker, H.
and Wink, R.
and Woenckhaus, J.},
title={Direct observation of coherent elastic antineutrino--nucleus scattering},
journal={Nature},
year={2025},
month={Jul},
day={01},
volume={643},
number={8074},
pages={1229-1233},
issn={1476-4687},
doi={10.1038/s41586-025-09322-2},
url={https://doi.org/10.1038/s41586-025-09322-2}
}

@article{PhysRevD.111.075025,
  title = {Implications of the first $\mathrm{CONUS}+$ measurement of coherent elastic neutrino-nucleus scattering},
  author = {De Romeri, V. and Papoulias, D. K. and Garcia, G. Sanchez},
  journal = {Phys. Rev. D},
  volume = {111},
  issue = {7},
  pages = {075025},
  numpages = {19},
  year = {2025},
  month = {Apr},
  publisher = {American Physical Society},
  doi = {10.1103/PhysRevD.111.075025},
  url = {https://link.aps.org/doi/10.1103/PhysRevD.111.075025}
}

@article{alpizar_conus_plus_run_1,
  title = {Exploring the standard model and beyond from the evidence of $\mathrm{CE}\ensuremath{\nu}\mathrm{NS}$ with reactor antineutrinos in $\mathrm{CONUS}+$},
  author = {Alp{\'{\i}}zar-Venegas, M. and Flores, L. J. and Peinado, Eduardo and V{\'a}zquez-J{\'a}uregui, E.},
  journal = {Phys. Rev. D},
  volume = {111},
  issue = {5},
  pages = {053001},
  numpages = {5},
  year = {2025},
  month = {Mar},
  publisher = {American Physical Society},
  doi = {10.1103/PhysRevD.111.053001},
  url = {https://link.aps.org/doi/10.1103/PhysRevD.111.053001}
}

@misc{ackermann2026newconstraintsphysicsstandard,
      title={New constraints on physics within and beyond the standard model from the latest CONUS datasets}, 
      author={N. Ackermann and H. Bonet and A. Bonhomme and C. Buck and 1 K. Fülber and J. Hakenmüller and J. Hempfling and G. Heusser and T. Hugle and M. Lindner and W. Maneschg and S. Mertens and K. Ni and D. Piani and M. Rank and T. Rink and E. Sanchez Garcia and I. Stalder and H. Strecker and R. Wink and J. Woenckhaus},
      year={2026},
      eprint={2605.22815},
      archivePrefix={arXiv},
      primaryClass={hep-ex},
      url={https://arxiv.org/abs/2605.22815}, 
}

@Article{Kopeikin2012,
author={Kopeikin, V. I.},
title={Flux and spectrum of reactor antineutrinos},
journal={Physics of Atomic Nuclei},
year={2012},
month={Feb},
day={01},
volume={75},
number={2},
pages={143-152},
issn={1562-692X},
doi={10.1134/S1063778812020123},
url={https://doi.org/10.1134/S1063778812020123}
}

@article{Chattaraj:2025fvx,
    author = "Chattaraj, Ayan and Majumdar, Anirban and Srivastava, Rahul",
    title = "{Probing standard model and beyond with reactor CE{\ensuremath{\nu}}NS data of CONUS+ experiment}",
    eprint = "2501.12441",
    archivePrefix = "arXiv",
    primaryClass = "hep-ph",
    doi = "10.1016/j.physletb.2025.139438",
    journal = "Phys. Lett. B",
    volume = "864",
    pages = "139438",
    year = "2025"
}

@article{AtzoriCorona:2025ygn,
    author = "Atzori Corona, M. and Cadeddu, M. and Cargioli, N. and Dordei, F. and Giunti, C.",
    title = "{Reactor antineutrinos CE{\ensuremath{\nu}}NS on germanium: CONUS+ and TEXONO as a new gateway to SM and BSM physics}",
    eprint = "2501.18550",
    archivePrefix = "arXiv",
    primaryClass = "hep-ph",
    doi = "10.1103/n563-8v8d",
    journal = "Phys. Rev. D",
    volume = "112",
    number = "1",
    pages = "015007",
    year = "2025"
}

@article{DeRomeri:2026dac,
    author = "De Romeri, Valentina and Duque, Laura and Papoulias, Dimitrios K. and Sanchez Garcia, G. and Ternes, Christoph A.",
    title = "{Refined extraction of electroweak and nuclear parameters from germanium CE{\ensuremath{\nu}}NS data}",
    eprint = "2605.27121",
    archivePrefix = "arXiv",
    primaryClass = "hep-ph",
    doi = "10.1007/JHEP08(2026)077",
    journal = "JHEP",
    volume = "08",
    pages = "077",
    year = "2026"
}

@article{Lindhard:1963,
  author  = {Lindhard, J. and Nielsen, V. and Scharff, M. and Thomsen, P. V.},
  title   = {Integral Equations Governing Radiation Effects (Notes on Atomic Collisions, III)},
  journal = {Mat. Fys. Medd. Dan. Vid. Selsk.},
  volume  = {33},
  number  = {10},
  pages   = {1--42},
  year    = {1963}
}

@misc{conus_plus_run_2_analysis,
      title={Analysis of CONUS+ run 2: Detector performance, background model and CE$\nu$NS measurement}, 
      author={N. Ackermann and H. Bonet and C. Buck and J. Hakenmüller and G. Heusser and M. Lindner and W. Maneschg and M. Meier and S. Mertens and D. Piani and M. Rank and T. Rink and E. Sánchez García and Y. Shi and L. Schönfeld and I. Stalder and H. Strecker and J. Wendel and J. Woenckhaus},
      year={2026},
      eprint={2610.37345},
      archivePrefix={arXiv},
      primaryClass={hep-ex},
      url={https://arxiv.org/abs/2610.37345}, 
}

@misc{conus_plus_run_2_letter,
      title={High significance measurement of reactor coherent elastic neutrino-nucleus scattering on germanium by CONUS+}, 
      author={N. Ackermann and H. Bonet and C. Buck and J. Hakenmüller and G. Heusser and M. Lindner and W. Maneschg and M. Meier and S. Mertens and D. Piani and M. Rank and T. Rink and E. Sánchez García and Y. Shi and L. Schönfeld and I. Stalder and H. Strecker and J. Wendel and J. Woenckhaus},
      year={2026},
      eprint={2610.37318},
      archivePrefix={arXiv},
      primaryClass={hep-ex},
      url={https://arxiv.org/abs/2610.37318}, 
}

@article{Frate:2017mai,
    author = "Frate, Meghan and Cranmer, Kyle and Kalia, Saarik and Vandenberg-Rodes, Alexander and Whiteson, Daniel",
    title = "{Modeling Smooth Backgrounds and Generic Localized Signals with Gaussian Processes}",
    eprint = "1709.05681",
    archivePrefix = "arXiv",
    primaryClass = "physics.data-an",
    month = "9",
    year = "2017",
    journal=""
}

@article{Ji_2020,
   title={Combined Neyman–Pearson chi-square: An improved approximation to the Poisson-likelihood chi-square},
   volume={961},
   ISSN={0168-9002},
   url={http://dx.doi.org/10.1016/j.nima.2020.163677},
   DOI={10.1016/j.nima.2020.163677},
   journal={Nuclear Instruments and Methods in Physics Research Section A: Accelerators, Spectrometers, Detectors and Associated Equipment},
   publisher={Elsevier BV},
   author={Ji, Xiangpan and Gu, Wenqiang and Qian, Xin and Wei, Hanyu and Zhang, Chao},
   year={2020},
   month=May, pages={163677} }

@article{Helm_FormFactor,
  title = {Inelastic and Elastic Scattering of 187-Mev Electrons from Selected Even-Even Nuclei},
  author = {Helm, R. H.},
  journal = {Phys. Rev.},
  volume = {104},
  issue = {5},
  pages = {1466--1475},
  numpages = {0},
  year = {1956},
  month = {Dec},
  publisher = {American Physical Society},
  doi = {10.1103/PhysRev.104.1466},
  url = {https://link.aps.org/doi/10.1103/PhysRev.104.1466}
}

@article{Barranco:2005yy,
    author        = "Barranco, J. and Miranda, O. G. and Rashba, T. I.",
    title         = "{Probing new physics with coherent neutrino scattering off nuclei}",
    eprint        = "hep-ph/0508299",
    archivePrefix = "arXiv",
    journal       = "JHEP",
    volume        = "12",
    pages         = "021",
    year          = "2005",
    doi           = "10.1088/1126-6708/2005/12/021"
}

@article{Berglund:2011,
    author  = "Berglund, Michael and Wieser, Michael E.",
    title   = "{Isotopic compositions of the elements 2009 (IUPAC Technical Report)}",
    journal = "Pure Appl. Chem.",
    volume  = "83",
    number  = "2",
    pages   = "397--410",
    year    = "2011",
    doi     = "10.1351/PAC-REP-10-06-02"
}

@article{PhysRevD.9.1389,
  title = {Coherent effects of a weak neutral current},
  author = {Freedman, D. Z.},
  journal = {Phys. Rev. D},
  volume = {9},
  issue = {5},
  pages = {1389--1392},
  numpages = {0},
  year = {1974},
  month = {Mar},
  publisher = {American Physical Society},
  doi = {10.1103/PhysRevD.9.1389},
  url = {https://link.aps.org/doi/10.1103/PhysRevD.9.1389}
}

@article{Atzori_Corona_2022,
   title={Impact of the Dresden-II and COHERENT neutrino scattering data on neutrino electromagnetic properties and electroweak physics},
   volume={2022},
   ISSN={1029-8479},
   url={http://dx.doi.org/10.1007/JHEP09(2022)164},
   DOI={10.1007/jhep09(2022)164},
   number={9},
   journal={Journal of High Energy Physics},
   publisher={Springer Science and Business Media LLC},
   author={Atzori Corona, M. and Cadeddu, M. and Cargioli, N. and Dordei, F. and Giunti, C. and Li, Y. F. and Ternes, C. A. and Zhang, Y. Y.},
   year={2022},
   month=sep }

@article{Cadeddu:2018dux,
    author = "Cadeddu, Matteo and Giunti, Carlo and Kouzakov, Konstantin A. and Li, Yu-Feng and Zhang, Yi-Yu and Studenikin, Alexander I.",
    title = "{Neutrino Charge Radii From Coherent Elastic Neutrino-nucleus Scattering}",
    eprint = "1810.05606",
    archivePrefix = "arXiv",
    primaryClass = "hep-ph",
    doi = "10.1142/9789811233913_0013",
    journal = "Phys. Rev. D",
    volume = "98",
    number = "11",
    pages = "113010",
    year = "2018",
    note = "[Erratum: Phys.Rev.D 101, 059902 (2020)]"
}

@article{Cadeddu:2020lky,
    author = "Cadeddu, M. and Dordei, F. and Giunti, C. and Li, Y. F. and Picciau, E. and Zhang, Y. Y.",
    title = "{Physics results from the first COHERENT observation of coherent elastic neutrino-nucleus scattering in argon and their combination with cesium-iodide data}",
    eprint = "2005.01645",
    archivePrefix = "arXiv",
    primaryClass = "hep-ph",
    doi = "10.1103/PhysRevD.102.015030",
    journal = "Phys. Rev. D",
    volume = "102",
    number = "1",
    pages = "015030",
    year = "2020"
}

@article{Cadeddu:2019eta,
    author = "Cadeddu, M. and Dordei, F. and Giunti, C. and Li, Y. F. and Zhang, Y. Y.",
    title = "{Neutrino, electroweak, and nuclear physics from COHERENT elastic neutrino-nucleus scattering with refined quenching factor}",
    eprint = "1908.06045",
    archivePrefix = "arXiv",
    primaryClass = "hep-ph",
    doi = "10.1103/PhysRevD.101.033004",
    journal = "Phys. Rev. D",
    volume = "101",
    number = "3",
    pages = "033004",
    year = "2020"
}

@article{Chen:2014dsa,
    author = "Chen, Jiunn-Wei and Chi, Hsin-Chang and Li, Hau-Bin and Liu, C. -P. and Singh, Lakhwinder and Wong, Henry T. and Wu, Chih-Liang and Wu, Chih-Pan",
    title = "{Constraints on millicharged neutrinos via analysis of data from atomic ionizations with germanium detectors at sub-keV sensitivities}",
    eprint = "1405.7168",
    archivePrefix = "arXiv",
    primaryClass = "hep-ph",
    doi = "10.1103/PhysRevD.90.011301",
    journal = "Phys. Rev. D",
    volume = "90",
    number = "1",
    pages = "011301",
    year = "2014"
}

@Article{Link2019,
author={Link, Jonathan M.
and Xu, Xun-Jie},
title={Searching for BSM neutrino interactions in dark matter detectors},
journal={Journal of High Energy Physics},
year={2019},
month={Aug},
day={01},
volume={2019},
number={8},
pages={4},
issn={1029-8479},
doi={10.1007/JHEP08(2019)004},
url={https://doi.org/10.1007/JHEP08(2019)004}
}

@article{Miranda_2015,
   title={Non standard neutrino interactions: current status and future prospects},
   volume={17},
   ISSN={1367-2630},
   url={http://dx.doi.org/10.1088/1367-2630/17/9/095002},
   DOI={10.1088/1367-2630/17/9/095002},
   number={9},
   journal={New Journal of Physics},
   publisher={IOP Publishing},
   author={Miranda, O G and Nunokawa, H},
   year={2015},
   month=sep, pages={095002} }

@article{PhysRevD.17.2369,
  title = {Neutrino oscillations in matter},
  author = {Wolfenstein, L.},
  journal = {Phys. Rev. D},
  volume = {17},
  issue = {9},
  pages = {2369--2374},
  numpages = {0},
  year = {1978},
  month = {May},
  publisher = {American Physical Society},
  doi = {10.1103/PhysRevD.17.2369},
  url = {https://link.aps.org/doi/10.1103/PhysRevD.17.2369}
}

@article{Flores_2020,
   title={Non-standard neutrino interactions in U(1)′ model after COHERENT data},
   volume={2020},
   ISSN={1029-8479},
   url={http://dx.doi.org/10.1007/JHEP06(2020)045},
   DOI={10.1007/jhep06(2020)045},
   number={6},
   journal={Journal of High Energy Physics},
   publisher={Springer Science and Business Media LLC},
   author={Flores, L. J. and Nath, N. and Peinado, E.},
   year={2020},
   month=jun }

@article{Heeck_2019,
   title={Non-Standard neutrino interactions and neutral gauge bosons},
   volume={6},
   ISSN={2542-4653},
   url={http://dx.doi.org/10.21468/SciPostPhys.6.3.038},
   DOI={10.21468/scipostphys.6.3.038},
   number={3},
   journal={SciPost Physics},
   publisher={Stichting SciPost},
   author={Heeck, J. and Lindner, M. and Rodejohann, W. and Vogl, S.},
   year={2019},
   month=mar }

@ARTICLE{10.3389/fphy.2018.00010,
AUTHOR={Farzan, Y.  and Tórtola, M. },
TITLE={Neutrino Oscillations and Non-standard Interactions},
JOURNAL={Frontiers in Physics},
VOLUME={6},
YEAR={2018},
URL={https://www.frontiersin.org/journals/physics/articles/10.3389/fphy.2018.00010},
DOI={10.3389/fphy.2018.00010},
ISSN={2296-424X},
}

@article{Davidson_2003,
   title={Present and future bounds on non-standard neutrino interactions},
   volume={2003},
   ISSN={1029-8479},
   url={http://dx.doi.org/10.1088/1126-6708/2003/03/011},
   DOI={10.1088/1126-6708/2003/03/011},
   number={03},
   journal={Journal of High Energy Physics},
   publisher={Springer Science and Business Media LLC},
   author={Davidson, S. and na-Garay, C. P. and Rius, N. and Santamaria, A.},
   year={2003},
   month=mar, pages={011–011} }

@article{Coloma_2017,
   title={COHERENT enlightenment of the neutrino dark side},
   volume={96},
   ISSN={2470-0029},
   url={http://dx.doi.org/10.1103/PhysRevD.96.115007},
   DOI={10.1103/physrevd.96.115007},
   number={11},
   journal={Physical Review D},
   publisher={American Physical Society (APS)},
   author={Coloma, P. and Gonzalez-Garcia, M. C. and Maltoni, M. and Schwetz, T.},
   year={2017},
   month=dec }

@article{Lindner_2017,
   title={Coherent neutrino-nucleus scattering and new neutrino interactions},
   volume={2017},
   ISSN={1029-8479},
   url={http://dx.doi.org/10.1007/JHEP03(2017)097},
   DOI={10.1007/jhep03(2017)097},
   number={3},
   journal={Journal of High Energy Physics},
   publisher={Springer Science and Business Media LLC},
   author={Lindner, Manfred and Rodejohann, Werner and Xu, Xun-Jie},
   year={2017},
   month=Mar }

@book{Del_Nobile_2022,
   title={The Theory of Direct Dark Matter Detection: A Guide to Computations},
   ISBN={9783030952280},
   ISSN={1616-6361},
   url={http://dx.doi.org/10.1007/978-3-030-95228-0},
   DOI={10.1007/978-3-030-95228-0},
   journal={Lecture Notes in Physics},
   publisher={Springer International Publishing},
   author={Del Nobile, Eugenio},
   year={2022} }

@article{Cadeddu_2021,
   title={Constraints on light vector mediators through coherent elastic neutrino nucleus scattering data from COHERENT},
   volume={2021},
   ISSN={1029-8479},
   url={http://dx.doi.org/10.1007/JHEP01(2021)116},
   DOI={10.1007/jhep01(2021)116},
   number={1},
   journal={Journal of High Energy Physics},
   publisher={Springer Science and Business Media LLC},
   author={Cadeddu, M. and Cargioli, N. and Dordei, F. and Giunti, C. and Li, Y. F. and Picciau, E. and Zhang, Y.Y.},
   year={2021},
   month=Jan }

@article{Cerdeno:2016sfi,
    author = "Cerde{\~n}o, David G. and Fairbairn, Malcolm and Jubb, Thomas and Machado, Pedro A. N. and Vincent, Aaron C. and B{\oe}hm, C{\'e}line",
    title = "{Physics from solar neutrinos in dark matter direct detection experiments}",
    eprint = "1604.01025",
    archivePrefix = "arXiv",
    primaryClass = "hep-ph",
    reportNumber = "IFT-UAM-CSIC-16-031, FTUAM-16-12, IPPP-16-27, DCTP-16-54, KCL-PH-TH-2016-19",
    doi = "10.1007/JHEP09(2016)048",
    journal = "JHEP",
    volume = "05",
    pages = "118",
    year = "2016",
    note = "[Erratum: JHEP 09, 048 (2016)]"
}

@article{Mention:2011rk,
    author = "Mention, G. and Fechner, M. and Lasserre, Th. and Mueller, Th. A. and Lhuillier, D. and Cribier, M. and Letourneau, A.",
    title = "{The Reactor Antineutrino Anomaly}",
    eprint = "1101.2755",
    archivePrefix = "arXiv",
    primaryClass = "hep-ex",
    doi = "10.1103/PhysRevD.83.073006",
    journal = "Phys. Rev. D",
    volume = "83",
    pages = "073006",
    year = "2011"
}

@article{Barinov:2022wfh,
    author = "Barinov, V. V. and others",
    title = "{Search for electron-neutrino transitions to sterile states in the BEST experiment}",
    eprint = "2201.07364",
    archivePrefix = "arXiv",
    primaryClass = "nucl-ex",
    doi = "10.1103/PhysRevC.105.065502",
    journal = "Phys. Rev. C",
    volume = "105",
    number = "6",
    pages = "065502",
    year = "2022"
}

@article{Giunti:2022btk,
    author = "Giunti, C. and Li, Y. F. and Ternes, C. A. and Tyagi, O. and Xin, Z.",
    title = "{Gallium Anomaly: critical view from the global picture of {\ensuremath{\nu}}$_{e}$ and $ {\overline{\nu}}_e $ disappearance}",
    eprint = "2209.00916",
    archivePrefix = "arXiv",
    primaryClass = "hep-ph",
    doi = "10.1007/JHEP10(2022)164",
    journal = "JHEP",
    volume = "10",
    pages = "164",
    year = "2022"
}

@article{MicroBooNE:2025nll,
    author = "Abratenko, P. and others",
    collaboration = "MicroBooNE",
    title = "{Search for light sterile neutrinos with two neutrino beams at MicroBooNE}",
    eprint = "2512.07159",
    archivePrefix = "arXiv",
    primaryClass = "hep-ex",
    reportNumber = "FERMILAB-PUB-24-0865-PPD",
    doi = "10.1038/s41586-025-09757-7",
    journal = "Nature",
    volume = "648",
    number = "8092",
    pages = "64--69",
    year = "2025"
}

@article{Giunti:2026uaf,
    author = "Giunti, Carlo and Li, Yu-Feng and Zhang, Rong-ping",
    title = "{Revival of the Reactor Antineutrino Anomaly}",
    eprint = "2605.10353",
    archivePrefix = "arXiv",
    primaryClass = "hep-ph",
    month = "5",
    year = "2026",
    journal=""
}

@misc{corona2026consistentneutrinodeterminationlowenergy,
      title={A consistent neutrino determination of the low-energy weak mixing angle}, 
      author={M. Atzori Corona and M. Cadeddu and N. Cargioli and F. Dordei and L. Ferro and C. Giunti and R. Pavarani and M. Sestu},
      year={2026},
      eprint={2610.31254},
      archivePrefix={arXiv},
      primaryClass={hep-ph},
      url={https://arxiv.org/abs/2610.31254}, 
}

@article{AtzoriCorona:2026wbu,
    author = "Atzori Corona, M. and Cadeddu, M. and Cargioli, N. and Cerulli, R. and Co', G. and Dordei, F. and Giunti, C. and Pavarani, R.",
    title = "{Phenomenological implications of the high-precision COHERENT germanium CE{\ensuremath{\nu}}NS data}",
    eprint = "2605.07975",
    archivePrefix = "arXiv",
    primaryClass = "hep-ph",
    doi = "10.1016/j.nuclphysb.2026.117635",
    journal = "Nucl. Phys. B",
    volume = "1031",
    pages = "117635",
    year = "2026"
}

@article{TEXONO:2009knm,
    author = "Deniz, M. and others",
    collaboration = "TEXONO",
    title = "{Measurement of Nu(e)-bar -Electron Scattering Cross-Section with a CsI(Tl) Scintillating Crystal Array at the Kuo-Sheng Nuclear Power Reactor}",
    eprint = "0911.1597",
    archivePrefix = "arXiv",
    primaryClass = "hep-ex",
    reportNumber = "AS-TEXONO-09-04",
    doi = "10.1103/PhysRevD.81.072001",
    journal = "Phys. Rev. D",
    volume = "81",
    pages = "072001",
    year = "2010"
}

@article{mwvn-zgkr,
  title = {Nonstandard interactions and light ${Z}^{\ensuremath{'}}$ bosons from $\mathrm{CE}\ensuremath{\nu}\mathcal{N}\mathrm{S}$ data at conus+},
  author = {Benavides, Ch. M. and Mu{\~n}oz-L{\'o}pez, C. S. and Ca{\~n}as, B. C. and Rojas, E.},
  journal = {Phys. Rev. D},
  volume = {114},
  issue = {11},
  pages = {115006},
  numpages = {18},
  year = {2026},
  month = {Dec},
  publisher = {American Physical Society},
  doi = {10.1103/mwvn-zgkr},
  url = {https://link.aps.org/doi/10.1103/mwvn-zgkr}
}

@misc{demirci2026probingphysicsstandardmodel,
      title={Probing Physics Beyond the Standard Model with Precision Reactor CE$\nu$NS Data from CONUS+}, 
      author={Mehmet Demirci},
      year={2026},
      eprint={2611.38723},
      archivePrefix={arXiv},
      primaryClass={hep-ph},
      url={https://arxiv.org/abs/2611.38723}, 
}

@article{DayaBay_unfolding_2021,
    author = "An, F. P. and others",
    collaboration = "Daya Bay",
    title = "{Antineutrino energy spectrum unfolding based on the Daya Bay measurement and its applications}",
    eprint = "2102.04614",
    archivePrefix = "arXiv",
    primaryClass = "hep-ex",
    journal = "Chin. Phys. C",
    volume = "45",
    pages = "073001",
    year = "2021"
}

@article{DayaBay_high_energy_2022,
    author = "An, F. P. and others",
    collaboration = "Daya Bay",
    title = "{First Measurement of High-Energy Reactor Antineutrinos at Daya Bay}",
    eprint = "2203.06686",
    archivePrefix = "arXiv",
    primaryClass = "hep-ex",
    doi = "10.1103/PhysRevLett.129.041801",
    journal = "Phys. Rev. Lett.",
    volume = "129",
    pages = "041801",
    year = "2022"
}

@article{ErlerSu2013,
    author = "Erler, Jens and Su, Shufang",
    title = "{The Weak Neutral Current}",
    eprint = "1303.5522",
    archivePrefix = "arXiv",
    primaryClass = "hep-ph",
    journal = "Prog. Part. Nucl. Phys.",
    volume = "71",
    pages = "119--149",
    year = "2013"
}

@article{AtzoriCorona_RC_2024,
    author = "Atzori Corona, M. and Cadeddu, M. and Cargioli, N. and Dordei, F. and Giunti, C.",
    title = "{Momentum dependent flavor radiative corrections to the coherent elastic neutrino-nucleus scattering for the neutrino charge-radius determination}",
    eprint = "2402.16709",
    archivePrefix = "arXiv",
    primaryClass = "hep-ph",
    journal = "JHEP",
    volume = "05",
    pages = "271",
    year = "2024"
}

@article{Majumdar:2022nby,
   title={Physics implications of recent Dresden-II reactor data},
   volume={106},
   ISSN={2470-0029},
   url={http://dx.doi.org/10.1103/PhysRevD.106.093010},
   DOI={10.1103/physrevd.106.093010},
   number={9},
   journal={Physical Review D},
   publisher={American Physical Society (APS)},
   author={Majumdar, Anirban and Papoulias, Dimitrios K. and Srivastava, Rahul and Valle, José W. F.},
   year={2022},
   month=Nov }

@article{K_A__2023,
   title={Implications of first LZ and XENONnT results: A comparative study of neutrino properties and light mediators},
   volume={839},
   ISSN={0370-2693},
   url={http://dx.doi.org/10.1016/j.physletb.2023.137742},
   DOI={10.1016/j.physletb.2023.137742},
   journal={Physics Letters B},
   publisher={Elsevier BV},
   author={K.A., ShivaSankar and Majumdar, Anirban and Papoulias, Dimitrios K. and Prajapati, Hemant and Srivastava, Rahul},
   year={2023},
   month=Apr, pages={137742} }

@article{De_Romeri_2024,
   title={Light vector mediators at direct detection experiments},
   volume={2024},
   ISSN={1029-8479},
   url={http://dx.doi.org/10.1007/JHEP05(2024)165},
   DOI={10.1007/jhep05(2024)165},
   number={5},
   journal={Journal of High Energy Physics},
   publisher={Springer Science and Business Media LLC},
   author={De Romeri, Valentina and Papoulias, Dimitrios K. and Ternes, Christoph A.},
   year={2024},
   month=May }

@article{De_Romeri_2023,
   title={Physics implications of a combined analysis of COHERENT CsI and LAr data},
   volume={2023},
   ISSN={1029-8479},
   url={http://dx.doi.org/10.1007/JHEP04(2023)035},
   DOI={10.1007/jhep04(2023)035},
   number={4},
   journal={Journal of High Energy Physics},
   publisher={Springer Science and Business Media LLC},
   author={De Romeri, V. and Miranda, O. G. and Papoulias, D. K. and Sanchez Garcia, G. and Tórtola, M. and Valle, J. W. F.},
   year={2023},
   month=Apr }

@Article{Acharya2025,
author={Acharya, H. et. al.},
title={Sterile-neutrino search based on 259 days of KATRIN data},
journal={Nature},
year={2025},
month={Dec},
day={01},
volume={648},
number={8092},
pages={70-75},
issn={1476-4687},
doi={10.1038/s41586-025-09739-9},
url={https://doi.org/10.1038/s41586-025-09739-9}
}

@article{DANSS_2022,
    author = "Machikhiliyan, I.",
    collaboration = "DANSS",
    title = "{The DANSS Neutrino Spectrometer: the Results of Reactor Antineutrino Studies}",
    doi = "10.1134/S1063779622020502",
    journal = "Phys. Part. Nucl.",
    volume = "53",
    number = "2",
    pages = "546--551",
    year = "2022"
}

@article{STEREO_2023,
   title={STEREO neutrino spectrum of 235U fission rejects sterile neutrino hypothesis},
   volume={613},
   ISSN={1476-4687},
   url={http://dx.doi.org/10.1038/s41586-022-05568-2},
   DOI={10.1038/s41586-022-05568-2},
   number={7943},
   journal={Nature},
   publisher={Springer Science and Business Media LLC},
   author={ and Almazán, H. and Bernard, L. and Blanchet, A. and Bonhomme, A. and Buck, C. and Chalil, A. and del Amo Sanchez, P. and El Atmani, I. and Labit, L. and Lamblin, J. and Letourneau, A. and Lhuillier, D. and Licciardi, M. and Lindner, M. and Materna, T. and Pessard, H. and Réal, J.-S. and Ricol, J.-S. and Roca, C. and Rogly, R. and Salagnac, T. and Savu, V. and Schoppmann, S. and Soldner, T. and Stutz, A. and Vialat, M.},
   year={2023},
   month=Jan, pages={257–261} }

@article{PROSPECT_2024,
   title={Final Search for Short-Baseline Neutrino Oscillations with the PROSPECT-I Detector at HFIR},
   volume={134},
   ISSN={1079-7114},
   url={http://dx.doi.org/10.1103/PhysRevLett.134.151802},
   DOI={10.1103/physrevlett.134.151802},
   number={15},
   journal={Physical Review Letters},
   publisher={American Physical Society (APS)},
   author={Andriamirado, M. et. al.},
   year={2025},
   month=Apr }

@article{Akerib_2026,
   title={Searches for Light Dark Matter and Evidence of Coherent Elastic Neutrino-Nucleus Scattering of Solar Neutrinos with the LUX-ZEPLIN (LZ) Experiment},
   volume={137},
   ISSN={1079-7114},
   url={http://dx.doi.org/10.1103/jvqf-njpj},
   DOI={10.1103/jvqf-njpj},
   number={9},
   journal={Physical Review Letters},
   publisher={American Physical Society (APS)},
   author={Akerib, D. S. et. al.},
   year={2026},
   month=Aug }

@article{999m-b763,
  title = {Measurement of Coherent Elastic Neutrino-Nucleus Scattering on Germanium by COHERENT},
  author = {Adhikari, M. et. al.},
  journal = {Phys. Rev. Lett.},
  volume = {137},
  issue = {17},
  pages = {171801},
  numpages = {8},
  year = {2026},
  month = {Oct},
  publisher = {American Physical Society},
  doi = {10.1103/999m-b763},
  url = {https://link.aps.org/doi/10.1103/999m-b763}
}

@article{Kosmas_2017,
   title={Probing light sterile neutrino signatures at reactor and Spallation Neutron Source neutrino experiments},
   volume={96},
   ISSN={2470-0029},
   url={http://dx.doi.org/10.1103/PhysRevD.96.063013},
   DOI={10.1103/physrevd.96.063013},
   number={6},
   journal={Physical Review D},
   publisher={American Physical Society (APS)},
   author={Kosmas, T. S. and Papoulias, D. K. and Tórtola, M. and Valle, J. W. F.},
   year={2017},
   month=sep }

@misc{SanchezGarcia_private,
  author = {S\'anchez Garc\'ia, G.},
  note   = {private communication},
  year   = {2026}
}

@article{Kopeliovich:1974mv,
    author = "Kopeliovich, V. B. and Frankfurt, L. L.",
    title = "{Isotopic and chiral structure of neutral current}",
    journal = "JETP Lett.",
    volume = "19",
    pages = "145--147",
    year = "1974"
}

@Article{Bonhomme2022,
author={Bonhomme, A.
and Bonet, H.
and Buck, C.
and Hakenm{\"u}ller, J.
and Heusser, G.
and Hugle, T.
and Lindner, M.
and Maneschg, W.
and Nolte, R.
and Rink, T.
and Pirovano, E.
and Strecker, H.},
title={Direct measurement of the ionization quenching factor of nuclear recoils in germanium in the keV energy range},
journal={The European Physical Journal C},
year={2022},
month={Sep},
day={14},
volume={82},
number={9},
pages={815},
issn={1434-6052},
doi={10.1140/epjc/s10052-022-10768-1},
url={https://doi.org/10.1140/epjc/s10052-022-10768-1}
}

@article{Lindhard:1963range,
    author  = "Lindhard, J. and Scharff, M. and Schi{\o}tt, H. E.",
    title   = "{Range concepts and heavy ion ranges (Notes on atomic collisions, II)}",
    journal = "Mat. Fys. Medd. Dan. Vid. Selsk.",
    volume  = "33",
    number  = "14",
    year    = "1963"
}

\end{document}